\documentclass[11pt,a4paper]{article}
\pdfoutput=1
\usepackage{jheppub}

\usepackage{multirow}
\usepackage{amsmath,amssymb,amsfonts,leftidx}
\usepackage{graphicx}
\usepackage{color}
\usepackage{braket}
\usepackage{bbm}
\usepackage{url}
\usepackage{slashed}
\usepackage{subfigure}
\usepackage[usenames,dvipsnames]{xcolor}
\usepackage{float} 
\usepackage{epsfig}
\usepackage{graphicx}
\usepackage{euscript}
\usepackage{color}
\usepackage{slashed}
\usepackage{epstopdf}
\usepackage{mathbbol}
\usepackage{mathrsfs}
\usepackage[normalem]{ulem}
\usepackage{pifont}
\usepackage{bbold}
\usepackage{float}
\allowdisplaybreaks
\usepackage{bbding}

\usepackage{leftidx}
\usepackage{verbatim}
\usepackage{graphicx}
\usepackage{latexsym}

\usepackage[normalem]{ulem}

\usepackage{orcidlink}

\newcommand{\be}{\begin{equation}}
\newcommand{\ee}{\end{equation}}
\newcommand{\bea}{\begin{align}}
\newcommand{\eea}{\end{align}}

\newcommand{\gb}{\bar{g}}

\newcommand{\p}{\partial}

\definecolor{darkgreen}{rgb}{0.2,0.6,0}
\definecolor{lightblue}{rgb}{0,0.5,0.8}
\definecolor{lightred}{rgb}{0.8,0.2,0.2}
\definecolor{darkorange}{rgb}{1,0.549,0}
\definecolor{brown}{rgb}{0.609, 0.164, 0.164}

\allowdisplaybreaks

\title{Restoring Lorentz symmetry in \\ foliated asymptotically safe quantum gravity}

\author[a]{Jian Wang\,
\orcidlink{0000-0003-3961-5902},}
\emailAdd{jianwang2024@ucas.ac.cn}

\author[b]{Frank Saueressig} \emailAdd{f.saueressig@science.ru.nl}

\affiliation[a]{School of Fundamental Physics and Mathematical Sciences\\
Hangzhou Institute for Advanced Study, UCAS, Hangzhou 310024, China}

\affiliation[b]{Institute for Mathematics, Astrophysics and Particle Physics (IMAPP),
Radboud University, Heyendaalseweg 135, 6525 AJ Nijmegen, The Netherlands}

\abstract{
The Arnowitt-Deser-Misner (ADM) decomposition introduces a preferred time direction on spacetime and serves as a powerful tool in investigating the role of time in quantum gravity. In combination with the functional renormalization group, it constitutes one approach to the Lorentzian asymptotic safety program. Combining the background field decomposition of the ADM fields with a vertex expansion typically leads to results that are not Lorentz covariant. In this work we present a systematic investigation of this issue. First, we compare the vertex structure of gravity obtained in the covariant and ADM formulation. Owed to the nonlinear relation of the corresponding fluctuation fields a covariant vertex is decomposed into several ADM vertices of different order in the vertex expansion. Truncating the expansion at a fixed order thus leads to renormalization group flows which are not Lorentz covariant. Second, we develop a method to recover the Lorentz covariant flows through a nonlinear field transformation of the ADM fields. This method is shown to be equivalent to the background field method with a nonlinear split. As an explicit example, we apply the construction to the Euclidean Einstein-Hilbert action and compute the renormalization group flow of the graviton two-point function. Our results confirm that Lorentz covariance is retained when the nonlinear background split is used. We also find an interacting renormalization group fixed point suitable for rendering the theory asymptotically safe
and show that Lorentz-violating fixed points found in previous ADM computations are continuously connected to the Lorentz-covariant fixed point by a field transformation.
}

\begin{document}
\maketitle

\section{Introduction}
General relativity encodes gravity in the geometry of a four-dimensional spacetime with Lorentzian signature. This classical description is considered incomplete since, at the microscopic level, the gravitational interaction should follow the rule of quantum mechanics. Combining general relativity with quantum mechanics leads to the research topic of quantum gravity \cite{Kiefer:2025udf,Buoninfante:2024yth}, which is one of the most challenging open questions in modern theoretical physics. Within the framework of quantum field theory, candidates for the quantum gravity model include causal dynamical triangulations (CDT) \cite{Ambjorn:2012jv, Loll:2019rdj}, asymptotic safety \cite{Percacci:2017fkn,Reuter:2019byg}, and the effective field theory approach of quantum gravity \cite{Donoghue:1995cz}. Most of these models are formulated for Euclidean signature and assume that the Euclidean results can be analytically continued to Lorentzian signature. While working at Euclidean signature simplifies the computations and helps in producing many insightful results, a general prescription for an analytic continuation on a general and dynamical spacetime is lacking, since a general Euclidean spacetime will not exhibit a preferred direction which could be promoted to a time direction in an unambiguous and coordinate-independent way. Thus, establishing an explicit and concrete analytic continuation from Euclidean quantum gravity to its Lorentzian counterpart constitutes a key step towards a convincing quantum gravity model.   

One way to implement the additional geometrical structure required for transiting from the Euclidean to the Lorentzian setting is the Arnowitt-Deser-Misner (ADM) decomposition \cite{Arnowitt:1962hi}. By introducing a time function, the ADM decomposition foliates spacetime into a family of space-like hypersurfaces. The physical quantities can then be decomposed into the components orthogonal and tangent to these hypersurfaces. For instance, the spacetime metric $g_{\mu\nu}$ is expressed in terms of the lapse function $N$, the shift vector $N_i$ and the metric $\sigma_{ij}$ on the spatial hypersurfaces. In this way, the ADM decomposition defines a preferred direction in the spacetime along which the geometric quantities can be interpolated between different signatures by an analytic continuation of the lapse function. This idea was systematically investigated in \cite{Baldazzi:2018mtl} and has been applied in constructing the gravitational path integral \cite{Hayward:1995bi}, investigating the Lorentzian heat kernel \cite{Banerjee:2025jhm} and the foliation diffeomorphisms \cite{Banerjee:2024tap}, as well as the asymptotic safety program \cite{Manrique:2011jc, Rechenberger:2012dt, Knorr:2018fdu,Banerjee:2022xvi,Saueressig:2025ypi}. In particular, the relation of Lorentzian and Euclidean renormalization group (RG) flows has been investigated in \cite{Manrique:2011jc, Rechenberger:2012dt, Saueressig:2025ypi}, with \cite{Saueressig:2025ypi} demonstrating that they are identical within the given approximation.   

A drawback of the ADM decomposition is that Lorentz covariance is no longer manifest. This became particularly apparent in the fluctuation computations \cite{Saueressig:2023tfy, Korver:2024sam} where the four-point vertices of the ADM fields generated by the Einstein-Hilbert action source RG flows that are not Lorentz covariant. This feature makes it difficult to implement the analytic continuation between spacetime signatures while preserving Lorentz symmetry. Therefore, resolving the Lorentz-symmetry violation in the ADM vertices is crucial for constructing a Lorentz-covariant quantum gravity model along these lines. This is the goal of our present work. 

In order to understand the mechanism generating the non-covariant ADM vertices, we explicitly relate them to the vertices obtained in the covariant formulation. The latter are Lorentz covariant by construction and thus can serve as a reference for tracing the origin of the Lorentz-symmetry violation. This reveals that, due to the nonlinearity of the ADM decomposition, a covariant vertex involving $n$ fields is distributed over a set of ADM vertices containing different powers of the fluctuation fields. Truncating an RG flow at a fixed order in the fluctuation fields thus inevitably constitutes an approximation that violates Lorentz covariance. 

This insight comes with a number of consequences. First, one should not expect that results on correlation functions obtained from the covariant setting and the ADM formalism agree per se, since the vertex expansion in the two settings constitutes a different approximation. One also finds that that in the ADM decomposition only the transformation of the $g_{00}$ component is nonlinear. An ADM vertex of fixed order $n$ is then given by a sum of covariant vertices of order up to $n$. The covariant vertices with orders lower than $n$ originate from the functional derivatives with respect to the $g_{00}$ component. As a consequence, the temporal and spatial components of the metric are treated differently in the sense that only the lower order covariant vertices with respect to the $g_{00}$ component transpire into the ADM vertices. The selection of preferred components of covariant vertices then brings non-covariant contributions to the ADM vertices and finally leads to RG flows that are not Lorentz invariant when a vertex expansion is employed. This analysis explains the non-covariant ADM vertices and flows reported in  \cite{Saueressig:2023tfy, Korver:2024sam} and clarifies that the non-covariant vertices originate in the asymmetry between the temporal and spatial components of the metric under the ADM decomposition. 

Motivated by the goal of retaining Lorentz covariance at each order of the vertex expansion, we construct nonlinear field transformations of the ADM fields. The composite fields are designed such that their non-covariant contributions cancel the ones from the ADM decomposition. It turns out that this requirement does not fix the field transformation uniquely. We also demonstrate that the field transformation is equivalent to a specific background field decomposition of the ADM fields, corresponding to a nonlinear split. We also work out two explicit examples for field transformations that preserve Lorentz covariance at each order of the vertices. The quantum fluctuations in these two examples coincide with the fluctuations of the spacetime metric and the fluctuations in the conformal parametrization of the metric used in cosmology \cite{deBerredo-Peixoto:2000vzo,Salvio:2017qkx}. In these cases, the ADM fields serve as the intermediate fields that facilitate the Wick rotation.

We then implement the nonlinear field transformation in an explicit RG computation based on the Wetterich equation  \cite{Wetterich:1992yh,Morris1994} adapted to the ADM formalism \cite{Rechenberger:2012dt}. Our focus is on the the graviton two-point function. The computation confirms that the resulting RG flow preserves Lorentz covariance. This result establishes the nonlinear field transformation as a successful method to retain Lorentz symmetry in the vertex expansion. We analyze the RG flow and identify a suitable interacting fixed point as a candidate for a UV completion of the theory. In addition, our computation also comes with the possibility to relate results obtained from different dynamical variables. Such a relation can be built by a parametrization of the nonlinear terms in the nonlinear transformation, which interpolates between the original ADM fields and the composite fields. This parametrization leads to parametric flow equations which we use to analyze the relation between fixed points obtained with different dynamical fields. Notably, we find that the fixed point identified as a candidate for the UV completion with the composite fields can be continuously deformed into the Lorentz-symmetry violating fixed points seen previously when working with ADM fields. This result bridges the gap between the ADM and covariant formulations of asymptotically safe quantum gravity.

This paper is organized as follows. In Sect.\  \ref{LorentVioInVer}, we briefly review the ADM decomposition and explicitly show that the nonlinearity in the temporal component of ADM decomposition introduces the Lorentz-covariance violation in the vertices. To recover the Lorentz covariance in the ADM formalism, in Sect.\ \ref{NonLinearTransf} we introduce the nonlinear field transformation of the ADM fields which eliminates the non-covariant contributions from the ADM decomposition. This procedure is shown to be equivalent to implementing a nonlinear split between the background fields and fluctuations. Two explicit constructions for the nonlinear field transformation are given at the end of Sect.\  \ref{NonLinearTransf}. Next, we apply the simplest construction for the field transformation to the Euclidean Einstein-Hilbert action in the ADM formalism and evaluate the RG flow for the graviton two-point function in Sect.\ \ref{ExampleOfTwoPointFlow}. We recover the Lorentz invariance in the RG flow of the graviton two-point function and then analyze the UV and IR components of the theory on this basis. Moreover, we construct a parametrization of the nonlinear field transformation to interpolate between different choices of dynamical fields and study the relation between the resulting RG flows and their fixed points. We close with a discussion of our results and an outlook in Sect.\ \ref{Conclusion}.

\section{Violating Lorentz covariance in the ADM formalism}\label{LorentVioInVer}
In this section, we investigate the mechanism that introduces Lorentz-symmetry violation in the ADM vertices. We start by reviewing the ADM formalism \cite{Arnowitt:1962hi} in Sect.\ \ref{ADM-review} before analyzing the Lorentz covariance of the vertex structure in Sect.\  \ref{SectLorentzInvarianceAnaly}. 
\subsection{The ADM decomposition of spacetime}
\label{ADM-review}
We start with a $d+1$ dimensional spacetime $\mathcal{M}$. This spacetime is equipped with a Euclidean metric $g_{\mu\nu}$ and a coordinate system $\{ x_\mu \}$, with the Greek letters $\mu,\nu,\cdots$ being the spacetime indices that take the values from $0$ to $d$. To introduce a foliation structure on this spacetime, it is usually assumed that there is a global function $\tau(x)$ that defines the ``time" $\tau$ at every point of $\mathcal{M}$. The function $\tau(x)$ foliates the spacetime into a family of spatial hypersurfaces $\Sigma_\tau$, comprising all points $x$ where $\tau(x)$ takes the same value. We then introduce coordinates $y^i$ on $\Sigma_\tau$, with $i$ running from 1 to $d$. This induces the coordinate transformation,
\begin{equation}\label{CoordTran}
    x^\mu \mapsto (\tau, y^i ),
\end{equation}
and gives rise to the following basis vectors,
\begin{equation}
    t^\alpha \equiv \frac{\partial x^\alpha}{\partial \tau} \bigg |_{y^i}, \quad e^\alpha_i\equiv \frac{\partial x^\alpha}{\partial y^i} \bigg |_{\tau}.
\end{equation}
Moreover, one can define the unit vector $n_\alpha$ normal to the surface $\Sigma_\tau$ as
\begin{equation}
    n_\alpha \equiv N \partial_\alpha \tau, \quad n_\alpha e^\alpha_i=0 \, .
\end{equation}
Here $N(\tau,y^i)$ is the lapse function introduced as a normalization factor. With this unit vector, the vector $t^\alpha$ can then be decomposed into the components normal and tangent to the surface $\Sigma_\tau$,
\begin{equation}\label{DecT}
    t^\alpha= N n^\alpha +N^i e^\alpha_i,
\end{equation}
where $N^i$ is called the shift vector. 

Next, we apply the coordinate transformation \eqref{CoordTran} to the line element,
\begin{equation}\label{lineelem1}
    ds^2 = g_{\mu\nu} dx^\mu dx^\nu =  g_{\mu\nu} (t^\mu d\tau +e^\mu_i dy^i) (t^\nu d\tau +e^\nu_j dy^j).
\end{equation}
We then substitute the decomposition \eqref{DecT} and express it in terms of the lapse function $N$, the shift vector $N_i$, and the induced metric $\sigma_{ij}$ on $\Sigma_\tau$,
\begin{equation}\label{lineelem2}
    ds^2 = (N^2 +\sigma_{ij} N^i N^j)d\tau^2 + 2 \sigma_{ij} N^i d\tau dy^j + \sigma_{ij} dy^i dy^j.
\end{equation}
By comparing expressions \eqref{lineelem1} and \eqref{lineelem2}, we can rewrite the spacetime metric in terms of the ADM fields,
\begin{equation}\label{metreucadm}
g^{}_{\mu\nu }=
\begin{pmatrix}
N^2+N^i N_i  ~~~& N_j\\
N_i~~~ & \sigma_{ij}\\
\end{pmatrix}, \quad
g^{\mu\nu }=
\begin{pmatrix}
\frac{1}{N^2}  ~~~& -\frac{N^j}{N^2}\\
-\frac{N^i}{N^2}~~~ & \sigma^{ij}+\frac{N^i N^j}{N^2}\\
\end{pmatrix}.
\end{equation}
Here the indices $i$, $j$ are raised and lowered with $\sigma_{ij}$. As a result, the ADM decomposition \eqref{metreucadm} encodes the gravitational degrees of freedom in the ADM variables, which we denote collectively as
\be\label{ADM-fields}
\xi = \{N, N_j, \sigma_{ij}\} \, .
\ee

Next, we consider the transformation property of $\xi$ under diffeomorphisms. We recall that for a general $d+1$-dimensional infinitesimal coordinate transformation $x^\mu\mapsto x^\mu + v^\mu(x^\nu)$ induced by a vector $ v^\mu(x^\nu)$, the metric transforms as
\begin{equation}\label{coordtransmetr}
    \delta g_{\mu\nu} = \mathcal{L}_v g_{\mu\nu},
\end{equation}
where $\mathcal{L}_v$ denotes the Lie derivative with respect to the vector $v^\mu$. By applying the decomposition \eqref{metreucadm} to this transformation and rewriting the vector $v^\mu$ into its temporal and spatial components,
\begin{equation}
    v^\mu (\tau, y^i) = (f(\tau, y^i), w^j (\tau, y^i) ), 
\end{equation}
one finds that the ADM fields transform according to
\begin{equation}\label{Ntrafo}
\begin{split}
\delta N  =& \partial_\tau (f N) + w^k \partial_k N- N N^i \partial_i f, \\
\delta N_i =& \partial_\tau (N_i f) + w^k \partial_k N_i +N_k \partial_i w^k +\sigma_{ki}\partial_\tau w^k +N_k N^k \partial_i f +N^2 \partial_i f, \\
\delta \sigma_{ij} =& f \partial_\tau \sigma_{ij} +w^k \partial_k \sigma_{ij}+\sigma_{jk}\partial_i w^k+\sigma_{ik}\partial_j w^k +N_j  \partial_i f+N_i \partial_j f. 
\end{split}
\end{equation}
In addition, we give the transformation for $N^i$ for completeness
\begin{equation}
\delta N^i = \partial_\tau (N^i f) + w^k \partial_k N^i -N_k \partial_k w^i +\partial_\tau w^i -N^i N^j \partial_j f +N^2 \sigma^{ij} \partial_j f.
\end{equation}

Finally, we focus on the construction of actions that encode the dynamics of the theory. In the ADM formalism, these are built from the extrinsic curvature which describes how the spatial metric $\sigma_{ij}$ changes between different spatial surfaces $\Sigma_\tau$,
\begin{equation}
    K_{ij}\equiv \frac{1}{2}\mathcal{L}_n \sigma_{ij} =\frac{1}{2} N^{-1} (\partial_\tau \sigma_{ij}-D_i N_j - D_j N_i) \, ,
\end{equation}
and the intrinsic curvature tensors constructed from the spatial metric $\sigma_{ij}$. Here $D_i$ is the covariant derivative on the hypersurface $\Sigma_\tau$ that is compatible with the spatial metric $\sigma_{ij}$. For example, the Euclidean Einstein-Hilbert action in the covariant formalism,
\be\label{EHActioncov}
S_{\rm cov}^{\rm EH}[g] = \frac{1}{16\pi G} \int d^{d+1}x \, \sqrt{g} \, (- R + 2 \Lambda) \, , 
\ee
is equivalent to
\begin{equation}\label{EHAction}
    S_{\rm ADM}^{\rm EH}[\xi] =\frac{1}{16\pi G} \int d\tau d^d y N \sqrt{\sigma} (K^{ij} K_{ij} - K^2 -\leftidx{^{(d)}} R + 2 \Lambda).
\end{equation}
Here $K = K_{ij} \sigma^{ij}$ is the trace of the extrinsic curvature and $G$ and $\Lambda$ are Newton's coupling and cosmological constant, respectively. The Einstein-Hilbert action in covariant form can be recovered from \eqref{EHAction} by employing the Gauss-Codazzi relation,
\begin{equation}\label{GaussCodazzi}
    \leftidx{^{(d)}} R_{\alpha\beta\gamma}{}^{\delta} = f_\alpha^{~\mu} f_\beta^{~\nu} f_\gamma^{~\rho} f_\epsilon^{~\delta} R_{\mu\nu\rho}{}^{\epsilon} -K_{\alpha\gamma}K_\beta^{~\delta}+K_{\beta\gamma}K_\alpha^{~\delta},
\end{equation}
where $ R_{\mu\nu\rho}{}^{\epsilon}$ is the Riemann tensor defined on the spacetime $\mathcal{M}$ and the tensor $f_{\alpha\beta}$ is defined from the spacetime metric and the normal vector as $f_{\alpha\beta}=g_{\alpha\beta} - n_\alpha n_\beta$. This equivalence shows that the action \eqref{EHAction} is indeed Lorentz invariant and encodes the same dynamics as \eqref{EHActioncov}. 

The action \eqref{EHAction} is readily generalized by assigning different couplings to each term and including higher-order interaction terms constructed from $K_{ij}$ and $\leftidx{^{(d)}} R$. Both modifications in general lead to non-relativistic theories, since the corresponding actions cannot be expressed solely in terms of the spacetime Riemann tensor $ R_{\mu\nu\rho}{}^{\epsilon}$ and metric $g_{\mu\nu}$ by using the Gauss-Codazzi equation \eqref{GaussCodazzi}. In this work, we focus on actions
\be\label{def-equivalence-class}
S_{\rm cov}[g] = S_{\rm ADM}[\xi] \, , 
\ee
where the field content $\xi$ can be recast as a functional of the metric $g_{\mu\nu}$ and $ R_{\mu\nu\rho}{}^{\epsilon}$. 

\subsection{Lorentz-covariance violation due to the ADM decomposition}\label{SectLorentzInvarianceAnaly}
In the next step, one would like to quantize the theories \eqref{def-equivalence-class}. Typically, this proceeds by the use of the background field formalism where the fields $g_{\mu\nu}$ and $\xi$ are split into a fixed background part and fluctuations about this background. In the covariant setting, we use
\be\label{background-field-decomposition-cov}
g_{\mu\nu} = \bar{g}_{\mu\nu} + \hat{g}_{\mu\nu} \, , 
\ee
while for the ADM fields we implement
\be\label{linearsplitxi}
 \xi = \bar{\xi}+\hat{\xi}.
\ee 
Throughout the work, we adopt the notation that background fields are denoted by a bar while fluctuation fields come with a hat. The dynamical degrees of freedom are then transferred into the fluctuation fields which are quantized in the fixed, but arbitrary background \cite{Reuter:1996cp,Reuter:2019byg}. At this point, we adopt the splits \eqref{background-field-decomposition-cov} and \eqref{linearsplitxi} \emph{as the definition of the fluctuation fields} and refer to \cite{Wetterich:2024uub} for a more in-depth discussion of this point. Furthermore, we assume that the quantization of the theory is carried out using the same background geometry. 

Substituting the definitions of the fluctuation fields \eqref{background-field-decomposition-cov} and \eqref{linearsplitxi} into \eqref{metreucadm}, the assumption that the background is the same in both cases allows to derive a map between the fluctuation fields
\be\label{fluctmap}
\hat{g}_{\mu\nu} = \left( 
\begin{array}{cc}
\; \hat{g}_{00}[\bar{\xi},\hat{\xi}] \; & \; \hat{N}_j \; \\
\; \hat{N}_i \; & \; \hat{\sigma}_{ij} \;
\end{array}
\right) \, , 
\ee
where
\be\label{fluctmap00}
\begin{split}
\hat{g}_{00}[\bar{\xi},\hat{\xi}] = & \, N^2 + \sigma^{ij} N_i N_j - \bar{N}^2 - \bar{\sigma}^{ij} \bar{N}_i \bar{N}_j \\
= & \, 2 \bar{N} \hat{N} + \hat{N}^2 + \left( \bar{\sigma}^{ij} - \hat{\sigma}^{ij} + \cdots \right) \left( \bar{N}_i + \hat{N}_i \right) \left(\bar{N}_j + \hat{N}_j \right) - \bar{\sigma}^{ij} \bar{N}_i \bar{N}_j \, , 
\end{split}
\ee
and the dots in the second line represent an infinite power series in $\hat{\sigma}^{ij} \equiv \bar{\sigma}^{ik} \bar{\sigma}^{jl} \hat{\sigma}_{kl}$ arising from expanding $\sigma^{ij}$ in terms of the fluctuation field. Note that the relation between fluctuation fields is linear, except for the component $\hat{g}_{00}$. Owed to the presence of the inverse metric, this component receives contributions from all orders in the ADM fluctuations $\hat{\xi}$. For future reference, we also note that \eqref{fluctmap00} exhibits the $\mathbb{Z}_2$-symmetry
\be\label{symmetry}
N \mapsto - N \quad \Longleftrightarrow \quad \{ \, \bar{N} \, , \, \hat{N} \, \} \mapsto \{ \, - \bar{N} \, , \, - \hat{N} \, \} \, . 
\ee

In the next step, we focus on the vertices that arise as functional derivatives of the action with respect to the fluctuation fields. In the covariant formulation, the $n$-point vertices are given by the functional derivatives of the action with respect to the fluctuation field $\hat{g}_{\mu\nu}$,
\begin{equation}\label{cov-vertex}
    S^{(n)}_{\text{cov}} [\bar{g}_{\mu\nu}] \equiv \frac{\delta^n S_{\text{cov}} [\bar{g}_{\mu\nu},\hat{g}_{\mu\nu}]}{\delta \hat{g}_{\alpha\beta}^n} \Bigg|_{\hat{g}=0}.
\end{equation}
Notably, all vertices transform covariantly, as this property is inherited from the transformation behavior of the fluctuation field $\hat{g}_{\mu\nu}$. Similarly, the $n$-point vertices for the ADM fields are obtained as 
\begin{equation}\label{ADM-vertex}
    S^{(n)}_{\text{ADM}} [\bar{\xi}] = \frac{\delta^n S_{\text{ADM}}[\bar{\xi}, \hat{\xi}]}{\delta \hat{\xi}^n} \Bigg|_{\hat{\xi}=0}.
\end{equation}
Note that, in contrast to \eqref{cov-vertex}, this expression is matrix valued in field space due to the notation \eqref{ADM-fields}.

The map \eqref{fluctmap} allows to relate the vertices obtained in the two settings via the chain rule
\begin{equation}\label{RelationVertAbs}
\begin{split}
   S^{(n)}_{\text{ADM}} [\bar{\xi}] 
    = &\left( \frac{\delta \hat{g}_{\alpha_1\beta_1}}{\delta\hat{\xi}_{a_1}}\Bigg|_{\hat{\xi}=0}\cdot\cdot\cdot\frac{\delta \hat{g}_{\alpha_n\beta_n}}{\delta\hat{\xi}_{a_n}}\Bigg|_{\hat{\xi}=0}\right)\left(\frac{\delta^n S_{\text{cov}} [\bar{g}_{\mu\nu},\hat{g}_{\mu\nu}]}{\delta \hat{g}_{\alpha_1\beta_1} \cdot\cdot\cdot \delta \hat{g}_{\alpha_n\beta_n}} \Bigg|_{\hat{g}=0}\right)\\
    & +\left(\frac{\delta^2 \hat{g}_{\alpha_1\beta_1}}{\delta\hat{\xi}_{a_1} \delta \hat{\xi}_{a_2}}\Bigg|_{\hat{\xi}=0}\cdot\cdot\cdot\frac{\delta \hat{g}_{\alpha_{n-1}\beta_{n-1}}}{\delta\hat{\xi}_{a_n}}\Bigg|_{\hat{\xi}=0} \right) \left(\frac{\delta^{n-1} S_{\text{cov}} [\bar{g}_{\mu\nu},\hat{g}_{\mu\nu}]}{\delta \hat{g}_{\alpha_1\beta_1} \cdot\cdot\cdot \delta \hat{g}_{\alpha_{n-1}\beta_{n-1}}}\Bigg|_{\hat{g}=0}\right) +\cdot\cdot\cdot.
    \end{split}
\end{equation}
Here we kept the first two terms in the expression for $S^{(n)}_{\text{ADM}} [\bar{\xi}]$ for readability. This result shows that the ADM vertices at a given order $n$ is mapped to a series of covariant vertices with order not higher than $n$. Thus, a generic correlation function of the fields $\hat{\xi}$ of a specific order $n$ is equivalent to a mixture of correlation functions of $\hat{g}_{\mu\nu}$ with different orders. As a consequence, a comparison of results obtained from the ADM and covariant formalisms has to be done with care if the nonlinear relation \eqref{fluctmap00} is involved. 

\subsection{Tracing Lorentz-symmetry violation in the literature}
\label{sect.2.3}
At this point, we can trace the origin of the non-relativistic RG flows constructed in \cite{Saueressig:2023tfy, Korver:2024sam, Saueressig:2025ypi}. For this purpose, we restrict to the gauge-fixed Einstein-Hilbert actions \eqref{EHActioncov} and \eqref{EHAction} on a flat background
\be\label{background} 
\gb_{\mu\nu} = \delta_{\mu\nu} \qquad \Longleftrightarrow \qquad \, \bar{N}=1 \, , \; \bar{N}_i=0 \, , \; \bar{\sigma}_{ij}=\delta_{ij} \, . 
\ee
The quantum fluctuations on such a flat background admit a Fourier mode expansion. This property then provides a straightforward and explicit way to inspect the Lorentz symmetry through the temporal and spatial components of the momenta in the vertices with respect to the quantum fluctuations. 

We start with the following general observation. The expansion coefficients in \eqref{RelationVertAbs} are the functional derivatives of the spacetime metric fluctuations with respect to the ADM fluctuations. Since the map \eqref{fluctmap} is ultra-local, they do not introduce a momentum-dependence that could manifest itself in a breaking of Lorentz symmetry. The map \eqref{fluctmap} is nonlinear in the temporal component of the spacetime metric $\hat{g}_{\alpha\beta}$. Thus, functional derivatives of $\hat{g}_{\alpha\beta}$ with order higher than $1$ will survive only for the $00$-component. These high-order functional derivatives then single out the temporal components of the covariant vertices, giving non-covariant contributions to the ADM vertex. This shows that the non-covariant ADM vertices are the consequence of the asymmetry between the temporal and spatial components in \eqref{fluctmap}. However, as we will show next, for the second- and third-order vertices this non-covariant contributions are eliminated by the flat background and the gauge condition. For the fourth- and higher-order vertices this non-covariant feature is present in general. 

We proceed by evaluating the expansion \eqref{RelationVertAbs} order-by-order in the number of fluctuation fields. This will provide explicit examples illustrating Lorentz-covariance violation. We start with the first-order ADM vertex which is linear in the covariant vertex,
\begin{equation}
     S^{{\rm EH} \, (1)}_{\text{ADM}} [\bar{\xi}] =\left( \frac{\delta \hat{g}_{\alpha_1\beta_1}}{\delta\hat{\xi}_{a_1}}\Bigg|_{\hat{\xi}=0}\right) \left(\frac{\delta S_{\text{cov}}^{\rm EH} [\bar{g}_{\mu\nu},\hat{g}_{\mu\nu}]}{\delta\hat{g}_{\alpha_1\beta_1} }\Bigg|_{\hat{g}=0}\right).\\
\end{equation}
Since no higher-order functional derivatives of the spacetime metric fluctuation $\hat{g}_{\mu\nu}$ are involved, the first-order ADM vertex is manifestly Lorentz covariant. 

We then move to the second-order ADM vertex. The expansion coefficients contain second functional derivatives of metric,
\begin{equation}
\begin{split}
     S^{{\rm EH} \, (2)}_{\text{ADM}} [\bar{\xi}] =& \left(\frac{\delta \hat{g}_{\alpha_1\beta_1}}{\delta\hat{\xi}_{a_1}}\frac{\delta \hat{g}_{\alpha_2\beta_2}}{\delta\hat{\xi}_{a_2}}\Bigg|_{\hat{\xi}=0}\right)\left(\frac{\delta^2 S_{\text{cov}}^{\rm EH} [\bar{g}_{\mu\nu},\hat{g}_{\mu\nu}]}{\delta \hat{g}_{\alpha_1\beta_1}\delta \hat{g}_{\alpha_2\beta_2}  }\Bigg|_{\hat{g}=0}\right)\\
     &+\left(\frac{\delta^2 \hat{g}_{\alpha_1\beta_1}}{\delta\hat{\xi}_{a_1} \delta\hat{\xi}_{a_2}}\Bigg|_{\hat{\xi}=0}\right)\left(\frac{\delta S_{\text{cov}}^{\rm EH} [\bar{g}_{\mu\nu},\hat{g}_{\mu\nu}]}{\delta \hat{g}_{\alpha_1\beta_1} }\Bigg|_{\hat{g}=0}\right).
     \end{split}
\end{equation}
In principle, the second term on the right-hand-side could make the ADM vertex non-covariant. This is not the case though. The covariant vertex $\delta S_{\text{cov}}^{\rm EH}/\delta \hat{g}_{\alpha_1\beta_1}$ is momentum-independent on a flat background. Therefore, no Lorentz-symmetry breaking effect is propagated into the second-order ADM vertex. This explains why in Table 1 of the work \cite{Biemans:2017zca} the two-point vertices generated by the Einstein-Hilbert action in ADM formalism on a flat background can be Lorentz covariant.  Moreover, a similar relation between two-point vertices under a general nonlinear field transformation is derived in \cite{Wetterich:2024uub}, where the coefficient multiplying the one-point vertex is interpreted as a connection on the field space.  

The three-point ADM vertex obeys the relation
\begin{equation}\label{ADMVert3}
\begin{split}
     S^{{\rm EH} \, (3)}_{\text{ADM}} [\bar{\xi}] =& \left( \frac{\delta \hat{g}_{\alpha_1\beta_1}}{\delta \hat{\xi}_{a_1}}\frac{\delta \hat{g}_{\alpha_2\beta_2}}{\delta\hat{\xi}_{a_2}}\frac{\delta \hat{g}_{\alpha_3\beta_3}}{\delta\hat{\xi}_{a_3}}\Bigg|_{\hat{\xi}=0} \right)\left(\frac{\delta^3S_{\text{cov}}^{\rm EH} [\bar{g}_{\mu\nu},\hat{g}_{\mu\nu}]}{\delta \hat{g}_{\alpha_1\beta_1}\delta \hat{g}_{\alpha_2\beta_2} \delta \hat{g}_{\alpha_3\beta_3}  }\Bigg|_{\hat{g}=0}\right)\\
     &+\left(\frac{\delta^2 \hat{g}_{\alpha_1\beta_1}}{\delta\hat{\xi}_{a_1} \delta\hat{\xi}_{a_2}}\frac{\delta \hat{g}_{\alpha_2 \beta_2}}{\delta \hat{\xi}_{a_3}}\Bigg|_{\hat{\xi}=0}\right)\left(\frac{\delta^2 S_{\text{cov}}^{\rm EH} [\bar{g}_{\mu\nu},\hat{g}_{\mu\nu}]}{\delta \hat{g}_{\alpha_1\beta_1}\delta \hat{g}_{\alpha_2\beta_2} }\Bigg|_{\hat{g}=0}\right)\\
     &+\left(\frac{\delta^2 \hat{g}_{\alpha_1\beta_1}}{\delta\hat{\xi}_{a_1} \delta\hat{\xi}_{a_3}}\frac{\delta \hat{g}_{\alpha_2 \beta_2}}{\delta \hat{\xi}_{a_2}}\Bigg|_{\hat{\xi}=0}\right)\left(\frac{\delta^2 S_{\text{cov}}^{\rm EH} [\bar{g}_{\mu\nu},\hat{g}_{\mu\nu}]}{\delta \hat{g}_{\alpha_1\beta_1}\delta \hat{g}_{\alpha_2\beta_2} }\Bigg|_{\hat{g}=0}\right)\\
     &+\left(\frac{\delta^2 \hat{g}_{\alpha_1\beta_1}}{\delta\hat{\xi}_{a_2} \delta\hat{\xi}_{a_3}}\frac{\delta \hat{g}_{\alpha_2 \beta_2}}{\delta \hat{\xi}_{a_1}}\Bigg|_{\hat{\xi}=0}\right)\left(\frac{\delta^2 S_{\text{cov}}^{\rm EH} [\bar{g}_{\mu\nu},\hat{g}_{\mu\nu}]}{\delta \hat{g}_{\alpha_1\beta_1}\delta \hat{g}_{\alpha_2\beta_2} }\Bigg|_{\hat{g}=0}\right)\\
     &+\left(\frac{\delta^3 \hat{g}_{\alpha_1\beta_1}}{\delta \hat{\xi}_{a_1} \delta \hat{\xi}_{a_2}\delta \hat{\xi}_{a_3}}\Bigg|_{\hat{\xi}=0}\right)\left(\frac{\delta S_{\text{cov}}^{\rm EH} [\bar{g}_{\mu\nu},\hat{g}_{\mu\nu}]}{\delta \hat{g}_{\alpha_1 \beta_1}}\Bigg|_{\hat{g}=0}\right).\\
     \end{split}
\end{equation}
Here the nonlinear relation among the fluctuation fields generates the last four terms on the right-hand side. In general, this will lead to a breaking of Lorentz covariance. The gauge-fixed Einstein-Hilbert action does not generate such contributions for the following reason. In this case, the second-order covariant vertices $\delta^2 S_{\text{cov}}^{\rm EH} /\delta \hat{g}_{\alpha_1 \beta_1} \delta \hat{g}_{\alpha_2 \beta_2}$ contain the contracted four momentum only. Thus, there are no momenta which are contracted with the functional derivatives of the metric fluctuation $\hat{g}_{\alpha \beta}$. As a result, the nonlinearity of ADM decomposition does not affect the momenta in the covariant vertices in the expansion. One then concludes that the three-point vertices generated by the gauge-fixed Einstein-Hilbert action are still covariant. This argument does not carry over to a general action, since there could be momenta contracting with the functional derivatives of metric fluctuation $\hat{g}_{\alpha \beta}$ thus resulting in non-covariant contributions to the vertex.   

Now we consider the four-point ADM vertex,
\begin{equation}\label{VertADM4}
\begin{split}
     S^{{\rm EH} \, (4)}_{\text{ADM}} [\bar{\xi}] =& \left(\frac{\delta \hat{g}_{\alpha_1\beta_1}}{\delta\hat{\xi}_{a_1}}\frac{\delta \hat{g}_{\alpha_2\beta_2}}{\delta\hat{\xi}_{a_2}}\frac{\delta \hat{g}_{\alpha_3\beta_3}}{\delta\hat{\xi}_{a_3}}\frac{\delta \hat{g}_{\alpha_4\beta_4}}{\delta\hat{\xi}_{a_4}}\Bigg|_{\hat{\xi}=0}\right)\left(\frac{\delta^4  S_{\text{cov}}^{\rm EH} [\bar{g}_{\mu\nu},\hat{g}_{\mu\nu}]}{\delta \hat{g}_{\alpha_1\beta_1}\delta \hat{g}_{\alpha_2\beta_2} \delta \hat{g}_{\alpha_3\beta_3} \delta \hat{g}_{\alpha_4\beta_4}  }\Bigg|_{\hat{g}=0}\right)\\
     &+\left(\frac{\delta^2 \hat{g}_{\alpha_1\beta_1}}{\delta\hat{\xi}_{a_1} \delta\hat{\xi}_{a_2}}\frac{\delta \hat{g}_{\alpha_2 \beta_2}}{\delta \hat{\xi}_{a_3}} \frac{\delta \hat{g}_{\alpha_3 \beta_3}}{\delta \hat{\xi}_{a_4}}\Bigg|_{\hat{\xi}=0}\right) \left(\frac{\delta^3  S_{\text{cov}}^{\rm EH} [\bar{g}_{\mu\nu},\hat{g}_{\mu\nu}]}{\delta \hat{g}_{\alpha_1\beta_1}\delta \hat{g}_{\alpha_2\beta_2} \delta \hat{g}_{\alpha_3\beta_3}}\Bigg|_{\hat{g}=0}\right)+\cdot\cdot\cdot.\\
     \end{split}
\end{equation}
In addition to the four-point covariant vertex, we only keep one term including the three-point covariant vertex on the right-hand side of \eqref{VertADM4} to illustrate the Lorentz-covariance violation, as this type of terms contributes non-trivially to non-covariant vertices. These three-point covariant vertices contain the four momenta contracting with the functional derivatives of the metric fluctuation $\hat{g}_{\alpha\beta}$ even when considering the gauge-fixed Einstein-Hilbert action. The second functional derivative then selects the temporal components of these vertices thus making the four-point ADM vertices non-covariant. To see this explicitly, we consider one specific component of the covariant three-point vertices
\begin{equation}
    \delta^{\alpha_2\alpha_3} \delta^{\beta_2\beta_3} \, \frac{\delta^3 S_{\text{cov}}^{\rm EH} [\bar{g}_{\mu\nu},\hat{g}_{\mu\nu}]}{\delta \hat{g}_{\alpha_1\beta_1}\delta \hat{g}_{\alpha_2\beta_2} \delta \hat{g}_{\alpha_3\beta_3}} \sim p^{\alpha_1} p^{\beta_1}.
\end{equation}
This term is Lorentz covariant, but only its temporal component will survive from the contraction with the second functional derivative of the metric fluctuation $\hat{g}_{\alpha\beta}$ in \eqref{VertADM4}. The total four-point ADM vertices will then receive a non-covariant contribution from this part. Therefore, the computations involving these four-point vertices will yield non-covariant physical results. This explains the non-relativistic RG flow obtained in \cite{Saueressig:2023tfy, Korver:2024sam,  Saueressig:2025ypi}. 

The generation of non-covariant contributions to the vertices discussed above is summarized as a consequence of the selection implemented by the contraction of covariant vertices and higher-order functional derivatives of metric fluctuations. Meanwhile, the total action expanded in terms of the ADM fluctuations with the ADM vertices being the expansion coefficients is still Lorentz invariant. Thus, one may conclude that Lorentz-covariance violation is merely the effect of an approximation. Quantum field theory based computations typically truncate the vertex expansion at a certain level. As a result, the Lorentz symmetry cannot be fully recovered in the ADM formalism combined with a linear split. Therefore, recovering the Lorentz covariance at each order of vertices constitutes an important step in setting up computations in this framework.   

\section{Restoring Lorentz covariance in the ADM formalism}\label{NonLinearTransf}
In this section, we focus on recovering Lorentz covariance while working with the ADM fields. In the last section, we demonstrated that the violation of Lorentz covariance in the ADM vertices is rooted in the fact that the $\hat{g}_{00}$ component maps to a nonlinear combination of the ADM fields $\hat{\xi}$ while the relation between the other field components is linear. Thus, to recover the Lorentz covariance one can start by eliminating this asymmetry. This can be achieved in the two equivalent ways described in Sects.\ \ref{NonLinearTransf.1} and \ref{NonLinearTransf.2}. Explicit examples implementing these strategies are given in Sect.\ \ref{Nonlinear-examples} and we comment on the implementation of an analytic continuation to Lorentzian signature in Sect.\ \ref{analytic.cont}.

\subsection{Nonlinear field transformation of the ADM fluctuations}\label{NonLinearTransf.1}
We first investigate the possibility of making a nonlinear field transformation of the ADM variables $\xi=\{ N, N_i, \sigma_{ij} \}$. The basic idea is that the additional contributions introduced by the Jacobians of this field transformation compensate the asymmetry among different spacetime metric components under the ADM decomposition. This transformation introduces the new fields $\Xi = \{\Xi_1, \Xi_2, \cdot\cdot\cdot \}$ as the dynamical variables, 
\begin{equation}\label{transfxifull}
    \xi \mapsto \Xi (\xi).
\end{equation}
To quantize this theory with new fields, we implement the background field method for $\Xi$. A canonical choice is a linear split of $\Xi$
\begin{equation}\label{linearsplitXi}
    \Xi = \bar{\Xi}(\bar{\xi}) + \hat{\Xi} (\bar{\xi}, \hat{\xi}).
\end{equation}
Here $\bar{\Xi}$ and $\hat{\Xi} (\bar{\xi}, \hat{\xi})$ are the background and fluctuation fields for the new variables. Again $\bar{\Xi}$  should describe the same background spacetime as the one given by $\bar{\xi}$. As a result, the transformed background field $\bar{\Xi}$ is a function of the original background $\bar{\xi}$ only. The field $\hat{\Xi}$ is the fluctuation of the transformed field, and eq.\ \eqref{linearsplitXi} defines it as the difference between the full field $\Xi$ and the background $\bar{\Xi}$. Since the transformation \eqref{transfxifull} is nonlinear, the fluctuation field $\hat{\Xi}$ will depend on both $\bar{\xi}$ and $\hat{\xi}$. For a linear split of $\xi$, this leads to the following transformation for the background and fluctuation fields respectively,
\begin{equation}\label{transfxisplit}
    \begin{split}
        \bar{\xi} &\mapsto  \bar{\Xi}(\bar{\xi}) \, , \qquad
        \hat{\xi}  \mapsto \hat{\Xi} (\bar{\xi}, \hat{\xi}).
    \end{split}
\end{equation}
Next, we construct the vertices of the new fields $\hat{\Xi}$
\begin{equation}
    \begin{split}
   S^{(n)}_{\text{New}} [\bar{\Xi}] \equiv & \frac{\delta^n S[\bar{\Xi}, \hat{\Xi}]}{\delta \hat{\Xi}_{a_1} \cdot \cdot \cdot \delta \hat{\Xi}_{a_n}}\Bigg|_{\hat{\Xi}=0}.
    \end{split}
\end{equation}
These new vertices can be related to the ADM vertices by the chain rule once the inverse transformation of \eqref{transfxisplit} is known,
\begin{equation}\label{vertex-new}
    \begin{split}
   S^{(n)}_{\text{New}} [\bar{\Xi}] =& \left( \frac{\delta \hat{\xi}_{b_1}}{\delta\hat{\Xi}_{a_1}}\Bigg|_{\hat{\Xi}=0}\cdot\cdot\cdot\frac{\delta \hat{\xi}_{b_n}}{\delta\hat{\Xi}_{a_n}}\Bigg|_{\hat{\Xi}=0}\right)\left(\frac{\delta^n S_{\text{ADM}} [\bar{\xi},\hat{\xi}]}{\delta \hat{\xi}_{b_1 } \cdot\cdot\cdot \delta \hat{\xi}_{b_n }} \Bigg|_{\hat{\xi}=0}\right)\\
    & +\left(\frac{\delta^2 \hat{\xi}_{b_1}}{\delta\hat{\Xi}_{a_1} \delta \hat{\Xi}_{a_2}}\Bigg|_{\hat{\Xi}=0}\cdot\cdot\cdot\frac{\delta \hat{\xi}_{b_{n-1}}}{\delta\hat{\Xi}_{a_n}}\Bigg|_{\hat{\Xi}=0} \right) \left(\frac{\delta^{n-1} S_{\text{ADM}}  [\bar{\xi},\hat{\xi}]}{\delta \hat{\xi}_{b_1} \cdot\cdot\cdot \delta \hat{\xi}_{b_{n-1}}}\Bigg|_{\hat{\xi}=0}\right) +\cdot\cdot\cdot.
\end{split}
\end{equation}
Here, for readability, we only list the first two terms in the expansion of the new vertices. 
    
Our next step investigates the conditions on the relation \eqref{transfxisplit} arising from requiring that the new vertices are Lorentz covariant. For this purpose, we substitute the ADM vertices \eqref{RelationVertAbs} into \eqref{vertex-new}. This gives rise to the following result,
\begin{equation}\label{NewVerticesUnderFieldTrans}
    \begin{split}
   S^{(n)}_{\text{New}} [\bar{\Xi}] =& \left( \frac{\delta \hat{\xi}_{b_1}}{\delta\hat{\Xi}_{a_1}}\Bigg|_{\hat{\Xi}=0} \frac{\delta \hat{g}_{{\alpha_1}{\beta_1}}}{\delta \hat{\xi}_{b_1}} \Bigg|_{\hat{\xi}=0}\right)\cdot\cdot\cdot\left(\frac{\delta \hat{\xi}_{b_n}}{\delta\hat{\Xi}_{a_n}}\Bigg|_{\hat{\Xi}=0}\frac{\delta \hat{g}_{{\alpha_n}{\beta_n}}}{\delta \hat{\xi}_{b_n}} \Bigg|_{\hat{\xi}=0}\right)\\
   &\times\left(\frac{\delta^n S_{\text{cov}} [\bar{g}_{\mu\nu},\hat{g}_{\mu\nu}]}{\delta \hat{g}_{\alpha_1\beta_1 } \cdot\cdot\cdot \delta \hat{g}_{\alpha_n \beta_n }} \Bigg|_{\hat{g}=0}\right)\\
    & +\left(\frac{\delta \hat{\xi}_{b_1}}{\delta\hat{\Xi}_{a_1}}\frac{\delta \hat{\xi}_{b_2}}{\delta\hat{\Xi}_{a_2}}\Bigg|_{\hat{\Xi}=0}\frac{\delta^2 \hat{g}_{\alpha_1\beta_1}}{\delta \hat{\xi}_{b_1}\delta\hat{\xi}_{b_2}}\Bigg|_{\hat{\xi}=0}+\frac{\delta^2 \hat{\xi}_{b_1}}{\delta\hat{\Xi}_{a_1} \delta \hat{\Xi}_{a_2}}\Bigg|_{\hat{\Xi}=0}\frac{\delta \hat{g}_{\alpha_1\beta_1}}{\delta \hat{\xi}_{b_1}}\Bigg|_{\hat{\xi}=0}\right)\times\cdot\cdot\cdot\\
    &\times\left(\frac{\delta \hat{\xi}_{b_{n-1}}}{\delta\hat{\Xi}_{a_{n-1}}}\Bigg|_{\hat{\Xi}=0}\frac{\delta \hat{g}_{{\alpha_{n-1}}{\beta_{n-1}}}}{\delta \hat{\xi}_{b_{n-1}}} \Bigg|_{\hat{\xi}=0}\right)\left(\frac{\delta^{n-1} S_{\text{cov}} [\bar{g}_{\mu\nu},\hat{g}_{\mu\nu}]}{\delta \hat{g}_{\alpha_1\beta_1} \cdot\cdot\cdot\delta \hat{g}_{\alpha_{n-1}\beta_{n-1}}}\Bigg|_{\hat{g}=0}\right)\\
    &+\left( \frac{\delta \hat{\xi}_{b_1}}{\delta\hat{\Xi}_{a_1}}\frac{\delta \hat{\xi}_{b_2}}{\delta\hat{\Xi}_{a_2}}\frac{\delta \hat{\xi}_{b_3}}{\delta\hat{\Xi}_{a_3}}\Bigg|_{\hat{\Xi}=0}\frac{\delta^3 \hat{g}_{\alpha_1\beta_1}}{\delta \hat{\xi}_{b_1}\delta\hat{\xi}_{b_2}\delta\hat{\xi}_{b_3}}\Bigg|_{\hat{\xi}=0}+\frac{\delta^2 \hat{\xi}_{b_1}}{\delta\hat{\Xi}_{a_1} \delta \hat{\Xi}_{a_2}}\frac{\delta \hat{\xi}_{b_2}}{\delta\hat{\Xi}_{a_3}}\Bigg|_{\hat{\Xi}=0}\frac{\delta^2 \hat{g}_{\alpha_1\beta_1}}{\delta \hat{\xi}_{b_1}\delta \hat{\xi}_{b_2}}\Bigg|_{\hat{\xi}=0} \right.\\
    &\hphantom{+ ()}+\frac{\delta^2 \hat{\xi}_{b_1}}{\delta\hat{\Xi}_{a_1} \delta \hat{\Xi}_{a_3}}\frac{\delta \hat{\xi}_{b_2}}{\delta\hat{\Xi}_{a_2}}\Bigg|_{\hat{\Xi}=0}\frac{\delta^2 \hat{g}_{\alpha_1\beta_1}}{\delta \hat{\xi}_{b_1} \delta \hat{\xi}_{b_2}}\Bigg|_{\hat{\xi}=0}+\frac{\delta^2 \hat{\xi}_{b_1}}{\delta\hat{\Xi}_{a_2} \delta \hat{\Xi}_{a_3}}\frac{\delta \hat{\xi}_{b_2}}{\delta\hat{\Xi}_{a_1}}\Bigg|_{\hat{\Xi}=0}\frac{\delta^2 \hat{g}_{\alpha_1\beta_1}}{\delta \hat{\xi}_{b_1}\delta \hat{\xi}_{b_2}}\Bigg|_{\hat{\xi}=0}\\
    &\hphantom{+ ()}\left. +\frac{\delta^3 \hat{\xi}_{b_1}}{\delta\hat{\Xi}_{a_1}\delta\hat{\Xi}_{a_2} \delta \hat{\Xi}_{a_3}}\Bigg|_{\hat{\Xi}=0}\frac{\delta \hat{g}_{{\alpha_1}{\beta_1}}}{\delta \hat{\xi}_{b_1}} \Bigg|_{\hat{\xi}=0}\right)\times\cdot\cdot\cdot\\
    &\times\left(\frac{\delta \hat{\xi}_{b_{n-2}}}{\delta\hat{\Xi}_{a_{n-2}}}\Bigg|_{\hat{\Xi}=0}\frac{\delta \hat{g}_{{\alpha_{n-2}}{\beta_{n-2}}}}{\delta \hat{\xi}_{b_{n-2}}} \Bigg|_{\hat{\xi}=0}\right)\left(\frac{\delta^{n-2} S_{\text{cov}} [\bar{g}_{\mu\nu},\hat{g}_{\mu\nu}]}{\delta \hat{g}_{\alpha_1\beta_1} \cdot\cdot\cdot\delta \hat{g}_{\alpha_{n-2}\beta_{n-2}}}\Bigg|_{\hat{g}=0}\right) +\cdot\cdot\cdot.
    \end{split}
\end{equation}
Again, only the first few terms are kept to illustrate the structure of the new vertices. We notice that after introducing the new fields $\hat{\Xi}$ two types of functional derivatives are involved in the prefactors in front of the covariant vertices: those of spacetime metric fluctuations $\hat{g}_{\alpha\beta}$ with respect to ADM fluctuations $\hat{\xi}$ and those of ADM fluctuations $\hat{\xi}$ with respect to new field fluctuations $\hat{\Xi}$. Both functional derivatives can be higher than first order because the field transformation \eqref{transfxisplit} can be nonlinear. Moreover, following the discussion in the last subsection, both types of functional derivatives will generate non-covariant contributions to the new vertices. This feature then provides insight into recovering the Lorentz covariance in the vertices. One could try to construct a field transformation from the ADM fields to the new fields such that non-covariant contributions from the ADM decomposition can be canceled by this field transformation exactly. More explicitly, this strategy requires that there is always a counter term in the functional derivatives of the ADM fluctuations to eliminate the non-covariant component from the functional derivatives of the spacetime metric fluctuations. As a result, only the Lorentz-covariant components survive, and one retains Lorentz covariance in the new vertices $S^{(n)}_{\text{New}} [\bar{\Xi}]$. Explicit constructions of such transformations will be given in Sect.\ \ref{Nonlinear-examples}.  

\subsection{Nonlinear background field decomposition}\label{NonLinearTransf.2}
An alternative way to achieve Lorentz covariance is to employ the background field method with a nonlinear split (NLS):
\begin{equation}
    \xi = \bar{\xi} + \hat{f}_\xi(\bar{\xi}, \hat{\xi}).
\end{equation}
The fluctuation field $\hat{f}_\xi (\bar{\xi}, \hat{\xi})$ is a nonlinear function of the ADM fluctuations $\hat{\xi}$ which may also depend on the background field $\bar{\xi}$. The nonlinear split introduces an additional Jacobian in the relation between the covariant vertices \eqref{cov-vertex} and the ADM vertices \eqref{ADM-vertex}. Taking these Jacobians into account, the relation \eqref{RelationVertAbs} turns into
\begin{equation}\label{newverticenonlinearsplit}
    \begin{split}
        S^{(n)}_{\text{NLS}} [\bar{\xi}] 
        = &\left(\left(\frac{\delta \hat{f}_{\xi_{b_1}}}{\delta \hat{\xi}_{a_1}} \Bigg|_{\hat{\xi}=0}\frac{\delta \hat{g}_{\alpha_1\beta_1}}{\delta \hat{f}_{\xi_{b_1}}}\Bigg|_{\hat{f}=0}\right)\cdot\cdot\cdot\left(\frac{\delta \hat{f}_{\xi_{b_n}}}{\delta \hat{\xi}_{a_n}}\Bigg|_{\hat{\xi}=0}\frac{\delta \hat{g}_{\alpha_n\beta_n}}{\delta \hat{f}_{\xi_{b_n}}}\Bigg|_{\hat{f}=0}\right)\right)\\
        &\times\left(\frac{\delta^n S_{\text{cov}} [\bar{g}_{\mu\nu},\hat{g}_{\mu\nu}]}{\delta \hat{g}_{\alpha_1\beta_1} \cdot\cdot\cdot \delta \hat{g}_{\alpha_n\beta_n}} \Bigg|_{\hat{g}=0}\right)\\
         & +\left(\left(\frac{\delta \hat{f}_{\xi_{b_1}}}{\delta \hat{\xi}_{a_1}}  \frac{\delta \hat{f}_{\xi_{b_2}}}{\delta \hat{\xi}_{a_2}} \Bigg|_{\hat{\xi}=0}\frac{\delta^2 \hat{g}_{\alpha_1\beta_1}}{\delta \hat{f}_{\xi_{b_1}} \delta \hat{f}_{\xi_{b_2}}}\Bigg|_{\hat{f}=0}+\frac{\delta^2 \hat{f}_{\xi_{b_1}}}{\delta \hat{\xi}_{a_1} \delta \hat{\xi}_{a_2}} \Bigg|_{\hat{\xi}=0}\frac{\delta \hat{g}_{\alpha_1\beta_1}}{\delta \hat{f}_{\xi_{b_1}}}\Bigg|_{\hat{f}=0}\right) \times\cdot\cdot\cdot \right.\\
         &\left.\times\left(\frac{\delta \hat{f}_{\xi_{b_{n}}}}{\delta \hat{\xi}_{a_n}}\Bigg|_{\hat{\xi}=0}\frac{\delta \hat{g}_{\alpha_{n-1}\beta_{n-1}}}{\delta \hat{f}_{\xi_{b_{n}}}}\Bigg|_{\hat{f}=0} \right)\right) \left(\frac{\delta^{n-1} S_{\text{cov}} [\bar{g}_{\mu\nu},\hat{g}_{\mu\nu}]}{\delta \hat{g}_{\alpha_1\beta_1} \cdot\cdot\cdot \delta  \hat{g}_{\alpha_{n-1}\beta_{n-1}}}\Bigg|_{\hat{g}=0}\right)\\
         &+\left( \frac{\delta \hat{f}_{\xi_{b_1}}}{\delta\hat{\xi}_{a_1}}\frac{\delta \hat{f}_{\xi_{b_2}}}{\delta\hat{\xi}_{a_2}}\frac{\delta \hat{f}_{\xi_{b_3}}}{\delta\hat{\xi}_{a_3}}\Bigg|_{\hat{\xi}=0}\frac{\delta^3 \hat{g}_{\alpha_1\beta_1}}{\delta \hat{f}_{\xi_{b_1}}\delta\hat{f}_{\xi_{b_2}}\delta\hat{f}_{\xi_{b_3}}}\Bigg|_{\hat{f}=0}+\frac{\delta^2 \hat{f}_{\xi_{b_1}}}{\delta\hat{\xi}_{a_1} \delta \hat{\xi}_{a_2}}\frac{\delta \hat{f}_{\xi_{b_2}}}{\delta\hat{\xi}_{a_3}}\Bigg|_{\hat{\xi}=0}\frac{\delta^2 \hat{g}_{\alpha_1\beta_1}}{\delta \hat{f}_{\xi_{b_1}}\delta \hat{f}_{\xi_{b_2}}}\Bigg|_{\hat{f}=0} \right.\\
         &\hphantom{+ ()}+\frac{\delta^2 \hat{f}_{\xi_{b_1}}}{\delta\hat{\xi}_{a_1} \delta \hat{\xi}_{a_3}}\frac{\delta \hat{f}_{\xi_{b_2}}}{\delta\hat{\xi}_{a_2}}\Bigg|_{\hat{\xi}=0}\frac{\delta^2 \hat{g}_{\alpha_1\beta_1}}{\delta \hat{f}_{\xi_{b_1}}\delta \hat{f}_{\xi_{b_2}}}\Bigg|_{\hat{f}=0}+\frac{\delta^2 \hat{f}_{\xi_{b_1}}}{\delta\hat{\xi}_{a_2} \delta \hat{\xi}_{a_3}}\frac{\delta \hat{f}_{\xi_{b_2}}}{\delta\hat{\xi}_{a_1}}\Bigg|_{\hat{\xi}=0}\frac{\delta^2 \hat{g}_{\alpha_1\beta_1}}{\delta \hat{f}_{\xi_{b_1}}\delta \hat{f}_{\xi_{b_2}}}\Bigg|_{\hat{f}=0}\\
         &\hphantom{+ ()}\left. +\frac{\delta^3 \hat{f}_{\xi_{b_1}}}{\delta\hat{\xi}_{a_1}\delta\hat{\xi}_{a_2} \delta \hat{\xi}_{a_3}}\Bigg|_{\hat{\xi}=0}\frac{\delta \hat{g}_{{\alpha_1}{\beta_1}}}{\delta \hat{f}_{\xi_{b_1}}} \Bigg|_{\hat{f}=0}\right)\times\cdot\cdot\cdot\\
        &\times\left(\frac{\delta \hat{f}_{\xi_{b_{n-2}}}}{\delta\hat{\xi}_{a_{n-2}}}\Bigg|_{\hat{\xi}=0}\frac{\delta \hat{g}_{{\alpha_{n-2}}{\beta_{n-2}}}}{\delta \hat{f}_{\xi_{b_{n-2}}}} \Bigg|_{\hat{f}=0}\right)\left(\frac{\delta^{n-2} S_{\text{cov}} [\bar{g}_{\mu\nu},\hat{g}_{\mu\nu}]}{\delta \hat{g}_{\alpha_1\beta_1} \cdot\cdot\cdot\delta \hat{g}_{\alpha_{n-2}\beta_{n-2}}}\Bigg|_{\hat{g}=0}\right) +\cdot\cdot\cdot.
    \end{split}
\end{equation}
Here again we only keep the first few terms to illustrate the structure of $S^{(n)}_{\text{NLS}}$, and omit the remaining ones for readability. Comparing \eqref{newverticenonlinearsplit} to \eqref{NewVerticesUnderFieldTrans}, we notice that $S^{(n)}_{\text{NLS}} [\bar{\xi}]$ and $S^{(n)}_{\text{New}}[\bar{\Xi}]$ have the same structure. The prefactors multiplying the covariant vertices again contain two types of functional derivatives, the ones of $\hat{g}_{\mu\nu}$ with respect to $\hat{f}_\xi$ and the ones of $\hat{f}_\xi$ with respect to $\hat{\xi}$. Even more strikingly, they become identical when swapping notation
\be\label{fieldmap}
    \left\{ \, \hat{\xi} \, , \,  \hat{\Xi} \, \right\} \qquad \Longleftrightarrow \qquad \left\{ \, \hat{f}_\xi \, , \, \hat{\xi} \,  \right\} \, . 
\ee
Retaining Lorentz covariance then boils down to finding suitable functionals $\hat{f}_\xi$. Thus, any strategy to eliminate the non-covariant contributions from the ADM vertices by the functional derivatives of $\hat{\Xi}$ is again applicable. We then continue our discussion based on the conventions introduced in the context of field redefinitions, keeping this equivalence in mind. 

\subsection{Field reparametrizations leading to Lorentz covariance}
\label{Nonlinear-examples}
We proceed by constructing explicit expressions for the transformation $\hat{\Xi}(\bar{\xi}, \hat{\xi})$. We require that the functional derivatives of $\hat{\xi}$ with respect to $\hat{\Xi}$ lead to covariant vertices $S^{(n)}_{\text{New}} [\bar{\Xi}]$. This requirement does not fix the functional $\hat{\Xi}(\bar{\xi}, \hat{\xi})$ uniquely. This is readily concluded from the split \eqref{background-field-decomposition-cov}. Replacing $\hat{g}_{\mu\nu}$ by a general functional of the fluctuation field sharing the same symmetries will again lead to a vertex structure that is Lorentz covariant. Based on this insight, we limit the scope of explicit constructions to two specific examples.

\subsubsection{Fluctuation fields motivated by the covariant formulation}
\label{sect.3.3.1}
We start by requiring that the terms containing the functional derivatives of $\hat{f}_{\xi}$ or $\hat{g}_{\mu\nu}$ of order higher than one in the new vertices \eqref{NewVerticesUnderFieldTrans} vanish. Applying this requirement to the second term in the expression \eqref{NewVerticesUnderFieldTrans}  yields the condition
\begin{equation}\label{ConstructFromSecondTerm}
    \left(\frac{\delta \hat{\xi}_{b_1}}{\delta\hat{\Xi}_{a_1}}\frac{\delta \hat{\xi}_{b_2}}{\delta\hat{\Xi}_{a_2}}\Bigg|_{\hat{\Xi}=0}\frac{\delta^2 \hat{g}_{\alpha_1\beta_1}}{\delta \hat{\xi}_{b_1} \delta\hat{\xi}_{b_2}}\Bigg|_{\hat{\xi}=0}+\frac{\delta^2 \hat{\xi}_{b_1}}{\delta\hat{\Xi}_{a_1} \delta \hat{\Xi}_{a_2}}\Bigg|_{\hat{\Xi}=0}\frac{\delta \hat{g}_{\alpha_1\beta_1}}{\delta \hat{\xi}_{b_1}}\Bigg|_{\hat{\xi}=0}\right)=0.
\end{equation} 
We then analyze the components of this equation where at least one of the indices $\alpha_1, \beta_1$ is spatial. Recalling that the relation \eqref{fluctmap} is nonlinear in the component $\hat{g}_{00}$ only, equation \ \eqref{ConstructFromSecondTerm} simplifies to 
\begin{equation}
    \begin{split}
        \frac{\delta^2 \hat{\xi}_{b_1}}{\delta\hat{\Xi}_{a_1} \delta \hat{\Xi}_{a_2}}\Bigg|_{\hat{\Xi}=0}\frac{\delta \hat{g}_{ij}}{\delta \hat{\xi}_{b_1}}\Bigg|_{\hat{\xi}=0}&=0 \, ,\quad
        \frac{\delta^2 \hat{\xi}_{b_1}}{\delta\hat{\Xi}_{a_1} \delta \hat{\Xi}_{a_2}}\Bigg|_{\hat{\Xi}=0}\frac{\delta \hat{g}_{0i}}{\delta \hat{\xi}_{b_1}}\Bigg|_{\hat{\xi}=0}=0.
    \end{split}
\end{equation}
Substituting the functional derivatives of $\hat{g}_{\alpha\beta}$ gives the following equations for the functional derivatives of the ADM fluctuations,
\begin{equation}\label{addcondEqForNiAndSig}
    \begin{split}
        \frac{\delta^2 \hat{\sigma}_{ij}}{\delta\hat{\Xi}_{a_1} \delta \hat{\Xi}_{a_2}}\Bigg|_{\hat{\Xi}=0}=0,\quad\quad
        \frac{\delta^2 \hat{N}_{i}}{\delta\hat{\Xi}_{a_1} \delta \hat{\Xi}_{a_2}}\Bigg|_{\hat{\Xi}=0}=0.
    \end{split}
\end{equation}
This result implies that the fluctuation of the spatial metric and the shift vector should be linear in the new fluctuations when truncating the expansion at quadratic order in the new fluctuations. We can then take the spatial metric fluctuation and the shift vector fluctuation as two components of the new fluctuations for simplicity, with the explicit transformation being
\begin{equation}\label{FieldTransSigNiTo2ndOrder}
    \begin{split}
        \hat{\sigma}_{ij} = \hat{\sigma}'_{ij} + \mathcal{O}(\hat{\Xi}^3), \quad \quad
        \hat{N}_i=\hat{N}'_i+\mathcal{O}(\hat{\Xi}^3) \, .
    \end{split}
\end{equation}
Here we used the primes to denote the fields making up $\hat{\Xi}$ in order to distinguish them from the fluctuation fields in $\hat{\xi}$. At this stage, $\hat{\Xi}$ still misses one scalar degree of freedom which we denote as $\hat{\chi}$. The set of new fields is then denoted as 
\be\label{newfieldsexp}
\hat{\Xi}=\{\hat{\chi},\hat{N}'_i,\hat{\sigma}'_{ij}\} \, .
\ee 
The transformation from the fluctuation of the lapse function $\hat{N}$ to the new fields $\hat{\Xi}$ can be derived from the $\hat{g}_{00}$ component of the equation \eqref{ConstructFromSecondTerm},  
\begin{equation}\label{ConditionOng00}
    \left(\frac{\delta \hat{\xi}_{b_1}}{\delta\hat{\Xi}_{a_1}}\frac{\delta \hat{\xi}_{b_2}}{\delta\hat{\Xi}_{a_2}}\Bigg|_{\hat{\Xi}=0}\frac{\delta^2 \hat{g}_{00}}{\delta \hat{\xi}_{b_1}\delta\hat{\xi}_{b_2}}\Bigg|_{\hat{\xi}=0}+\frac{\delta^2 \hat{\xi}_{b_1}}{\delta\hat{\Xi}_{a_1} \delta \hat{\Xi}_{a_2}}\Bigg|_{\hat{\Xi}=0}\frac{\delta \hat{g}_{00}}{\delta \hat{\xi}_{b_1}}\Bigg|_{\hat{\xi}=0}\right)=0.
\end{equation}
At this point we specialize to the flat background \eqref{background}. Eq.\ \eqref{ConditionOng00} then reduces to
\begin{equation}\label{ConditionOng00flatbg}
    \left(\frac{\delta \hat{N}}{\delta\hat{\Xi}_{a_1}}\frac{\delta \hat{N}}{\delta\hat{\Xi}_{a_2}}\Bigg|_{\hat{\Xi}=0}\frac{\delta^2 \hat{g}_{00}}{\delta \hat{N}^2}\Bigg|_{\hat{\xi}=0}+\frac{\delta \hat{N}_i}{\delta\hat{\Xi}_{a_1}}\frac{\delta \hat{N}_j}{\delta\hat{\Xi}_{a_2}}\Bigg|_{\hat{\Xi}=0}\frac{\delta^2 \hat{g}_{00}}{\delta \hat{N}_i \delta \hat{N}_j}\Bigg|_{\hat{\xi}=0}+\frac{\delta^2 \hat{N}}{\delta\hat{\Xi}_{a_1} \delta \hat{\Xi}_{a_2}}\Bigg|_{\hat{\Xi}=0}\frac{\delta \hat{g}_{00}}{\delta \hat{N}}\Bigg|_{\hat{\xi}=0}\right)=0.
\end{equation}
Substituting the map \eqref{fluctmap}, we see that a particular solution giving $\hat{N}$ as a function of $\hat{\Xi}$ is
\begin{equation}\label{FieldTransNTo2ndOrder}
    \hat{N}=\frac{1}{2} \hat{\chi}-\frac{1}{8}\hat{\chi}^2-\frac{1}{2}\hat{N}'_i \hat{N}'^{i}+\mathcal{O}(\hat{\Xi}^3).
\end{equation}
Here the spatial indices are raised and lowered with the background metric $\delta_{ij}$ on the spatial hypersurface.
The expressions \eqref{FieldTransSigNiTo2ndOrder} and \eqref{FieldTransNTo2ndOrder} constitute the field transformation from the ADM fluctuations $\hat{\xi}$ to the new fluctuations $\hat{\Xi}$, truncated at quadratic order in $\hat{\Xi}$. 

Analyzing vertices of higher order allows to systematically determine the higher-order terms in this map. Including information up to the four-point vertices extends this result in\footnote{Since the RG computation carried out in this work does not require vertices of order five and higher, this result is sufficient for our purpose.}  
\begin{equation}\label{TransFromADMToNew}
    \begin{split}
        \hat{\sigma}_{ij} =& \hat{\sigma}'_{ij} + \mathcal{O}(\hat{\Xi}^5), \\
        \hat{N}_i=&\hat{N}'_i+\mathcal{O}(\hat{\Xi}^5),\\
        \hat{N} =&  \frac{1}{2}\hat{\chi}- \frac{1}{8}\hat{\chi}^2+\frac{1}{16}\hat{\chi}^3-\frac{5}{128}\hat{\chi}^4-\frac{1}{2}\hat{N}'^i\hat{N}'_i+\frac{1}{4}\hat{\chi}\hat{N}'^i\hat{N}'_i-\frac{3}{16}\hat{\chi}^2\hat{N}'_i\hat{N}'^i\\
    &-\frac{1}{8}\hat{N}'_i\hat{N}'^i\hat{N}'_j\hat{N}'^j+\frac{1}{2}\hat{N}'^i\hat{N}'^j\hat{\sigma}'_{ij}-\frac{1}{4}\hat{\chi}\hat{N}'^i\hat{N}'^j\hat{\sigma}'_{ij}-\frac{1}{2}\hat{N}'^i\hat{N}'^j\hat{\sigma}_i^{~k}\hat{\sigma}'_{jk} + \mathcal{O}(\hat{\Xi}^5).
    \end{split}
\end{equation} 
The first two expressions reveal that the fluctuations of the spatial metric and shift vector remain unchanged when including terms up to the fourth order in the fluctuations. Thus, in the remaining part of this paper we will omit the prime and will not distinguish the fluctuations of the spatial metric and shift vector from their transformed counterparts. Now the quantum fluctuations of the theory are encoded in the set $\hat{\Xi} =\{ \hat{\chi}, \hat{N}_i, \hat{\sigma}_{ij}\}$. We will show that the new fields indeed give rise to a Lorentz-invariant RG flow in Sect \ref{ExampleOfTwoPointFlow}.  

We close the construction with the following observation. Starting from \eqref{fluctmap}, one can verify that the transformation from the ADM fields to the new fields \eqref{TransFromADMToNew} can be derived as the inverse of 
\begin{equation}\label{InverseFiledTrans}
\begin{split}
    \hat{\chi}&=N^2+N_i N_j \sigma^{ij}-\bar{N}^2-\bar{N}_i\bar{N_j}\bar{\sigma}^{ij},\\
    \bar{\chi}&=\bar{N}^2+\bar{N}_i\bar{N_j}\bar{\sigma}^{ij} \, ,
\end{split}
\end{equation}
with the shift vector and the spatial metric remaining unchanged in the transformation. Thus the set $\hat{\Xi} =\{ \hat{\chi}, \hat{N}_i, \hat{\sigma}_{ij}\}$ is identical to the metric fluctuations $\hat{g}_{\mu\nu}$. This establishes that our approach is able to retain the covariant metric fluctuation while keeping the foliation structure imprinted by the ADM fields $\xi$.

\subsubsection{Fluctuation fields motivated by the Weyl decomposition}
The construction leading to \eqref{ConditionOng00flatbg} essentially assumed that the relation between the fluctuations in the shift vector and spatial metric in the old and new variables is linear. In this section, we give an alternative parameterization of the fluctuation fields thereby highlighting the non-uniqueness of the previous construction. The construction is tailored to a flat background, so we tacitly make this assumption throughout the construction.

We start from the spacetime metric in the covariant formulation and rearrange its degrees of freedom according to
\begin{equation}\label{conformalparam}
\begin{split}
    g_{\mu\nu} &\mapsto B (\delta_{\mu\nu}+q_{\mu\nu}).
\end{split}
\end{equation}
Thus, we are working with the new fields $\Pi=\{B,q_{\mu\nu}\}$ where $q_{\mu\nu}$ is a four-dimensional traceless tensor satisfying $\delta^{\mu\nu} q_{\mu\nu}=0$. Next, we impose the linear split for the metric fluctuations \eqref{background-field-decomposition-cov} and the new field variables,
\be\label{Bsplit}
\begin{split}
B = & \, \bar{B} + \hat{B} \, , \qquad q_{\alpha\beta} = \bar{q}_{\alpha\beta} + \hat{q}_{\alpha\beta} \, , 
\end{split} 
\ee
and collect the background and fluctuation fields in $\bar{\Pi} = \{ \, \bar{B} \, , \, \bar{q}_{\alpha\beta} \, \}$ and $\hat{\Pi} = \{ \, \hat{B} \, , \, \hat{q}_{\alpha\beta} \, \}$, respectively. The flat background condition implies
\be 
\bar{g}_{\alpha\beta} = \delta_{\alpha\beta} \quad \Longleftrightarrow \quad \, \bar{B}=1 \, , \; \bar{q}_{\mu\nu}=0 \, . 
\ee
The relation among the fluctuation fields is then found as
\begin{equation}\label{RelationGandPiFluc}
\begin{split}
    \hat{g}_{\mu\nu} &\mapsto \hat{B} (\delta_{\mu\nu}+\hat{q}_{\mu\nu})+\hat{q}_{\mu\nu} \, . 
\end{split}
\end{equation}
This transformation treats all the spacetime indices equally. Thus, the selection of non-covariant contributions via specific spacetime indices will not happen when relating the vertices with respect to $\hat{\Pi}$ to the vertices with respect to $\hat{g}_{\mu\nu}$. This can be verified from the expansion coefficients appearing in the chain rule,
\begin{equation}
\begin{split}
    \frac{\delta \hat{g}_{\mu\nu}}{\delta \hat{B}}\Bigg|_{\hat{\Pi}=0}&=\delta_{\mu\nu},\\
    \frac{\delta \hat{g}_{\mu\nu}}{\delta \hat{q}_{\alpha\beta}}\Bigg|_{\hat{\Pi}=0}&=\frac{1}{2}(\delta_{\mu}^\alpha\delta_\nu^\beta+\delta_{\mu}^\beta\delta_\nu^\alpha)-\frac{1}{4}\delta_{\mu\nu}\delta^{\alpha\beta},\\
\frac{\delta^2 \hat{g}_{\mu\nu}}{\delta \hat{B}\delta \hat{q}_{\alpha\beta}}\Bigg|_{\hat{\Pi}=0}&=\frac{1}{2}(\delta_{\mu}^\alpha\delta_\nu^\beta+\delta_{\mu}^\beta\delta_\nu^\alpha)-\frac{1}{4}\delta_{\mu\nu}\delta^{\alpha\beta}.
\end{split}
\end{equation}  
These coefficients are just the Kronecker delta and the traceless projection tensor in four-dimensional flat spacetime. As a result, they will not introduce any non-covariant contributions in the vertices with respect to the field $\hat{\Pi}$. 

Finally, we seek to interpret the fluctuation fields $\hat{\Pi}$ as composite fields built from the ADM fields. Combining eqs.\ \eqref{metreucadm} and \eqref{conformalparam} yields the relation
\begin{equation}\label{BilinearTransFluc}
\begin{split}
    {\sigma}_{ij} &\mapsto B (\delta_{ij}+q_{ij}),\\
    {N}_i &\mapsto B q_{0 i} ,\\
    {N}^2 &\mapsto B(1+q_{00})-B \, q_{0i} \, q_{0j} \, \mathcal{Q}^{ij}.
\end{split}
\end{equation} 
The term $\mathcal{Q}^{ij}$ is defined as the inverse of $\delta_{ij}+q_{ij}$, 
\begin{equation}
    \mathcal{Q}^{ij} (\delta_{jk}+q_{jk})= \delta^i_k.
\end{equation} 
Substituting the linear splits and solving for the fluctuation fields $\hat{\xi}$ then yields the analogue of \eqref{TransFromADMToNew}
\be\label{Pihatmap}
\begin{split} 
\hat{\sigma}_{ij} = & \, \hat{q}_{ij} + \hat{B} \left( \delta_{ij} +  \hat{q}_{ij} \right) \, , \\ 
\hat{N}_i = & \,  \left( 1 + \hat{B} \right) \, \hat{q}_{0i} \, , \\
\hat{N} = & \, \left( 1 + \hat{B} \right)^{1/2} 
\left( 1 + \hat{q}_{00} - \hat{q}_{0i} \, \hat{q}_{0j} \, \mathcal{Q}^{ij} \right)^{1/2} - 1 \, . 
\end{split}
\ee
This map then provides another field redefinition of the fluctuation fields whose vertices transform in a Lorentz-covariant way. In the language of \ \eqref{ConstructFromSecondTerm} this generalizes the previous solution by dropping the assumption that \eqref{ConstructFromSecondTerm} vanishes and imposing this constraint starting from the next term in the hierarchy \eqref{NewVerticesUnderFieldTrans} only. This results in the main difference from the previous construction that the fluctuations in the spatial metric are no longer identified.

The fluctuation fields $\hat{\Pi}$ have been investigated in the covariant cases \cite{deBerredo-Peixoto:2000vzo,Salvio:2017qkx} and are referred to as the conformal parametrization of the metric. Furthermore, one can go beyond the bilinear construction and consider a more complicated structure for the relation between the fluctuations of the new fields $\hat{\Pi}$ and metric fluctuation $\hat{g}_{\mu\nu}$. One example can be given in terms of the exponential functions of $\hat{B}$ and $\hat{q}_{\mu\nu}$
\begin{equation}\label{WeylFluTran}
\hat{g}_{\mu\nu} \mapsto e^{\hat{B}} \left( e^{\hat{q}}\right)_{\mu\nu}-\delta_{\mu\nu}.
\end{equation}
This transformation has been considered in \cite{Kawai:1992np,Kawai:1993mb} and can be found to coincide with the Weyl decomposition with an exponential split as the background field method \cite{deLeonArdon:2017qzg, Martini:2021slj}. In particular, expanding each exponential in the transformation \eqref{WeylFluTran} separately to the first order in the corresponding argument, the transformation \eqref{WeylFluTran} recovers the relation \eqref{RelationGandPiFluc}. This transformation also treats all the spacetime indices equally and therefore is expected to again lead to a covariant vertex structure. 

At this point, it is worthwhile to compare the sets of fields introduced in this section. In addition to the spacetime metric $g_{\mu\nu}$ and the ADM fields $\xi$ we considered two sets of fields, ${\Xi}$ and $\Pi$. From the viewpoint of fluctuations in the ADM formalism the fluctuations associated with the new field variables can be considered as nonlinear composite fields made from the fields $\hat{\xi}$. The sets $\hat{\Xi}$ and $\hat{\Pi}$ are distinguished from the ADM set in the sense that their vertices are Lorentz covariant. The distinction between different sets of fields related by the field transformation has been discussed for the general case in the work \cite{Wetterich:2024uub} where it is pointed out that some field transformations may discard important information of the theory especially when they are combined with truncations of the RG flow. Our investigation serves as an explicit supplement to this argument. While all formulations carry the same degrees of freedom, the new composite fields retain the symmetry properties of the theory when a vertex expansion is involved as an approximation.
 
\subsection{Analytic continuation of the composite fields to Lorentzian signature}\label{analytic.cont}

In addition to retaining Lorentz symmetry, the use of composite fields offers the possibility of performing an analytic continuation to Lorentzian signature. In the ADM formalism, this analytic continuation can be easily implemented by the following parametrization of the lapse function \cite{Baldazzi:2018mtl, Banerjee:2022xvi, Banerjee:2024tap, Saueressig:2025ypi},
\begin{equation}
    {N} \mapsto \sqrt{\epsilon} {N},
\end{equation}
with $\epsilon$ being a parameter interpolating between Euclidean and Lorentzian spacetime by taking values of $1$ and $-1$, respectively. This element is easily incorporated in the composite fields using the parametric transformation of the new fields \eqref{InverseFiledTrans}
\begin{equation}\label{WickRotationOfNewFields}
    \begin{split}
        \bar{\Xi}(\bar{N}, \bar{N}_i, \bar{\sigma}_{ij}) &\mapsto \bar{\Xi}( \sqrt{\epsilon} ~\bar{N},\bar{N}_i, \bar{\sigma}_{ij}),\\
       \hat{\Xi}(\bar{N}, \bar{N}_i, \bar{\sigma}_{ij}; \hat{N}, \hat{N}_i, \hat{\sigma}_{ij}) &\mapsto {\hat{\Xi}}( \sqrt{\epsilon} ~\bar{N},\bar{N}_i, \bar{\sigma}_{ij}; \sqrt{\epsilon} ~\hat{N}, \hat{N}_i, \hat{\sigma}_{ij}).
    \end{split}
\end{equation}
Such an implementation of the Wick rotation by parameterizing the fields is independent of the choice of the coordinate system \cite{Baldazzi:2018mtl}. In addition, the parameterization \eqref{WickRotationOfNewFields} together with the field transformation \eqref{transfxisplit} can help to generate covariant, $\epsilon$-dependent propagators and vertices from the action in the ADM formalism. This will provide a direct and reliable comparison between covariant quantum gravity theories with Euclidean and Lorentzian backgrounds. Since in this work we focus on recovering the Lorentz symmetry for the Euclidean case, the issue of Wick rotation and Lorentzian signature quantum gravity will be considered in future work and we just remark that, in order to avoid that the composite fields becoming complex, it is essential that the map \eqref{WickRotationOfNewFields} respects the $\mathbb{Z}_2$-symmetry \eqref{symmetry}. 

\section{Lorentz invariant flows on foliated spacetime}\label{ExampleOfTwoPointFlow}
In this section, we evaluate the RG flow for the graviton two-point function using the composite fields ${\hat{\Xi}=\{ \hat{\chi}, \hat{N}_i, \hat{\sigma}_{ij}\} }$ based on the functional renormalization group (FRG) \cite{Wetterich:1992yh,Morris1994,Reuter:1996cp,Rechenberger:2012dt}. We will first review the FRG in Sect.\ \ref{ReviewFRG} before introducing our setup in Sect.\ \ref{setup}. We show that the nonlinear field transformation results in a Lorentz-invariant RG flow for the graviton two-point function. Our results, including the Lorentz-invariant flow and its UV and IR structure, are given in Sect.\ \ref{result}. Readers familiar with the FRG may skip Sect.\ \ref{ReviewFRG} and proceed directly to Sect.\  \ref{setup}.  

\subsection{The functional renormalization group}
\label{ReviewFRG}
The FRG is a powerful tool for evaluating RG flows which is widely used in the asymptotic safety program \cite{Reuter:1996cp,Codello:2008vh,Percacci:2017fkn,Reuter:2019byg}. For recent developments of the asymptotic safety program, we refer to \cite{Wetterich:2022ncl, Morris:2022btf, Saueressig:2023irs, Pawlowski:2023gym, Bonanno:2024xne, Eichhorn:2022gku, Knorr:2022dsx, Platania:2023srt, Martini:2022sll,Eichhorn:2026uqj, Schiffer:2025cqc}. More details on the FRG can be found in \cite{Gies2012,Nagy:2012ef,Reichert:2020mja,Dupuis:2020fhh,Pawlowski:2005xe}. To introduce this method, we start by considering the regularized partition function of a scalar theory in $D$-dimensional flat Euclidean spacetime,
\begin{equation}\label{partitionfun}
    Z_k [J] =\int \mathcal{D} \, \varphi e^{-S[\varphi]-\Delta S_k[\varphi]+\int d^D x \, J(x) \varphi(x)}.
\end{equation}
Here we have introduced the infrared regulator $\Delta S_k [\varphi]$ for the scalar $\varphi$ in the path integral. The coarse-graining scale $k$ works as a reference scale which  discriminates the modes with momenta $p^2>k^2$ and $p^2<k^2$. The regulator $\Delta S_k [\varphi]$  suppresses the modes with momenta less than $k^2$ in the partition function, while the modes with momenta larger than $k^2$ are not affected. As a result, the partition function $Z_k [J]$ at different scales $k$ includes different numbers of quantum modes. Changing the scale $k$ then leads to a Wilsonian RG flow of the scale-dependent partition function. In practice, the regulator is taken to be quadratic in the field $\varphi$,
\begin{equation}\label{regulatorterm}
    \Delta S_k [\varphi] = \frac{1}{2} \int d^D x \varphi(x) R_k (-\partial^2) \varphi(x).
\end{equation}
The regulator function $ R_k (-\partial^2)$ is a functional of the Laplacian $-\partial^2=-\delta^{\mu\nu}\partial_\mu\partial_\nu$ and satisfies the following requirements. For the eigenmodes of the Laplacian with eigenvalues much less than $k^2$, the regulator function will behave like a mass proportional to $k^2$. When it acts on the eigenmodes with momenta much larger than $k^2$, it vanishes approximately. Two typical regulator functions satisfying these requirements are the smooth exponential regulator,
\begin{equation}
    R_k(p^2) = \frac{p^2} {e^{p^2/k^2}-1},
\end{equation}
and the Litim-type regulator \cite{Litim:2000ci, Litim:2001up}
\begin{equation}\label{Litimreg}
    R_k (p^2)=(k^2-p^2) \Theta(k^2-p^2),
\end{equation}
where $\Theta(k^2-p^2)$ denotes the Heaviside step function. 

Determining the scale-dependence of the partition function \eqref{partitionfun} is difficult. Instead, hands-on computations work with the Legendre transformation of the generating functional $W_k[J]= \text{ln} Z_k[J]$, with the regulator term subtracted,
\begin{equation}
    \Gamma_k[\phi]=\sup_J \{\int d^D x J \phi -W_k[J]\} -\frac{1}{2} \int d^D x \phi (x) R_k (-\partial^2)\phi(x), 
\end{equation}
where $\phi \equiv \langle \varphi \rangle$ is the expectation value of the quantum field. The effective average action $\Gamma_k[\phi]$ satisfies a first-order differential equation in $k$, the Wetterich equation \cite{Wetterich:1992yh,Morris1994}, 
\begin{equation}\label{WetterichEq}
    \partial_t \Gamma_k[\phi] = \frac{1}{2} {\text{STr}} \left[ \left(\Gamma^{(2)}_k [\phi] +R_k \right)^{-1} \, \partial_t R_k \right].
\end{equation}
Here the supertrace $\text{STr}$ includes a sum over all internal indices, an integration over spacetime and a minus-sign for the contribution from the Grassmann fields. Moreover, $\Gamma^{(2)}_k [\phi]$ is the second functional derivative of the effective average action with respect to the classical field $\phi $, and we introduced the RG time $t= \text{ln}(k/k_0)$ with $k_0$ being an arbitrary reference scale. The interplay of the regulator functions in the trace ensures that the predominant support of the trace argument in \eqref{WetterichEq} is around $p^2\sim k^2$. This property ensures that the flow of $\Gamma_k$ is driven by integrating out quantum modes with momenta around $k^2$, thus implementing Wilson's idea of the RG by integrating out the quantum fluctuations shell-by-shell in momentum space. Moreover, this property also renders the right-hand side of \eqref{WetterichEq} both UV and IR finite, which makes the Wetterich equation an ideal tool to study the UV and IR completion of quantum gravity. 

Since the right-hand side of the Wetterich equation \eqref{WetterichEq} is nonlinear in the functional derivatives $\Gamma^{(2)}_k$, one usually needs to make an approximation for the effective average action to solve this equation. One approximation method builds on the vertex expansion \cite{Reichert:2020mja, Pawlowski:2020qer,Pawlowski:2023gym},
\begin{equation}
    \Gamma_k[\hat{\phi}; \bar{\phi}]= \sum_{n=0}^\infty \frac{1}{n !} \, \Gamma^{(n)}_k[\bar{\phi}] \, \hat{\phi}^n.
\end{equation}
Here we have employed the background field method for the scalar field by a linear split between the background and fluctuation field,
\begin{equation}
    \phi =\bar{\phi}+\hat{\phi}.
\end{equation}
The expansion coefficients $\Gamma^{(n)}_k[\bar{\phi}]$ are the $n$-th functional derivatives of $\Gamma_k[\hat{\phi}; \bar{\phi}]$ with respect to the fluctuation $\hat{\phi}$. The scale dependence of $\Gamma_k[\hat{\phi}; \bar{\phi}]$ is encoded in the vertices $\Gamma^{(n)}_k[\bar{\phi}]$.

We note that the vertices $\Gamma^{(n)}_k[\bar{\phi}]$ not only depend on the background $\bar{\phi}$ but also contain the momenta of the fluctuation fields. For instance, the two-point vertex for a free scalar theory on a flat Euclidean spacetime is given by
\begin{equation}\label{TwoPointExample}
    \Gamma^{(2)}_k[\bar{\phi}]=Z_k \left(p^2 + m _k^2 \right),
\end{equation}
where we have worked in momentum space and replaced the derivatives acting on $\hat{\phi}$ by the momentum $p$. The coefficients associated with different momentum-dependent tensor structures in the vertices correspond to different couplings of the theory. In the two-point vertex \eqref{TwoPointExample}, the momentum-square part yields the wave function renormalization $Z_k$ while the momentum-independent part corresponds to the mass $m_k$. 

The scale dependence of the vertices $\Gamma^{(n)}_k$ can be obtained by taking the functional derivatives of the Wetterich equation \eqref{WetterichEq} with respect to the fluctuations,
 \begin{equation}\label{flownpointgeneral}
    \partial_t \Gamma^{(n)}_k[\bar{\phi}]  
    = \frac{1}{2} \frac{\delta^n}{\delta \hat{\phi}_1 \cdot\cdot\cdot \delta \hat{\phi}_n} {\text{STr}}\left[ \left( \Gamma^{(2)}_k [\hat{\phi}; \bar{\phi}] + R_k \right)^{-1}\partial_t R_k\right] \Bigg|_{\hat{\phi}=0}. 
\end{equation}  
 For the two-point vertex, its flow is given by
\begin{equation}\label{FlowEqOfTwoScalar}
\begin{split}
    \partial_t \Gamma^{(2)}_k[\bar{\phi}]   =& \, \left.{\text{STr}}\left[ \left( \Gamma^{(2)}_k  + R_k \right)^{-1} \Gamma^{(3)}_k \left( \Gamma^{(2)}_k  + R_k \right)^{-1}\Gamma^{(3)}_k \left( \Gamma^{(2)}_k  + R_k \right)^{-1}\partial_t R_k \right] \right|_{\hat{\phi}=0} \\
    & \, \left. -\frac{1}{2}{\text{STr}}\left[ \left( \Gamma^{(2)}_k  + R_k \right)^{-1} \Gamma^{(4)}_k \left( \Gamma^{(2)}_k  + R_k \right)^{-1} \partial_t R_k \right] \right|_{\hat{\phi}=0}.
\end{split}
\end{equation}
This flow equation entails that the scale dependence of the two-point vertex depends on the three- and four-point vertices. More general, the flow of the $n$-point vertices involves $n+1$- and $n+2$-point vertices. These higher-order vertices will introduce new couplings in the flow equation which do not appear on the left-hand side when the expansion is truncated at a fixed order $n$. From the view point of Wilson's renormalization group, these new couplings will be different from the ones appearing in the lower order vertices. In order to close the vertex expansion, one needs to make some assumptions about the couplings in $\Gamma^{(n+1)}_k$ and $\Gamma^{(n+2)}_k$. For instance, the couplings in $\Gamma^{(n+1)}_k$ and $\Gamma^{(n+2)}_k$ can be identified with the ones from the $n$-point vertex \cite{Reichert:2020mja, Pawlowski:2020qer,Pawlowski:2023gym} in order to make the equations self-contained. Another way is to treat the couplings from high-order vertices as external parameters of the theory and study the resulting parametric system \cite{Denz:2016qks}, which can reveal some general features of UV and IR components of the theory. These approximations allow to derive the flow equation for the couplings in the $n$-point vertex. We denote these couplings as $\bar{u}_i=u_i k^{d_i}$, with $u_i$ being the dimensionless counterpart of the coupling $\bar{u}_i$ and $d_i$ being the mass dimension of this coupling. The flow for dimensionless couplings $u_i$ can be obtained by projecting the flow equation \eqref{flownpointgeneral} onto the corresponding tensor structure. This leads to the flow equation for $u_i$,
\begin{equation}\label{betafuncabs}
    \partial_t u_i = \beta_i (u_j). 
\end{equation}
The beta functions $\beta_i(u_j)$ encode the running of the coupling $u_i$ with respect to the scale $k$. The solutions to this equation give the RG flow and can be regarded as the curves (called RG trajectories) parametrized by $k$ in the theory space. 

At this stage, we are in a position to introduce the core element underlying asymptotic safety, an interacting RG fixed point providing the completion of a theory at high energy. At such a fixed point, the corresponding beta functions vanish,
\begin{equation}\label{definitionFP}
    \beta_i (u^*_{j})=0,\, \forall i.
\end{equation}
In addition, with the beta function \eqref{betafuncabs}, one could determine the UV relevant and irrelevant directions around the UV fixed point. This is achieved by linearizing the flow around the fixed point $u^*_{j}$,
\begin{equation}\label{betaexp}
    \beta_i ({u_j}) \simeq \beta_i (u^*_j) +\sum_l \, B_i{}^l \,  \left( u_l -u^*_l \right) +\mathcal{O}(u^2) \, ,
\end{equation}
where the stability matrix $B_i{}^l$ is given by
\be
B_i{}^l \equiv \frac{\partial \beta_i}{\partial u_l} \Bigg|_{u = u^*} \, . 
\ee

The first term in \eqref{betaexp} vanishes due to the definition of the fixed point \eqref{definitionFP}, thus giving rise to the linearized flow equation,
\begin{equation}\label{linearflow}
    \partial_t u_i \simeq
    \sum_l B_i^{~l} \left( u_l -u^*_l \right) \, .
\end{equation}
Its solution has the form
\begin{equation}
    u_i(k)=u^*_i+\sum_J C_J V_i^{~J} \left(\frac{k_0}{k} \right)^{\theta_J},
\end{equation}
with $C_J$ being the integration constants and $k_0$ being an arbitrary reference scale. The vectors $V_l^{~J}$ are the eigenvectors of the stability matrix $B_i^{~l}$ with eigenvalues $-\theta_J$,
\begin{equation}\label{eigeneqstab}
    \sum_l B_i{}^{l} \, V_l^{J} = -\theta_J V_i^{J}. 
\end{equation}
Let us now consider the limit $k \rightarrow \infty$.
For the critical exponents $\theta_J$ with a positive real part, the RG flow is dragged into the fixed point $u^*_i$, so the corresponding eigenvectors define the UV-relevant directions of the fixed point. Conversely, the eigenvectors associated with negative $\theta_J$ define the UV-irrelevant directions along which the RG flow is repelled by the fixed point. The eigenvectors with vanishing real parts of $\theta_J$ correspond to marginal directions. Determining whether they are UV-attractive or UV-repulsive requires going beyond the linear expansion of the beta functions. 

The gravitational asymptotic safety program assumes that the UV completion of gravity is provided by a non-Gaussian fixed point (NGFP), the Reuter fixed point. The RG flow is assumed to be dragged into this fixed point as $k \rightarrow \infty$. This requires that the integration constants $C_J$ associated with the UV-irrelevant directions are  set to zero. The parameters associated with UV-relevant directions are not constrained and constitute free parameters that should be determined by the experimental input. The RG trajectories attracted by the NGFP span the UV critical hypersurface of the fixed point. The dimension of this surface is the same as the number of free parameters of the theory. For most physical systems considered in the asymptotic safety program, this number is found to be finite and small \cite{Reuter:2019byg}. This supports the program as a candidate theory for quantum gravity with strong predictive power. This has been explored in various physical settings, including studies of scattering amplitudes \cite{Draper:2020bop, Draper:2020knh, Knorr:2020bjm, Knorr:2022lzn, Knorr:2023usb, Pastor-Gutierrez:2024sbt, Freidel:2025khy, Knorr:2026vax, Chiesa:2026tlz}, cosmology \cite{Eichhorn:2023gat, deBrito:2023ydd, Maitiniyazi:2025pou, Assant:2025gto, Heisenberg:2026rdk, Eichhorn:2026inw}, black holes \cite{Borissova:2022mgd, Pawlowski:2023dda, Panassiti:2025diw, DelPorro:2025fiu, DelPorro:2025wts}, and gravity-matter interactions \cite{deBrito:2023myf, deBrito:2023zxl, deBrito:2023kow, Brenner:2024bps, Eichhorn:2024wba, deBrito:2025nog, Riabokon:2025ozw, Eichhorn:2025ezh, Eichhorn:2025ilu,Kher:2025rve, Eichhorn:2025sux, Eichhorn:2026euv, Bonanno:2026ljx, Eckert:2026wqc, Antunes:2026xni, Wetterich:2026lce}. In addition to these applications, recent studies also investigate the diffeomorphism invariance \cite{Ihssen:2026ucr} and the extension of the Euclidean computations to Lorentzian signature by the spectral function method \cite{Fehre:2021eob,Assant:2026dca,Pawlowski:2025etp} and the algebraic quantum field theory framework \cite{DAngelo:2023wje,DAngelo:2025yoy}. Moreover, progress has been made in the connections of asymptotic safety with other quantum gravity models, including the swampland program \cite{Basile:2021krr, Knorr:2024yiu, Basile:2025zjc}, causal dynamical triangulations \cite{Ambjorn:2024bud,Ambjorn:2024qoe}, and canonical quantum gravity \cite{Thiemann:2024vjx,Ferrero:2024rvi,Ferrero:2025idz,Ferrero:2025efd, Borissova:2025frj}.  

\subsection{Setting up Lorentz-covariant RG flows on foliated spacetimes}\label{setup}
In this section, we  compute the RG flow of graviton two-point function based on the composite fields \eqref{TransFromADMToNew}. Thus, we formulate the effective average action in terms of the background and fluctuation fields
\be 
\bar{\Xi} =\{ \bar{\chi}, \bar{N}_i, \bar{\sigma}_{ij} \} \, , \quad
\hat{\Xi}=\{\hat{\chi}, \hat{N}_i,\hat{\sigma}_{ij} \} \, .
\ee 
Throughout the construction, we choose the background to be flat, 
\begin{equation}
    \bar{\chi}=1, \quad\quad \bar{N}_i=0, \quad\quad \bar{\sigma}_{ij}=\delta_{ij}.
\end{equation}

We approximate the effective average action by the Einstein-Hilbert action on a four dimensional Euclidean spacetime, where at most two derivatives are included, supplemented with a gauge-fixing term and the corresponding ghost term,
\begin{equation}\label{ActionAnsatz}
    \Gamma_k[ \hat{\Xi}, \bar{c}, c, \bar{b}, b; \bar{\Xi}] \simeq \Gamma^{\text{EH}}_k[ \hat{\Xi}; \bar{\Xi}] + \Gamma^{\text{gf}}_k[ \hat{\Xi}; \bar{\Xi}] + \Gamma^{\text{ghost}}_k[ \hat{\Xi}, \bar{c}, c, \bar{b}, b; \bar{\Xi}].
\end{equation}
The first term corresponds to the Einstein-Hilbert action expressed in terms of the composite fields $\bar{\Xi}$ and $\hat{\Xi}$. To obtain its explicit form, we first substitute the linear split of the original ADM fields \eqref{linearsplitxi} in the Einstein-Hilbert action in the ADM formalism \eqref{EHAction} and then express the background and fluctuation parts of the lapse function in terms of the transformed fields $\bar{\Xi}$ and $\hat{\Xi}$. Furthermore, Newton's coupling and the cosmological constant are promoted to scale-dependent couplings, indicated by the subscript $k$. For the gauge-fixing term, we employ the harmonic gauge condition for the transformed fluctuations $\hat{\Xi}$. In this case, the gauge-fixing action is quadratic in $\hat{\Xi}$, 
\begin{equation}
    \Gamma^{\text{gf}}_k[ \hat{\Xi}; \bar{\Xi}] = \frac{1}{32 \pi G_k } \int d\tau d^d x  [F_i \delta^{ij} F_j +F^2] \, . 
\end{equation}
The functionals $F$ and $F_i$ linear in $\hat{\Xi}$,
\begin{equation}\label{gaugecond}
\begin{split}
    F &=\frac{1}{2}\partial_\tau \hat{\chi} + \partial^i \hat{N}_i -\frac{1}{2}\partial_\tau \hat{\sigma} \, , \quad
    F_i = \partial_\tau \hat{N}_i -\frac{1}{2}\partial_i \hat{\chi} -\frac{1}{2} \partial_i \hat{\sigma} + \partial^j \hat{\sigma}_{ji},
\end{split}
\end{equation}
with $\hat{\sigma}={\delta}^{ij}\hat{\sigma}_{ij}$. The ghost term $\Gamma^{\text{ghost}}_k$ can be obtained by the standard Faddeev-Popov method applying the chain rule, 
\begin{equation}
    \Gamma^{\text{ghost}}_k[ \hat{\Xi}, \bar{c}, c, \bar{b}, b; \bar{\Xi}] = \int d\tau d^3x \bar{N} \sqrt{\bar{\sigma}} \left[\bar{c} \frac{\delta F}{\delta \hat{\Xi}_{a_1}} \frac{\delta \hat{\Xi}_{a_1}}{\delta \hat{\xi}_{a_2}} \left(\delta_{c, b_k } \xi_{a_2}\right) + \bar{b}^i \frac{\delta F_i}{\delta \hat{\Xi}_{a_1}} \frac{\delta \hat{\Xi}_{a_1}}{\delta \hat{\xi}_{a_2}} \left(\delta_{c, b_k } \xi_{a_2}\right) \right].
\end{equation}
Here $\delta_{c, b_k } \xi_{a_2}$ is the transformation of the ADM fields introduced in \eqref{Ntrafo} with the coordinate transformation vector replaced by the ghost fields $\{c,b^i\}$. We note that since the functions $F$ and $F_i$ are given in terms of the new fluctuations $\hat{\Xi}$ as shown by \eqref{gaugecond}, we have applied the chain rule to these functions to obtain their dependence on the ADM fluctuations. 

Next, we consider the vertex expansion of \eqref{ActionAnsatz}. Schematically, this takes the form
\begin{equation}
    \Gamma_k[ \hat{\Xi}; \bar{\Xi}] \simeq \Gamma^{(0)}_k[ \bar{\Xi}] + \Gamma^{(1)}_k[ \bar{\Xi}] \, \hat{\Xi} + \frac{1}{2} \, \Gamma^{(2)}_k[\bar{\Xi}] \, \hat{\Xi}^2 + \frac{1}{3 !} \,\Gamma^{(3)}_k[\bar{\Xi}] \, \hat{\Xi}^3 + \cdot\cdot\cdot.
\end{equation}
The expansion coefficients $\Gamma^{(n)}_k [\bar{\Xi}]$ can be obtained with the Mathematica package xAct \cite{xactref, Nutma:2013zea}. Considering that the explicit form for these coefficients is quite lengthy, we will only give the one of the second order after we include the gauge-fixing term contributions
\begin{equation}\label{TwoPointFun}
\begin{split}
      \Gamma^{\text{EH}(2)}_k~ \hat{\Xi}^2 + \frac{1}{2} \Gamma^{\text{gf}}_k =& \frac{1}{32 \pi G_k} \Big( \left(p^2_0+\vec{p}^{\,2}-2 \Lambda_k \right) h^{ij}h_{ij} + 2\left(p^2_0+\vec{p}^{\,2}-2 \Lambda_k \right) \hat{N}_i \hat{N}^i\\
     &-\frac{1}{6}\left(p^2_0+\vec{p}^{\,2}-2 \Lambda_k \right) \psi^2 -\left(p^2_0+\vec{p}^{\,2}-2 \Lambda_k \right) \psi\hat{\chi}\\
     &+\frac{1}{2}\left(p^2_0+\vec{p}^{\,2}-2 \Lambda_k \right) \hat{\chi}^2\Big).
\end{split}
\end{equation}
Here we make use of the flat background and convert the derivatives to the momenta by Fourier transformation. In addition, we have implemented the trace decomposition for the spatial metric,
\begin{equation}\label{TraceDec}
     \hat{\sigma}_{ij} = h_{ij} + \frac{1}{3} {\delta}_{ij} \psi,
\end{equation}
where $h_{ij}$ is the traceless component of the spatial metric which satisfies ${\delta}^{ij} h_{ij}=0$, and $\psi = {\delta}^{ij}\hat{\sigma}_{ij}$ is the trace mode.  Eq.\ \eqref{TwoPointFun} indicates that $\bar{\mu}_k^2 \equiv -2\Lambda_k$ has the interpretation of a mass appearing in the graviton propagator. Furthermore, \eqref{TwoPointFun} suggests to trade $G_k$ with the wave function renormalization of the graviton,
\begin{equation}\label{defofwavefunc}
    Z_k = \frac{1}{16 \pi G_k} \, , \qquad \eta_h \equiv - \p_t \ln Z_k \, . 
\end{equation}
We do not differentiate between the wave function renormalizations of the different component fields and also neglect a potential momentum dependence of $Z_k$. We then read off the anomalous dimension $\eta_h$ and the beta function for $\Lambda_k$ from the two-point function of $h_{ij}$ 
\begin{equation}\label{LHSOFFLOWTWO}
    \partial_t \Gamma^{(hh)}_k = \partial_t\left(Z_k  \left(p^2_0+\vec{p}^{\,2}\right)\right) -2 \partial_t\left({\Lambda_k} Z_k \right).
\end{equation}
This projection allows us to extract $\eta_h$ and the flow for $\Lambda_k$ through a derivative expansion of the two-point function in the external momenta. The running of the cosmological constant $\Lambda_k$ can be read from the momentum-independent part of the traceless component while $\eta_h$ can be extracted from either the $p^2_0$ or $\vec{p}^{\, 2}$ components of the two-point function. These two projection methods for obtaining $\eta_h$ are referred to as the $p_0$- and $\vec{p}$-projections \cite{Saueressig:2023tfy}. The emergence of two projection methods here can be traced to the fact that the Lorentz symmetry is in general broken for the flow in the ADM formalism, thus yielding different coefficients for the $p^2_0$ and $\vec{p}^{\, 2}$ components on the right-hand side of \eqref{FlowEqOfTwoTraceless}.

Eq.\ \eqref{FlowEqOfTwoScalar} indicates that this computation requires input on the three- and four-point vertices. We obtain the tensor structures of these vertices from expanding \eqref{ActionAnsatz}. The resulting expressions then again contain the couplings $G_k$, $\Lambda_k$. We then extract suitable powers of the wave function renormalization $Z_k$ from these couplings and treat the resulting avatars of the couplings as external parameters $G^{I}_k$ and $\Lambda^{I}_k$. We fix their scale dependence by their canonical mass dimension
\begin{equation}\label{closurecondition}
    \begin{split}
        \partial_k (G^I_k \,k^2)=0, \quad\quad\quad \partial_k(\Lambda^I_k\, k^{-2})=0.
    \end{split}
\end{equation}
This approximation indicates that the dimensionless counterparts of these couplings, 
\begin{equation}\label{dimenlessparam}
     g^I \equiv G^I_k \,k^2, \quad  \lambda^I \equiv \Lambda^I_k \, k^{-2},
\end{equation}
are scale-independent constants. The flow of $\Lambda_k$ and $\eta_h$ will depend on these external parameters as a result. 

The last piece we need to specify is the implementation of the regularization. In this work we consider the Type I regularization, according to \cite{Codello:2008vh}, through the following replacement,
\begin{equation}
p^2_0+\vec{p}^{\,2} \mapsto p^2_0+\vec{p}^{\,2} +R_k (p^2_0+\vec{p}^{\,2}).
\end{equation}
The regulator function $R_k(z)$ here is taken as the Litim-type regulator \eqref{Litimreg}. This choice has the merit that the beta functions can be obtained analytically, so that Lorentz covariance can be checked in a transparent way.

We close with the following technical comment. We are interested in the flow for the graviton two-point function. Here, the graviton refers to the transverse-traceless (TT) component of the ADM field  $\hat{\sigma}_{ij}$, as it is associated with two physical degrees of freedom of the metric fluctuation \cite{Arnowitt:1962hi,Bardeen:1980kt,Craps:2014wga}. Since the map \eqref{TransFromADMToNew} is trivial in this sector this definition also applies to the composite fields. The TT component then comes from the TT decomposition of the spatial metric fluctuation \cite{York1973}, which is given as follows for a flat background spacetime, 
\begin{equation}\label{TTDec}
     \hat{\sigma}_{ij} = h^{\text{TT}}_{ij} + \partial_i v_j + \partial_j v_i + \partial_i \partial_j E - \frac{1}{3} \delta_{ij} \partial^2 E + \frac{1}{3} {\delta}_{ij} \psi.
\end{equation}
The components introduced in the TT decomposition satisfy the  constraints
\begin{equation}
    \partial^j h^{\text{TT}}_{ij}=0, \quad \delta^{ij}h_{ij}=0, \quad \partial^i v_i =0, \quad \psi=\delta^{ij} \hat{\sigma}_{ij}.
\end{equation}
The shift vector fluctuation is decomposed into its transverse and longitudinal parts along the same lines,
\begin{equation}\label{NiDec}
    \hat{N}_i = u_i +\partial_i w,
\end{equation}
with $u_i$ satisfying $\partial^i u_i=0$. Now the dynamical fields of the theory are encoded in the set $\hat{\Xi}^{\text{TT}}=\{ h^{\text{TT}}_{ij},v_i,E, \psi,u_i,w,\hat{\chi},\bar{c},c,\bar{b},b\}$. The flow equation for the two-point function of the graviton $h^{\text{TT}}_{ij}$ shares a structure similar to the flow equation \eqref{FlowEqOfTwoScalar},
\begin{equation}\label{FlowEqOfTwo}
    \begin{split}
    \partial_t \Gamma^{(h^{\text{TT}} h^{\text{TT}} )}_k[\bar{\Xi}]   =&   { \text{STr}}\left[ \mathcal{G}_{\hat{\Xi}^{\text{TT}}_{a_1}\hat{\Xi}^{\text{TT}}_{a_2}} \Gamma^{(h^{\text{TT}} \, \hat{\Xi}^{\text{TT}}_{a_2} \hat{\Xi}^{\text{TT}}_{a_3})}_k \mathcal{G}_{\hat{\Xi}^{\text{TT}}_{a_3}\hat{\Xi}^{\text{TT}}_{a_4}}\Gamma^{(h^{\text{TT}} \, \hat{\Xi}^{\text{TT}}_{a_4} \hat{\Xi}^{\text{TT}}_{a_5})}_k \mathcal{G}_{\hat{\Xi}^{\text{TT}}_{a_5}\hat{\Xi}^{\text{TT}}_{a_6}}\partial_t R_k^{\hat{\Xi}^{\text{TT}}_{a_6}\hat{\Xi}^{\text{TT}}_{a_1}} \right] \\
    &-\frac{1}{2}{\text{STr}}\left[\mathcal{G}_{\hat{\Xi}^{\text{TT}}_{a_1}\hat{\Xi}^{\text{TT}}_{a_2}} \Gamma^{(h^{\text{TT}} h^{\text{TT}}\,\hat{\Xi}^{\text{TT}}_{a_2}\hat{\Xi}^{\text{TT}}_{a_3})}_k \mathcal{G}_{\hat{\Xi}^{\text{TT}}_{a_3}\hat{\Xi}^{\text{TT}}_{a_4}} \partial_t R_k^{\hat{\Xi}^{\text{TT}}_{a_4}\hat{\Xi}^{\text{TT}}_{a_1}} \right].
\end{split}
\end{equation}
Here $\mathcal{G} \equiv \left( \Gamma^{(2)}_k  + R_k \right)^{-1}|_{\hat{\Xi} = 0}$ denotes the regularized propagator and we have spelled out the field-space indices of the propagators and vertices for clarity. Evaluating this flow equation requires large computations involving the vertices and propagators with respect to the set of fields $\hat{\Xi}^{\text{TT}}$. Thus, one may need to simplify \eqref{FlowEqOfTwo} to facilitate the evaluation. This simplification can be started from the observation that in the gauge-fixed two-point function \eqref{TwoPointFun}, the momentum vector $(p_0, \vec{p})$ contracts only with itself. This feature indicates that if we apply the decompositions \eqref{TTDec} and \eqref{NiDec} to the two-point function \eqref{TwoPointFun}, the TT component of the resulting two-point function will have the same coefficient as the traceless component of the two-point function \eqref{TwoPointFun}. Thus, the left-hand side of \eqref{FlowEqOfTwo} can be replaced by the $t$-derivative of the two-point function with respect to the traceless component, $\partial_t \Gamma^{(hh)}_k$. Moreover, this tensor structure allows us to replace the field-space index $h^{\text{TT}}$ in the right-hand side of \eqref{FlowEqOfTwo} with the field-space index $h$, since the structure containing the contraction between $h_{ij}$ and $p^i$ does not appear on the left hand side and will be projected out. Considering that both decompositions \eqref{TraceDec} and \eqref{TTDec} are linear transformations, the repeated field-space index $\hat{\Xi}^{\text{TT}}$ can be changed to the set $\hat{\Xi}^{\text{T}}=\{h_{ij}, \psi, \hat{N_i}, \hat{\chi},{\bar{c},c,\bar{b},b}\}$. For the current truncation \eqref{ActionAnsatz}, the flow equation for the graviton two-point function \eqref{FlowEqOfTwo} is exactly the same as the flow equation for the two-point function of the traceless mode,
\begin{equation}\label{FlowEqOfTwoTraceless}
    \begin{split}
    \partial_t \Gamma^{(hh )}_k[\bar{\Xi}]   =&   { \text{STr}}\left[ \mathcal{G}_{\hat{\Xi}^{\text{T}}_{a_1}\hat{\Xi}^{\text{T}}_{a_2}} \Gamma^{(h \, \hat{\Xi}^{\text{T}}_{a_2} \hat{\Xi}^{\text{T}}_{a_3})}_k \mathcal{G}_{\hat{\Xi}^{\text{T}}_{a_3}\hat{\Xi}^{\text{T}}_{a_4}}\Gamma^{(h \, \hat{\Xi}^{\text{T}}_{a_4} \hat{\Xi}^{\text{T}}_{a_5})}_k \mathcal{G}_{\hat{\Xi}^{\text{T}}_{a_5}\hat{\Xi}^{\text{T}}_{a_6}}\partial_t R_k^{\hat{\Xi}^{\text{T}}_{a_6}\hat{\Xi}^{\text{T}}_{a_1}} \right] \\
    &-\frac{1}{2}{\text{STr}}\left[\mathcal{G}_{\hat{\Xi}^{\text{T}}_{a_1}\hat{\Xi}^{\text{T}}_{a_2}} \Gamma^{(h h\,\hat{\Xi}^{\text{T}}_{a_2}\hat{\Xi}^{\text{T}}_{a_3})}_k \mathcal{G}_{\hat{\Xi}^{\text{T}}_{a_3}\hat{\Xi}^{\text{T}}_{a_4}} \partial_t R_k^{\hat{\Xi}^{\text{T}}_{a_4}\hat{\Xi}^{\text{T}}_{a_1}} \right].
\end{split}
\end{equation}
We stress that this equivalence holds for the present approximation only. If we consider the flow for the three-point function of the traceless component $h_{ij}$, there will be several terms containing the contraction between $h_{ij}$ and external momenta on both sides. These terms do not arise for the flow equation of the $h^{\text{TT}}_{ij}$ component, leading to a different flow in this case. Nevertheless, since in this work we focus on the flow of the two-point function, we are allowed to exploit this equivalence and evaluate the RG flow via the equation \eqref{FlowEqOfTwoTraceless} under the trace decomposition \eqref{TraceDec}.

\subsection{Results}\label{result}
In this subsection, we present our results obtained for the Einstein-Hilbert truncation in ADM formalism, including the RG flow equation and the corresponding UV and IR completions. 

\subsubsection{Flow equations and beta functions}
We evaluate the projection of the RG flow equation onto \ \eqref{LHSOFFLOWTWO}. The novel aspect is that we employ the nonlinear field transformation of the ADM fluctuations \eqref{TransFromADMToNew}. In this way, we recover Lorentz covariance in the vertices. On the right-hand side of the flow equation \eqref{FlowEqOfTwoTraceless} this feature manifests itself in an expansion in the external four-momenta. Instead of obtaining terms proportional to $p_0^2$ and $\vec{p}^{\,2}$ with different coefficients, the expansion produces terms containing the square of the external four momentum $\left(p^2_0+\vec{p}^{\,2} \right)$,
\begin{equation}\label{RHSOFFLOWTWO}
    \begin{split}
        {\text{STr}}[\cdot\cdot\cdot] \simeq Z_k \, T_0 \left(\Lambda_k,\eta_h ; g^I, \lambda^I \right)  + Z_k \, T_p \left(\Lambda_k,\eta_h ; g^I, \lambda^I\right) \left(p^2_0+\vec{p}^{\,2} \right)  + \cdot \cdot\cdot.
    \end{split}
\end{equation}
Here we expand the right-hand side of the flow equation \eqref{FlowEqOfTwo} to the linear order of the four momentum squared $\left(p^2_0+\vec{p}^{\,2} \right)$. Since we treat the dimensionless Newton coupling $g^I$ and cosmological constant $\lambda^I$ from the three- and four-point vertices as external parameters, the functions $T_0$ and $T_p$ will also depend on these parameters. The evaluation of $ T_0$ and $ T_p $ can be carried out along the lines in \cite{Saueressig:2023tfy}. The explicit result confirms that the $p^2_0$- and $\vec{p}^{\,2}$-terms in the trace \eqref{RHSOFFLOWTWO} come with the same coefficients. Thus, the composite field \eqref{TransFromADMToNew} is a viable method to restore the Lorentz symmetry in the ADM formalism.  

We proceed by presenting the beta functions. The first step is to  substitute the expressions \eqref{LHSOFFLOWTWO} and \eqref{RHSOFFLOWTWO} into the flow equation \eqref{FlowEqOfTwoTraceless} and then equate the coefficients of the four-momentum squared part and the momentum-independent part, respectively. This leads to the following abstract form of the flow equation,
\begin{equation}\label{FlowAbs}
    \begin{split}
        \eta_h & = - T_p \left(\Lambda_k,\eta_h ; g^I, \lambda^I\right) ,\\
        \partial_t \Lambda_k - \eta_h \Lambda_k  & = - \frac{1}{2} \, T_0 \left(\Lambda_k,\eta_h ; g^I, \lambda^I\right) . 
    \end{split}
\end{equation}
Introducing the dimensionless counterpart of the cosmological constant, $\lambda_k \equiv \Lambda_k k^{-2}$ and its beta function
\begin{equation}\label{betadef2}
\partial_t \lambda_k = \beta_\lambda(\lambda_k; g^I, \lambda^I)  ,   \end{equation}
the explicit evaluation of \eqref{FlowAbs} yields the following results for $\eta_h$ and $\beta_\lambda$,
\begin{equation}\label{betafEHPara}
\begin{split}
	\beta_\lambda = & \, (\eta_h - 2) \lambda_k - \frac{g^I \left(\eta _h B_1 (\lambda_k;\lambda^I)+B_2(\lambda_k;\lambda^I)\right)}{15360 \pi ^2 \left(1 - 2 \lambda _k\right){}^3} \, ,
\end{split}
\end{equation}
and 
\begin{equation}\label{etaNfEHpara}
\eta_h = \frac{g^I B_4(\lambda_k; \lambda^I)}{1536 \pi ^2 \left(1-2 \lambda _k\right){}^4 - g^I \, B_3 (\lambda_k;\lambda^I)}. 
\end{equation}
The functions $B_1$, $B_2$, $B_3$ and $B_4$ are given as
\begin{equation}\label{Bfun}
\begin{split}
	B_1=&-60 \lambda _k+320 \lambda^I \lambda _k-320 {\left(\lambda^I\right)}^2-120 \lambda^I+23,\\
    B_2=&\, 3840 \lambda _k^3-5760 \lambda _k^2+3360 \lambda _k-1920 \lambda^I \lambda _k+1920 {\left(\lambda^I\right)}^2+640 \lambda^I-650,\\
    B_3 = &-64 \lambda _k^2+54 \lambda _k+64 \lambda^I \lambda _k-32 \lambda^I-11,\\
    B_4 =&-1536 \lambda _k^4+3072 \lambda _k^3-1920 \lambda _k^2+464 \lambda _k-384 \lambda^I \lambda _k+384 {\left(\lambda^I\right)}^2+64 \lambda^I-6.
\end{split}
\end{equation}
Eqs.\ \eqref{betafEHPara} and \eqref{etaNfEHpara} together with the Lorentz covariance demonstrated in eq.\ \eqref{RHSOFFLOWTWO} constitute the main results of this section.

We conclude with a discussion of the singularities of the beta functions. Inspecting $\beta_\lambda$ we observe a singular locus at
\begin{equation}\label{singularhypersurfaces}
    \begin{split}
    \gamma^{\text{sing}}_1: &\quad \lambda_k=\frac{1}{2} \, , \qquad \forall g^I \not = 0 \, . \\
    \end{split}
\end{equation}
In addition, there is one line where the denominator in \eqref{etaNfEHpara} vanishes so that the anomalous dimension $\eta_h$ diverges
\be\label{singularhypersurfaces2}
\gamma^{\text{sing}}_2 : \quad g^I =\frac{1536\pi^2 (1-2\lambda_k)^4}{B_3(\lambda_k,\lambda^I)}.
\ee
%

\subsubsection{UV and IR completion of the RG flow}
Now we are in a position to give the fixed points of the system \eqref{betafEHPara} and \eqref{etaNfEHpara} as a function of the external parameters $g^I$ and $\lambda^I$. The position of the fixed points, $\lambda_*$, follows from the condition that the beta function \eqref{betafEHPara} vanishes,
\begin{equation}\label{FPCondi}
 \beta_\lambda(\lambda_*; g^I, \lambda^I)=0 \, . 
\end{equation}
The critical exponents associated with a fixed point can be evaluated by solving the corresponding eigenvalue equations for the stability matrix \eqref{eigeneqstab}. 

We start by analyzing \eqref{FPCondi} for the case where the strength of the interaction vertices is switched off $(\lambda^I, g^I) = (0,0)$. In this case, the beta function \eqref{betafEHPara} simplifies to
\begin{equation}\label{simplifiedbetafunc}
    \beta_\lambda(\lambda_k;0,0) =-2 \lambda_k \, .
\end{equation}
Thus, we obtain one Gaussian fixed point (GFP)
\be
\text{GFP:} \qquad \lambda_*=0 \, .
\ee
Solving \eqref{FPCondi} for non-vanishing values $(\lambda^I, g^I)$, we find four families of NGFPs as functions of the external parameters, labeled by NGFP$_1$ to NGFP$_4$, respectively. Their position and critical exponent for typical values of $g^I$ and $\lambda^I$ are collected in Table \ref{TableFPPara}.  
 \begin{table}
 {\small
 	\begin{center}
 		\begin{tabular}{| c c | c | c  c  c  |  }
 			\hline \hline
 		\multicolumn{2}{|c|}{Parameters} & Fixed Points  &\multicolumn{3}{c|}{Couplings and Critical Exponents}\\	
 			\hline	
 			$g^I$ & $\lambda^I$  & ~ & $\lambda_*$ &  $\eta_h$ & $\theta_\lambda$  \\ 
            \hline
            \hline
 	\multirow{4}{*}{1}	&	\multirow{4}{*}{1} & NGFP$_1$ & $-0.0061$ & $0.028$ & $2.054$ \\ 
 	~	&	~&NGFP$_2$ & $0.35$  & $2.71$          &  $-24.50$\\ 
 	~	&	~&NGFP$_3$ & $0.57$  & $92.90$  &  $-2568.79$\\
 	~	&	~&NGFP$_4$ & $0.66$  & $1.68$          & $31.94$  \\
     \hline
     \multirow{4}{*}{1}	&	\multirow{4}{*}{5} & NGFP$_1$ & $-0.11$ & $0.31$ & $2.71$ \\ 
 	~	&	~&NGFP$_2$ & $0.19$  & $4.16$          &  $-19.92$\\ 
 	~	&	~&NGFP$_3$ & $0.70$  & $28.64$  &  $-395.94$\\
 	~	&	~&NGFP$_4$ & $0.89$  & $1.50$          & $16.60$  \\
     \hline
     \multirow{4}{*}{1}	&	\multirow{4}{*}{10} & NGFP$_1$ & $-0.25$ & $0.52$ & $3.41$ \\ 
 	~	&	~&NGFP$_2$ & $0.09$  & $5.24$          &  $-24.06$\\ 
 	~	&	~&NGFP$_3$ & $0.79$  & $22.00$  &  $-247.73$\\
 	~	&	~&NGFP$_4$ & $1.07$  & $1.42$          & $13.51$  \\
     \hline
     \multirow{4}{*}{5}	&	\multirow{4}{*}{1} & NGFP$_1$ & $-0.027$ & $0.12$ & $2.24$ \\ 
 	~	&	~&NGFP$_2$ & $0.29$  & $3.24$          &  $-18.75$\\ 
 	~	&	~&NGFP$_3$ & $0.62$  & $69.44$  &  $-1369.20$\\
 	~	&	~&NGFP$_4$ & $0.74$  & $1.58$          & $24.05$  \\
     \hline
     \multirow{4}{*}{5}	&	\multirow{4}{*}{5} & NGFP$_1$ & $-0.28$ & $0.55$ & $3.57$ \\ 
 	~	&	~&NGFP$_2$ & $0.069$  & $5.38$          &  $-24.94$\\ 
 	~	&	~&NGFP$_3$ & $0.81$  & $23.06$  &  $-256.77$\\
 	~	&	~&NGFP$_4$ & $1.09$  & $1.40$          & $13.67$  \\
     \hline
     \multirow{4}{*}{5}	&	\multirow{4}{*}{10} & NGFP$_1$ & $-0.53$ & $0.72$ & $4.35$ \\ 
 	~	&	~&NGFP$_2$ & $-0.084$  & $6.50$          &  $-31.75$\\ 
 	~	&	~&NGFP$_3$ & $0.96$  & $18.48$  &  $-176.57$\\
 	~	&	~&NGFP$_4$ & $1.35$  & $1.33$          & $11.57$  \\
     \hline
     \multirow{4}{*}{10}	&	\multirow{4}{*}{1} & NGFP$_1$ & $-0.048$ & $0.19$ & $2.43$ \\ 
 	~	&	~&NGFP$_2$ & $0.25$  & $3.55$          &  $-17.77$\\ 
 	~	&	~&NGFP$_3$ & $0.64$  & $63.35$  &  $-1105.12$\\
 	~	&	~&NGFP$_4$ & $0.78$  & $1.53$          & $21.66$  \\
     \hline
     \multirow{4}{*}{10}	&	\multirow{4}{*}{5} & NGFP$_1$ & $-0.39$ & $0.64$ & $4.01$ \\ 
 	~	&	~&NGFP$_2$ & $0.00034$  & $5.89$          &  $-27.98$\\ 
 	~	&	~&NGFP$_3$ & $0.88$  & $21.50$  &  $-222.75$\\
 	~	&	~&NGFP$_4$ & $1.20$  & $1.35$          & $12.88$  \\
     \hline
     \multirow{4}{*}{10}	&	\multirow{4}{*}{10} & NGFP$_1$ & $-0.70$ & $0.77$ & $4.77$ \\ 
 	~	&	~&NGFP$_2$ & $-0.18$  & $6.96$          &  $-35.28$\\ 
 	~	&	~&NGFP$_3$ & $1.06$  & $17.49$  &  $-158.40$\\
 	~	&	~&NGFP$_4$ & $1.51$  & $1.28$          & $11.08$  \\
     \hline
 		\end{tabular}
 	\end{center}
}
 	\caption{Fixed-point values $\lambda_*$, anomalous dimension $\eta_h$, and critical exponent $\theta_\lambda$ of the interacting fixed points for different external parameters. }\label{TableFPPara}
 \end{table}

\begin{figure}
 	\includegraphics[width = 0.5\textwidth]{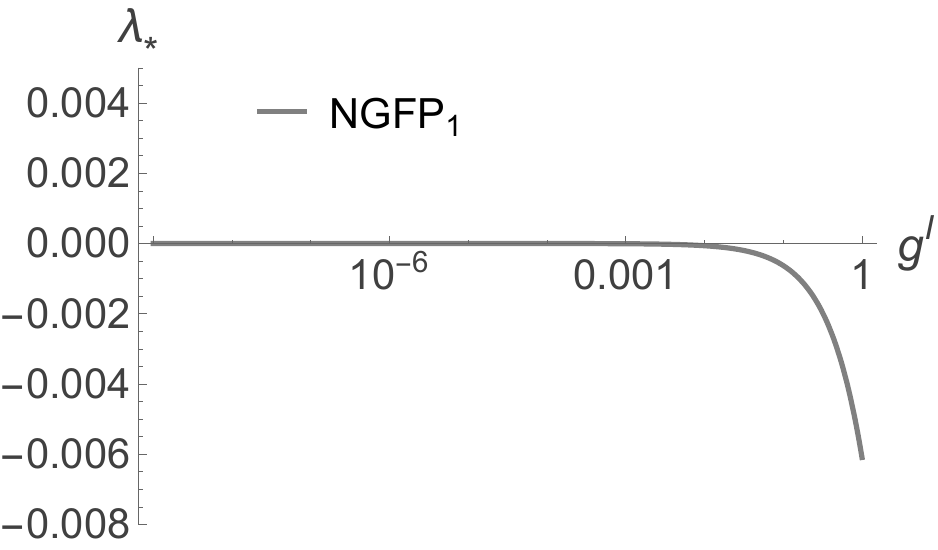} 
 	\includegraphics[width = 0.5\textwidth]{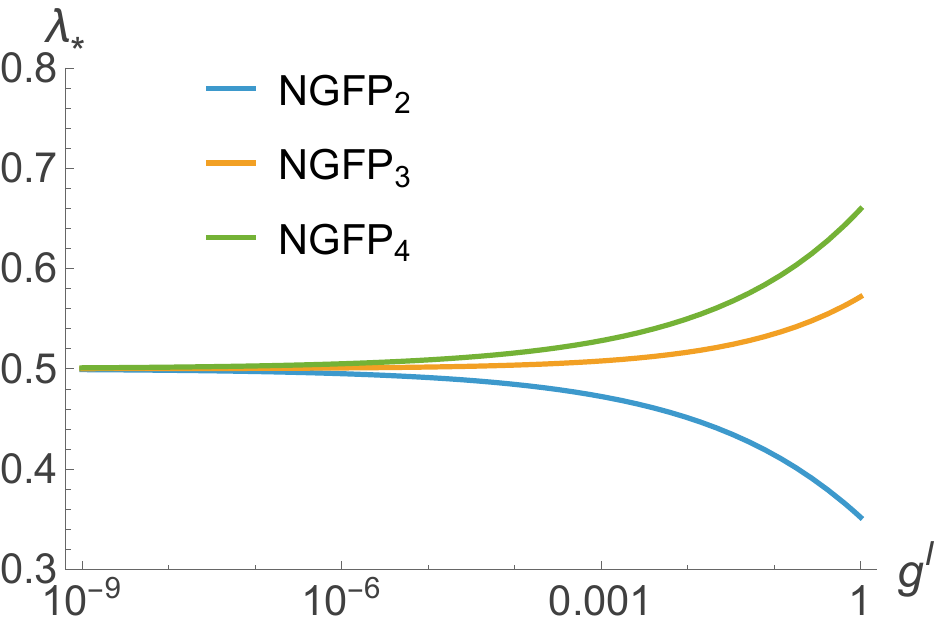} 
\caption{\label{AsympBehaNGFP} 
    The families NGFP$_1$ (left panel) and NGFP$_2$ to NGFP$_4$ (right panel) as functions of the external parameter $g^I$ in the interval $g^I=[0, 1]$ with $\lambda^I=1$. The family NGFP$_1$ merges with the GFP when $g^I$ goes to zero. The families NGFP$_2$, NGFP$_3$ and NGFP$_4$ approach the value $\lambda_* \rightarrow \frac{1}{2}$ which corresponds to a singularity of the beta function \eqref{betafEHPara}. Thus, these families cannot be found on the $g^I=0$-line in parameter space. }
 \end{figure}

An interesting property of these fixed points is their asymptotic behavior when $g^I \rightarrow 0$. The limit \eqref{simplifiedbetafunc} suggests that  the four families collapse to a single fixed point, the GFP. To investigate the relationship of the fixed points in detail, we plot the four families of NGFPs in the interval $g^I=[0,1]$ with $\lambda^I = 1$ in Fig.\ \ref{AsympBehaNGFP}.
The left panel of Fig.\ \ref{AsympBehaNGFP} shows that the family NGFP$_1$ merges with the GFP as $g^I \rightarrow 0$. Conversely, the other families of NGFPs approach $\lambda_* \rightarrow \frac{1}{2}$ in this limit. This is shown in the right panel of Fig.\ \ref{AsympBehaNGFP}. Simply setting $g^I=0$ erases the terms generating these fixed points. Thus, the information on the asymptotic behavior of the families NGFP$_2$, NGFP$_3$, and NGFP$_4$ is discarded in the beta function \eqref{simplifiedbetafunc}. 

Except for the special case $g^I=0$, the NGFPs exist for a large region of the parameter space. Our numerical analysis confirms that they persist at least for $g^I$ and $\lambda^I$ up to $500$. Moreover, by investigating the fixed-point values and critical exponents in Table \ref{TableFPPara}, we find that all NGFPs retain qualitatively similar behaviors, including their positions and stability properties, when the external parameters are changed. These features then indicate that these fixed points may persist even for refined approximations where the couplings $g^I$ and $\lambda^I$ are determined dynamically by the flow equation with higher-order vertices, as long as the fixed point values for $g^I$ and $\lambda^I$ fall into the reasonable region of the parameter space. Thus, we do not find any evidence for a weak gravity bound \cite{Christiansen:2017gtg,Eichhorn:2019yzm,Eichhorn:2021qet, Eichhorn:2011pc,Eichhorn:2016esv,Eichhorn:2017eht,Knorr:2022ilz,Eichhorn:2022gku,deBrito:2023myf} within the present approximation, even though a fixed point annihilation could occur in principle also within our present approximation. 

\begin{figure}
 	\centering
 	\includegraphics[width = 1\textwidth]{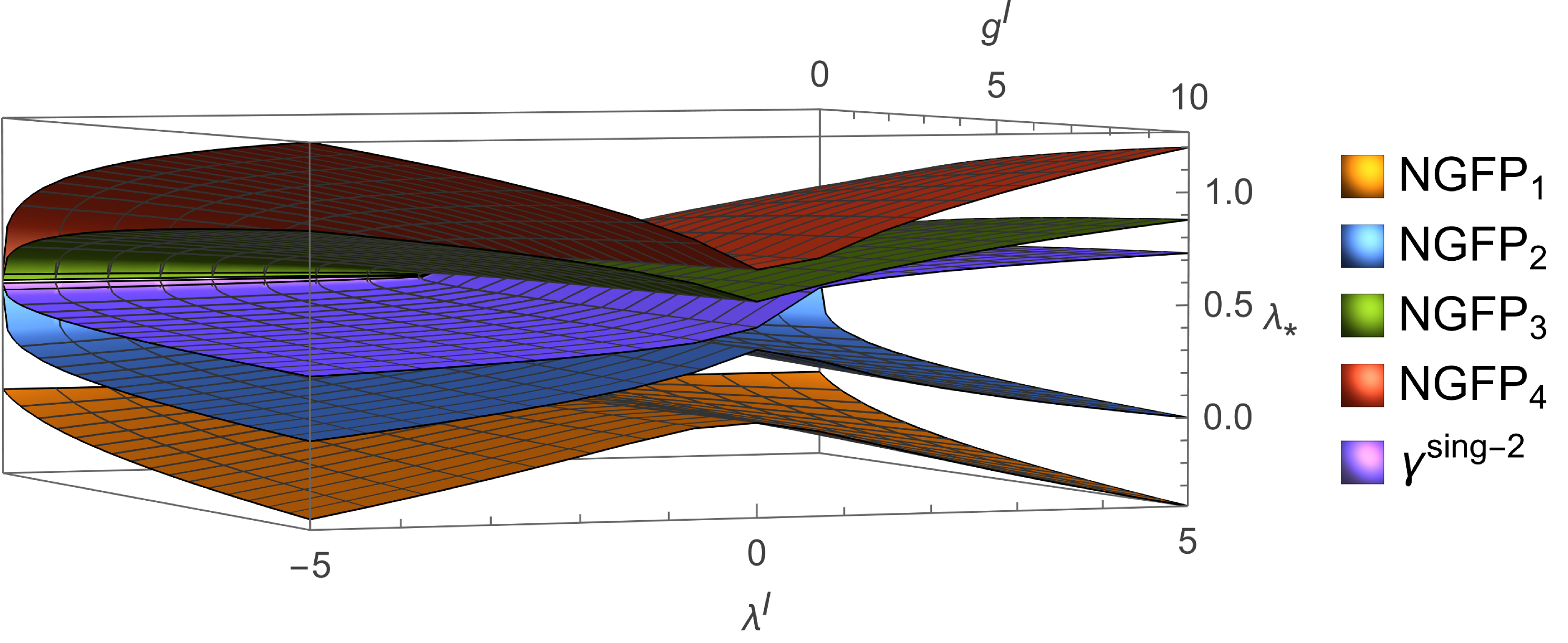} 
 	\caption{\label{singular2} The plot of the hypersurface $\gamma^{\text{sing}}_{2}$ and four families of NGFPs in the $\lambda_k$-$\lambda^I$-$g^I$ space. The staggering of surfaces shows that the families NGFP$_{1,2}$ and NGFP$_{3,4}$ are located on opposite sides of the surface $\gamma^{\text{sing}}_{2}$.}
 \end{figure}

Next, we discuss the physical properties including the fixed-point position and associated stability properties of the fixed points in detail. First, we notice that the families NGFP$_1$ and NGFP$_2$ are separated from the ones NGFP$_3$ and NGFP$_4$ by the two singular loci \eqref{singularhypersurfaces} and \eqref{singularhypersurfaces2}. This is easily verified from Table \ref{TableFPPara}. The separation resulting from $\gamma^{\text{sing}}_2$ is depicted in Fig.\ \ref{singular2}.  
The existence of these hypersurfaces reveals that the fixed points from families NGFP$_{1,2}$ cannot be connected to the fixed points NGFP$_{3,4}$ by RG trajectories. Thus, we can investigate two subspaces separated by the hypersurfaces \eqref{singularhypersurfaces} and \eqref{singularhypersurfaces2}, separately.

The fixed-point families NGFP$_{1}$ and NGFP$_2$ are below the surfaces $\gamma^{\text{sing}}_{1}$ and $\gamma^{\text{sing}}_{2}$. Table \ref{TableFPPara} indicates that the family NGFP$_1$ always comes with a UV-relevant direction characterized by a positive critical exponent. This result is consistent with various computations for the RG flow of two-point functions where the graviton mass is identified as a UV-relevant coupling \cite{Christiansen:2012rx,Christiansen:2014raa,Christiansen:2015rva,Fehre:2021eob,Saueressig:2023tfy,Korver:2024sam,Saueressig:2025ypi}. In addition, we find that the family NGFP$_1$ is equipped with a small positive anomalous dimension $\eta_h$. Such a small positive anomalous dimension of graviton has been observed by many works within fluctuation approach in the covariant formalism \cite{Christiansen:2014raa, Christiansen:2015rva, Meibohm:2015twa, Fehre:2021eob}. Notably, the fixed-point values and critical exponents of NGFP$_1$ are quantitatively stable under the variation of the external parameters. The stability property then makes NGFP$_1$ a candidate for the UV completion of the theory. The family NGFP$_2$ is equipped with one negative critical exponent and can serve as the IR completion of our theory. While this type of IR fixed point can be found in some works with the fluctuation approach \cite{Christiansen:2014raa}, it is usually absent in the background approximation. In contrast to NGFP$_1$, the family NGFP$_2$ has a large positive anomalous dimension. Moreover, considering that this family of fixed points comes with a large critical exponent, establishing NGFP$_2$ as a physical IR completion needs to be confirmed by refined truncations. 

\begin{figure}
 	\includegraphics[width = 0.5\textwidth]{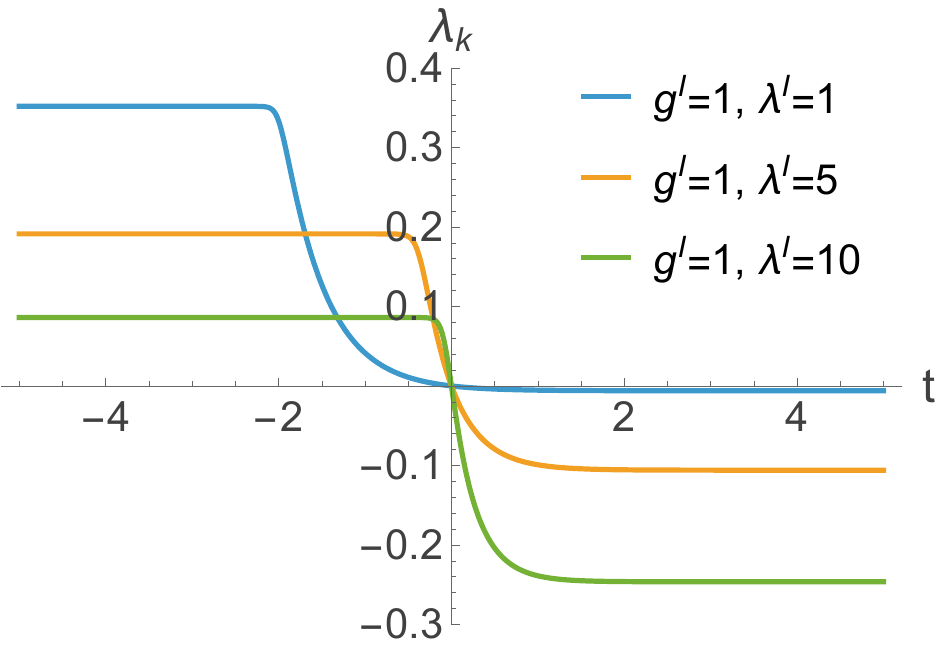} 
 	\includegraphics[width = 0.5\textwidth]{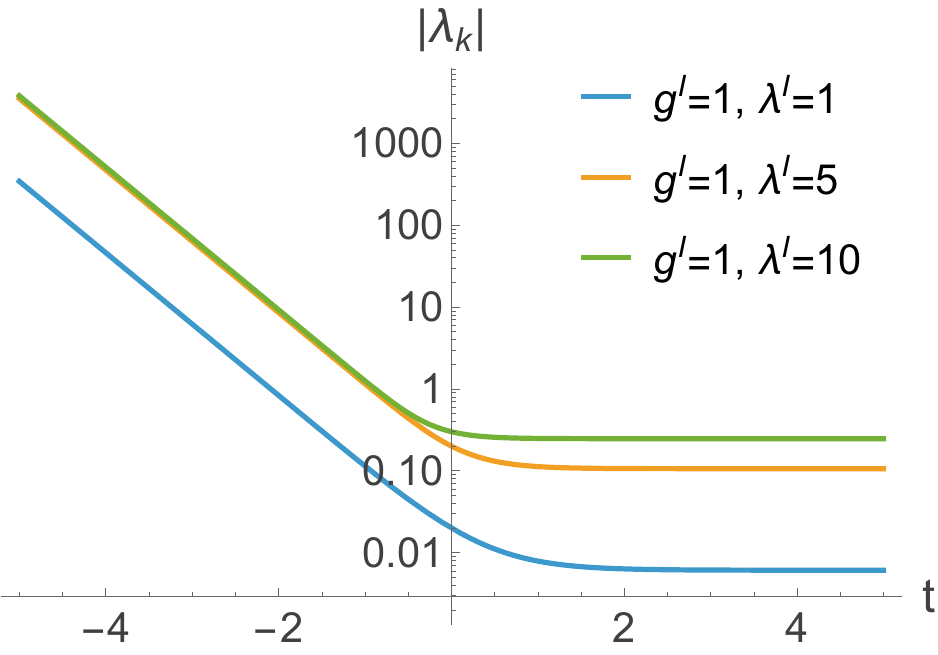} 
    {\begin{center}
    \includegraphics[width = 0.5\textwidth]{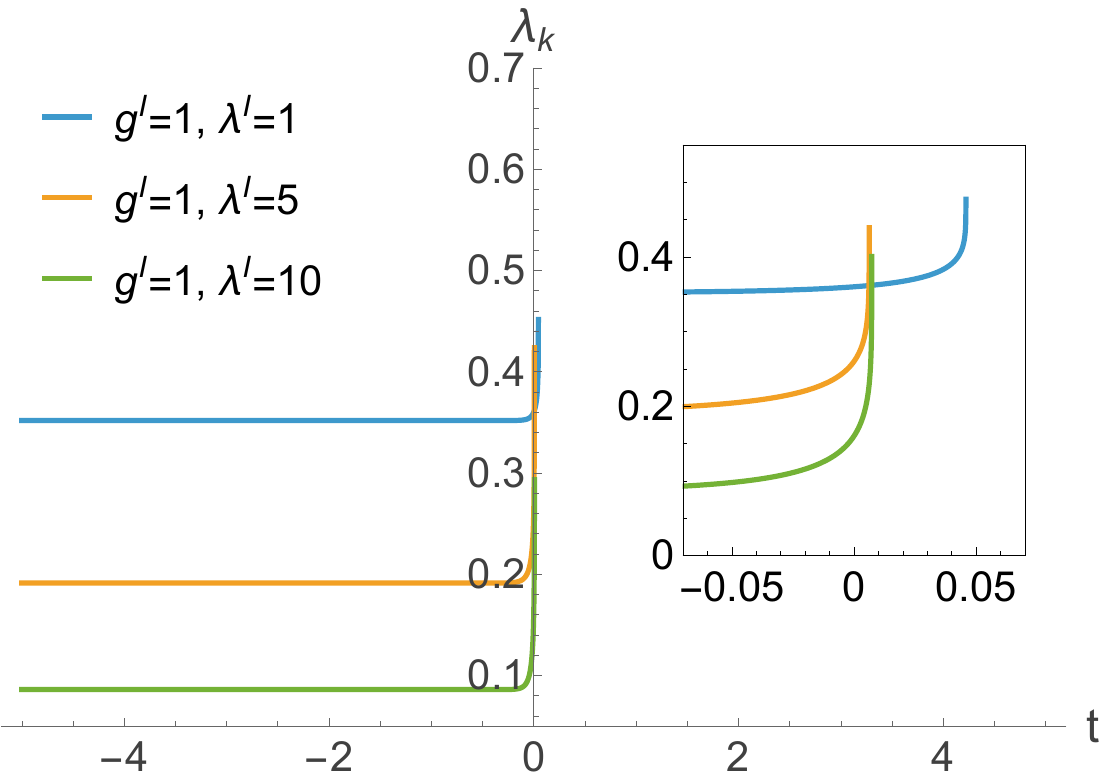}
\end{center}}
\caption{\label{RGtrajectClass1} 
    The scale dependence of the cosmological constant $\lambda_k$ is depicted along three classes of RG trajectories in the subspace below the singular hypersurface $\gamma_2^{\text{sing}}$ for typical values of the external parameters. The top-left describes the trajectory connecting the two fixed points NGFP$_1$ and NGFP$_2$ in the UV and IR, respectively. The top-right plot gives the second class of trajectories that reach NGFP$_1$ in the UV but run to infinity in the IR. The bottom one includes the last class of trajectories that starts from NGFP$_2$ in the IR but terminates at finite values of $k$. }
 \end{figure}

Next, we give the RG trajectories resulting from the interplay of these fixed points. The RG trajectories can be classified into three classes according to their UV and IR behaviors. The first class starts from NGFP$_2$ in the IR with $k$ close to $0$ and reaches NGFP$_1$ in the UV as $k$ approaches infinity. This trajectory is both UV and IR complete and is depicted in the top-left of Fig.\ \ref{RGtrajectClass1} for typical values of external parameters.  
The second class consists of the trajectories that are attracted to NGFP$_1$ in the UV but run to the minus infinity of $\lambda_k$. The scale dependence of $\lambda_k$ along the second class of trajectories is shown in the top-right of Fig.\ \ref{RGtrajectClass1}. While the UV completion of these trajectories is provided by NGFP$_1$, the IR limit of the trajectories needs to be investigated for large $\lambda_k$. To do this, we expand the beta function \eqref{betadef2} with the condition $|\lambda_k |\rightarrow \infty$ and obtain the following asymptotic expression,
\begin{equation}\label{expansionbetalam}
    \frac{d\lambda_k}{dt} \sim - \left( 2 + \frac{g^I}{16 \pi^2} \right) \,  \lambda_k.
\end{equation}
The solution to this equation reads
\begin{equation}\label{aysmplam}
    \lambda_k \sim C_1 e^{-2 t -\frac{g^I}{16 \pi^2}t} \, ,
\end{equation}
with $C_1 < 0$ being an arbitrary integration constant. Converting back to dimensionful couplings, we notice that in the IR where $t$ goes to minus infinity, the above solution indicates that the cosmological constant $\Lambda_k=\lambda_k\, k^2$ scales as
\begin{equation}\label{aysmplamdimsionful}
    \Lambda_k \sim C_2 \, k^{ - \frac{g^I}{16 \pi^2}} \, ,
\end{equation}
with $C_2 < 0$ again being an arbitrary constant. This reveals that even the dimensionful cosmological constant will grow when the external parameter $g^I$ is positive. The only possibility for a finite dimensionful cosmological constant in the IR is given by a vanishing parameter $g^I$. This would correspond to a   Gaussian fixed point for the coupling $g^I$ which is not covered by the approximation \eqref{closurecondition} but may appear dynamically when the flow of the vertex couplings is included. Such an investigation is beyond the scope of this work and will be considered elsewhere. Therefore, in this work we treat the second class of trajectories as UV complete but we cannot make reliable statements about their IR properties. The last class of trajectories corresponds to the ones starting from NGFP$_2$ in the IR and terminates at the singular hypersurfaces \eqref{singularhypersurfaces} at finite $k$. Their behavior is shown in the bottom line of Fig.\ \ref{RGtrajectClass1}. As a result, the third class of the RG trajectories is UV incomplete while the IR component is governed by NGFP$_2$. This may correspond to an effective field theory description of quantum gravity. RG trajectories connecting singular behaviors in both the UV and IR do not exist as can readily be concluded from the sandwich structure shown in Fig.\ \ref{singular2}.

\begin{figure}
 	\includegraphics[width = 0.5\textwidth]{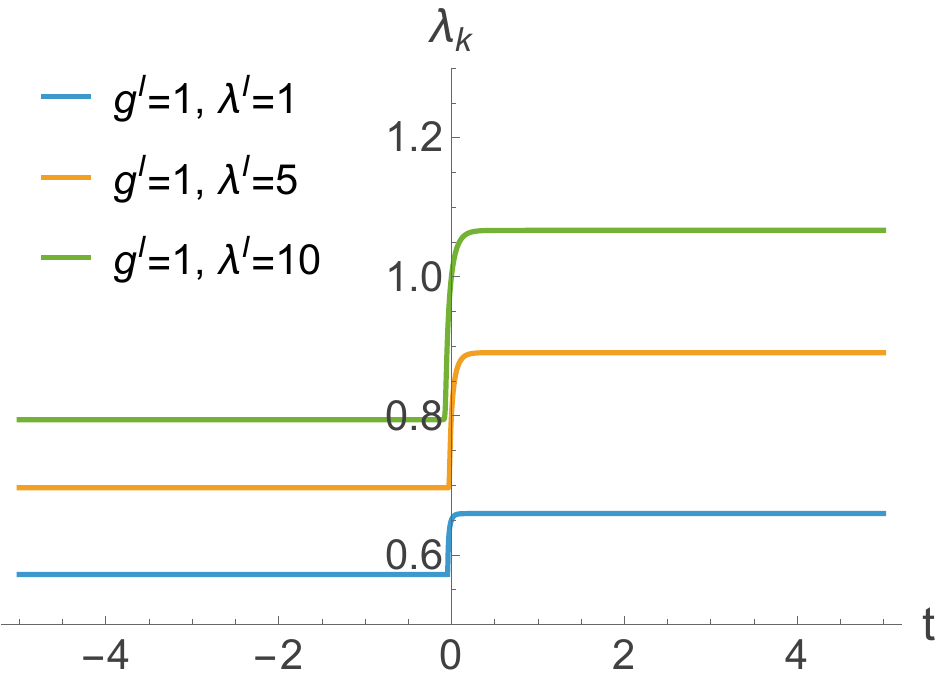} 
 	\includegraphics[width = 0.5\textwidth]{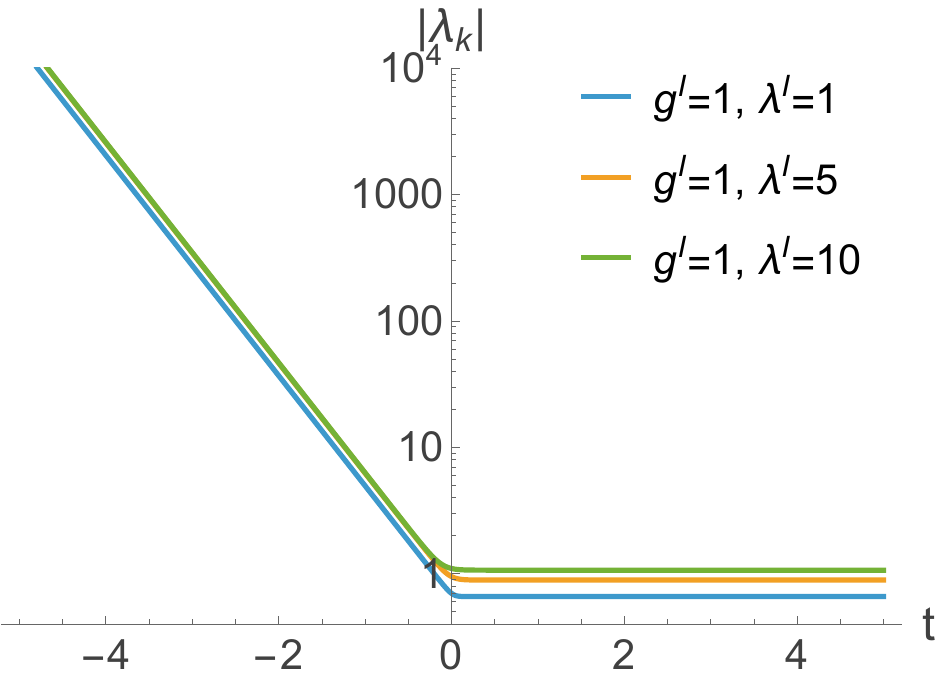} 
    {\begin{center}
    \includegraphics[width = 0.5\textwidth]{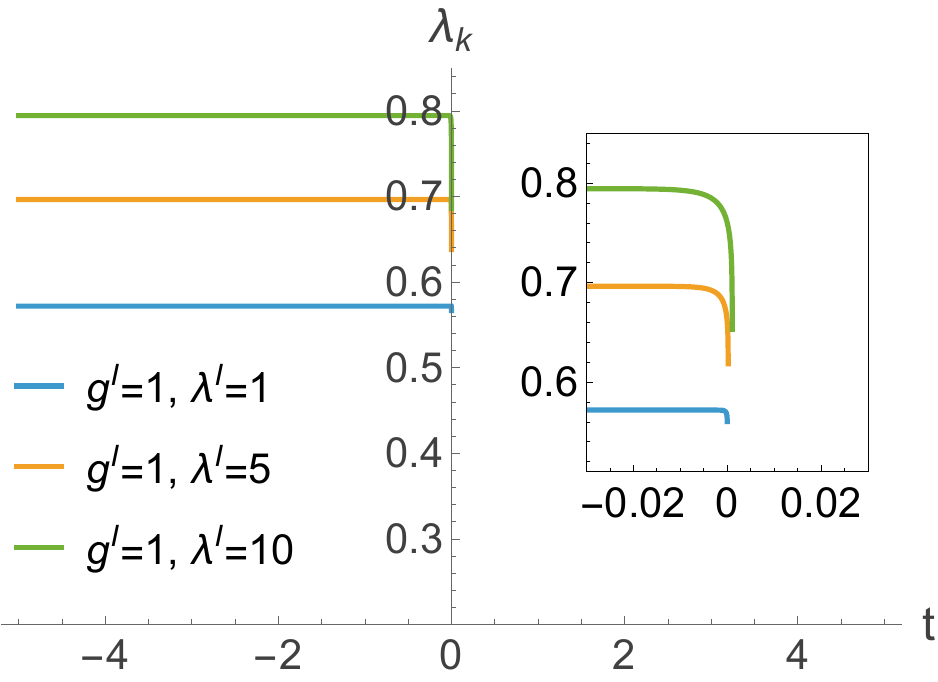} \end{center}}\caption{\label{RGtrajectUP} 
    The scaling properties of the cosmological constant $\lambda_k$ for three classes of RG trajectories living on the subspace above the singular hypersurface. The subfigure on the upper-left panel gives the first class of trajectories that connect NGFP$_3$ and NGFP$_4$ in the IR and UV, respectively. The second class of trajectories for different values of external parameters are shown in the top-right plot. These trajectories are attracted in NGFP$_4$ in the UV but come with divergent $\lambda_k$ in the IR. The bottom figure corresponds to the last class of trajectories that start from NGFP$_3$ in the IR but terminate at finite values of $k$.}
 \end{figure}

We then proceed with the investigation of the subspace above the singular hypersurfaces $\gamma^{\text{sing}}_1$ and $\gamma^{\text{sing}}_2$. Based on the stability properties reported in Table \ref{TableFPPara} the fixed points NGFP$_3$ and NGFP$_4$ may serve as candidates for the IR and UV completion, respectively. Since both families come with very large critical exponents, the existence of these fixed points is much more speculative and needs to be supported by further investigations. Nevertheless, we proceed by analyzing the RG flow in this region as well. Similarly to the previous case, the RG trajectories in this region fall into three classes as well. The first class comprises the trajectories connecting NGFP$_3$ and NGFP$_4$ in the IR and UV, respectively. This class describes UV and IR complete theories with the dimensionful cosmological constant $\Lambda_k$ driven to zero as $k\rightarrow 0$. The second class of trajectories reaches NGFP$_4$ in the UV but diverges in the IR with $\lambda_k\rightarrow \infty$. We notice that the expansion of beta function \eqref{expansionbetalam} and its asymptotic solution \eqref{aysmplam} also apply in this case. The last class of trajectories in this region starts from NGFP$_3$ in the IR but terminates at $\gamma^{\text{sing}}_2$ at a finite scale $k$. The scaling properties of the cosmological constant $\lambda_k$ along these three classes of trajectories are summarized in Figure \ref{RGtrajectUP}.  
 
Finally, we comment on the relation between our results and  computations of the flow for the two-point function appearing in previous works. In this work, we introduced avatars of the Newton coupling and cosmological constant in the three- and four-point vertices which are then treated as external parameters. Since these couplings of higher-order vertices are not determined dynamically by the flow equation, they must be fixed at some specific values when evaluating the fixed points and RG trajectories. As a result, some information about the system away from its NGFPs may be lost if the dynamics of these couplings is not included. This issue becomes more obvious when considering the IR component or the global picture of the RG flow. For instance, the existence of a GFP has been confirmed in almost all computations of the asymptotic safety program, while it can be retained from the family NGFP$_1$ only for the case with $g^I=0$. Thus, one cannot observe NGFP$_1$ and the GFP at the same time when the external parameters are taken constant. This also happens for the IR fixed point situated at $\{g^I=0, \lambda_k=\frac{1}{2} \}$, which has been observed in many  fluctuation computations of the graviton two-point function \cite{Christiansen:2012rx,Christiansen:2014raa,Fehre:2021eob,Saueressig:2023tfy,Korver:2024sam,Saueressig:2025ypi}. Our results show that such an IR fixed point becomes NGFP$_2$ when the external parameter $g^I$ is non-zero. Therefore, to maintain the IR completion provided by this fixed point, the parameter $g^I$ must be driven dynamically to zero in the IR. In fact, a dynamical treatment of the couplings of the higher-order vertices is also needed for the evaluation of the RG trajectories. When considering the trajectories connecting the UV and IR, the couplings from the higher-order vertices in principle can change along these trajectories. In this way, one may be able to get trajectories with NGFP$_1$ and the GFP as the UV and IR completion, respectively. Moreover, this feature suggests that the scaling properties from RG trajectories with fixed external parameters in Figs.\ \ref{RGtrajectClass1} and \ref{RGtrajectUP} cannot fully describe the global picture of the RG flow, and thus need to be improved by including the scale dependence of the parameters $g^I$ and $\lambda^I$. This will only be considered in future work. 
\subsection{Quantifying Lorentz-symmetry breaking of the linear ADM-split}
At this stage it is instructive to compare the fixed-point structure resulting from the linear split \eqref{linearsplitxi} and the composite field \eqref{TransFromADMToNew}. This comparison serves as a benchmark for evaluating the Lorentz symmetry violation introduced by the linear split at the quantitative level. Moreover, it gives insights on the robustness of the NGFPs. 

We start by equipping the transformation \eqref{TransFromADMToNew} with parameters $\{ J_i\}$, with $i=1,2,\cdot\cdot\cdot,10$ which interpolate between the linear split for $J_i = 0$, and the composite field $J_i = 1$,
\begin{equation}\label{TransFromADMToNewWithParam}
    \begin{split}
        \hat{\sigma}_{ij} =& \hat{\sigma}'_{ij} + \mathcal{O}(\hat{\Xi}^5), \\
        \hat{N}_i=&\hat{N}'_i+\mathcal{O}(\hat{\Xi}^5),\\
        \hat{N}_{J_i} =&  \frac{1}{2}\hat{\chi}- \frac{1}{8}J_1 \hat{\chi}^2-\frac{1}{2}J_2 \hat{N}'^i\hat{N}'_i+\frac{1}{16}J_3 \hat{\chi}^3+\frac{1}{4} J_4 \hat{\chi}\hat{N}'^i\hat{N}'_i+\frac{1}{2}J_5 \hat{N}'^i\hat{N}'^j\hat{\sigma}'_{ij}-\frac{5}{128}J_6 \hat{\chi}^4\\
    &-\frac{3}{16}J_7 \hat{\chi}^2\hat{N}'_i\hat{N}'^i-\frac{1}{8}J_8 \hat{N}'_i\hat{N}'^i\hat{N}'_j\hat{N}'^j-\frac{1}{4}J_9 \hat{\chi}\hat{N}'^i\hat{N}'^j\hat{\sigma}'_{ij}-\frac{1}{2}J_{10}\hat{N}'^i\hat{N}'^j\hat{\sigma}_i^{~k}\hat{\sigma}'_{jk} + \mathcal{O}(\hat{\Xi}^5).
    \end{split}
\end{equation} 
Generalizing the setup considered in previous subsections to this transformation leads to a $J_i$-dependent effective average action $\Gamma_k[\hat{\Xi},\bar{\Xi};J_i]$.  By solving the Wetterich equation we can get the $J_i$-dependence of the flow equation. We proceed by analyzing this dependence schematically. After introducing the parameters $J_i$, the right-hand side of the projected flow equation comes with different coefficients for the $p^2_0$ and $\vec{p}^{\,2}$ components of the two-point function. Following \cite{Saueressig:2023tfy}, we can get two sets of beta functions by projecting on the corresponding momentum components which we refer to the $p_0$- and $\vec{p}$-projection. Since our computation focuses on the two-point function of $\hat{\sigma}_{ij}$, only the parameters $J_1$, $J_2$, $J_5$ and $J_{10}$ will appear in the flow. This feature is confirmed by our explicit computation. Considering that the parametric flows are quite lengthy, we will not give the full expressions here. The explicit flow equations as well as the code implementing the computations can be found in \cite{WangNonlinearFieldCode}.

Before establishing the relation between the flows from the ADM fields and the new fields, we first summarize the NGFPs arising from the linear split in Table \ref{TableFPADM} for two typical sets of parameters $g^I$ and $\lambda^I$.   
\begin{table}
 {\small
 	\begin{center}
 		\begin{tabular}{| c c | c | c | c  c  c  |  }
 			\hline \hline
 		\multicolumn{2}{|c|}{Parameters}&Projections & Fixed Points  &\multicolumn{3}{c|}{Couplings and Critical Exponents}\\
 			\hline	
 			$g^I$ & $\lambda^I$  &~& ~ & $\lambda_*$ &  $\eta_h$ & $\theta_\lambda$  \\ 
            \hline
               \multirow{14}{*}{1}	&	\multirow{14}{*}{1} &\multirow{7}{*}{$p_0$-projection} & NGFP$_1$ & $-0.004565$ & $0.02047$ & $2.041$ \\ 
 	                          ~	&	~   &	~               &NGFP$_2$ & $0.3835$  & $2.747$          &  $-26.72$\\    
 	                            ~	&	~  &	~                 &NGFP$_3$ & $0.7616$  & $1.831$          & $42.94$  \\
                               	~	&	~   &	~               &NGFP$_4$   & $0.5562$  & $-34.52$  &  $1.224\times10^3$\\
                                ~	&	~   &	~               &NGFP$_5$ & $0.6471$  & $275.9$          & $1.536\times10^{4}$ \\
                                 ~	&	~    &	~              &NGFP$_6$ & $0.6632$  & $3.943\times10^{4}$          &$-2.400\times10^{8}$ \\
                               ~	&	~   &	~               &NGFP$_7$ & $0.6878$  & $111.5$          & $-8.245\times10^{3}$  \\
              \cline{3-7}
                                ~	&	~   &\multirow{7}{*}{$\vec{p}$-projection} & NGFP$_1$ &$-0.004566$ & $0.02151$ & $2.040$ \\  
 	                          ~	&	~   &	~               &NGFP$_2$ & $0.3718$ & $2.620$ & $-30.12$\\   
 	                            ~	&	~  &	~                 &NGFP$_3$ & $0.7424$ & $1.708$ & $57.15$\\
                               	~	&	~   &	~               &NGFP$_4$ & $0.5536$ & $62.70$ & $-2.065\times10^3$\\
                                ~	&	~   &	~               &NGFP$_5$ & $0.6464$ & $-79.98$ & $-4.336\times10^{3}$\\
                                 ~	&	~    &	~         &NGFP$_6$  & $0.6631$ & $-1.095\times10^3$ & $6.590\times10^{6}$\\
                               ~	&	~   &	~               &NGFP$_7$ &     $0.6887$ & $-97.36$ & $6.988\times10^{3}$\\
            \hline
\multirow{10}{*}{10}	&	\multirow{10}{*}{10} &\multirow{5}{*}{$p_0$-projection} & NGFP$_1$ & $-0.6480$ & $0.7709$ & $4.581$ \\ 
 	                          ~	&	~   &	~               &NGFP$_2$ & $-0.1441$  & $6.787$          &  $-32.52$\\    
 	                            ~	&	~  &	~                 &NGFP$_3$ & $1.542$  & $1.357$          &$11.60$ \\
                               	~	&	~   &	~               &NGFP$_4$   & $0.6666$  & $5.703\times10^8$  &  $-8.612\times10^{21}$\\
                                ~	&	~   &	~               &NGFP$_5$ & $1.087$  & $19.37$          & $-181.1$ \\
              \cline{3-7}
                                ~	&	~   &\multirow{5}{*}{$\vec{p}$-projection} & NGFP$_1$ &$-0.6504$ & $0.7863$ & $4.507$ \\  
 	                          ~	&	~   &	~               &NGFP$_2$ & $-0.1457$ & $6.805$ & $-33.15$\\   
 	                            ~	&	~  &	~                 &NGFP$_3$ & $1.537$ & $1.344$ & $11.42$\\
                               	~	&	~   &	~               &NGFP$_4$   &$0.6666$ & $-1.188\times10^6$ & $1.794\times10^{19}$\\
                                ~	&	~   &	~               &NGFP$_5$ & $1.090$ & $20.54$ & $-196.5$\\
            \hline
 		\end{tabular}
 	\end{center}
}
 	\caption{Fixed-point values $\lambda_*$ and anomalous dimension $\eta_h$ and critical exponent $\theta_\lambda$ for different external parameters $(g^I, \lambda^I)$ from the ADM fluctuations with a linear split $(J_i = 0)$.}\label{TableFPADM}
 \end{table}   
We first notice that the linear split gives more fixed points than the composite field computation. Moreover, the number of fixed points depends on the parameters $g^I$ and $\lambda^I$. Our numerical analysis reveals that the fixed points NGFP$_i$ with $i=1,2, \cdot\cdot\cdot,5$ found in the system with $g^I=\lambda^I=10$ can be found in a very large parameter space with $g^I \sim \lambda^I \sim 500$. Among all the fixed points, the families NGFP$_{1,2,3}$ are quite stable under changes in the projection method and also possess reasonable critical exponents. Moreover, the Lorentz symmetry violation appears to be minor in these cases, indicated by the small difference in fixed-point values and critical exponents.  

\begin{figure}
 	\includegraphics[width = 0.45\textwidth]{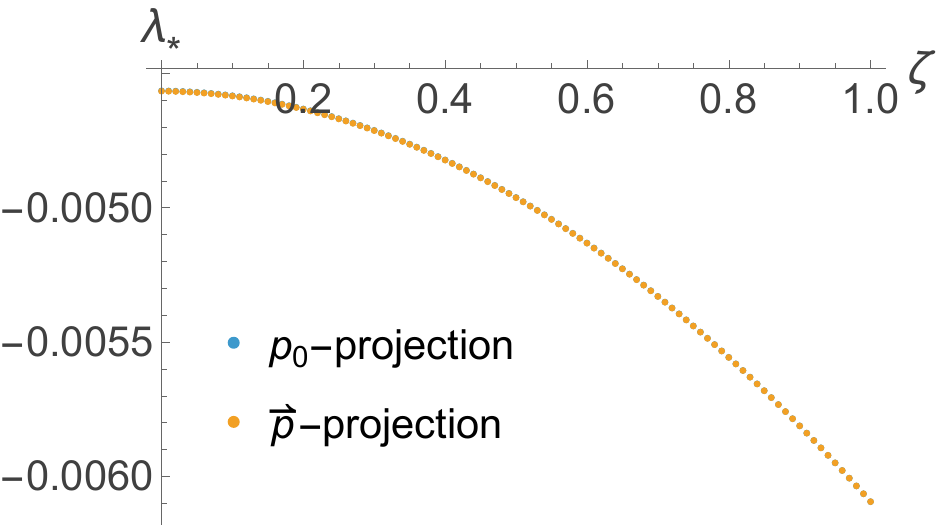} 
 	\includegraphics[width = 0.45\textwidth]{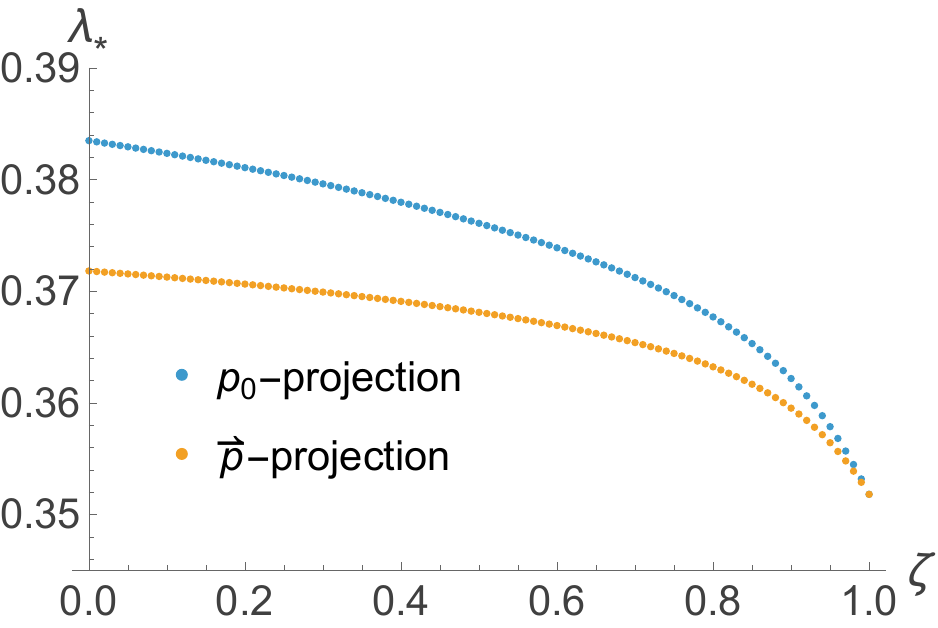} 
    \includegraphics[width = 0.45\textwidth]{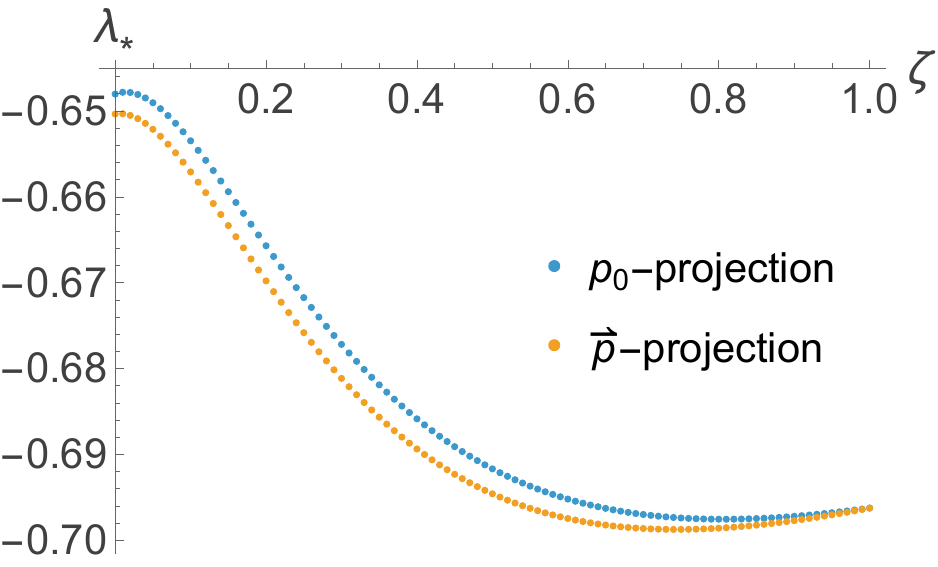} 
    \includegraphics[width = 0.45\textwidth]{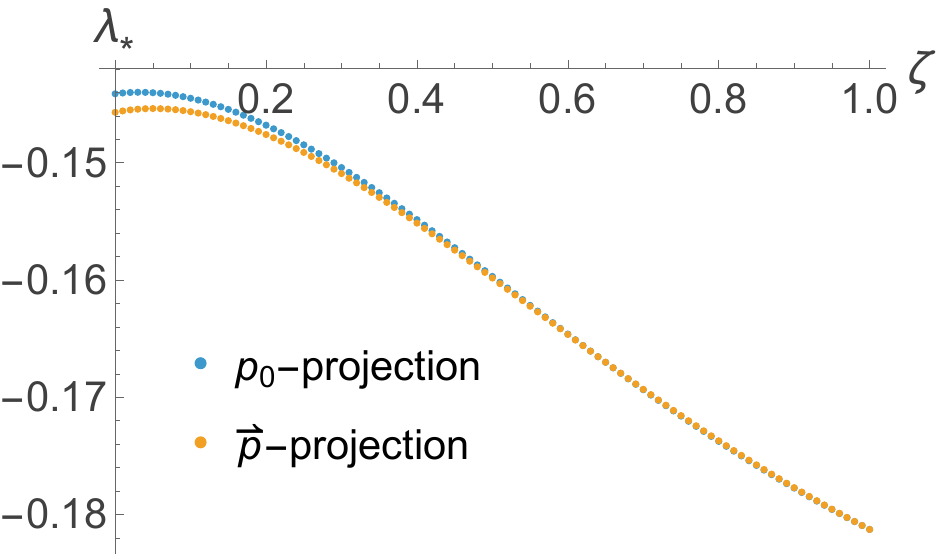}
\caption{ The continuous deformation of the fixed points NGFP$_1$ (left column) and NGFP$_2$ (right column) for parameters $g^I=\lambda^I=1$ (top line) and $g^I=\lambda^I=10$ (bottom line). The parameter $\zeta$ interpolates between the linear split and the composite field computation for $\zeta = 0$ and $\zeta = 1$, respectively. Notably, the fixed points obtained from the $p_0$- and $\vec{p}$-projections merge into a covariant fixed point at $\zeta = 1$.}\label{DeformationOFNGFP}
 \end{figure}

\begin{figure}
\begin{center}
 	\includegraphics[width = 0.48\textwidth]{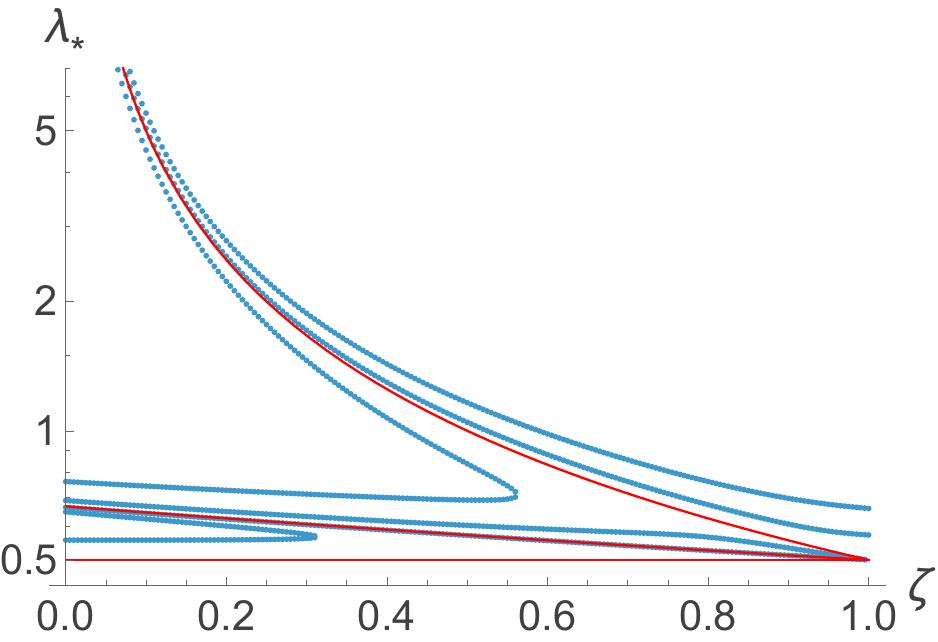} 
 	\includegraphics[width = 0.48\textwidth]{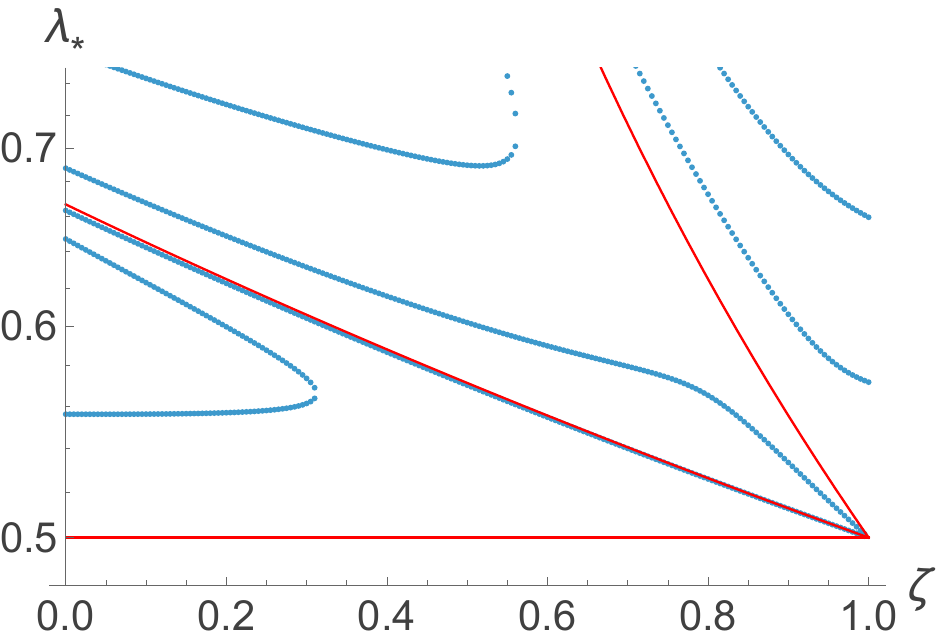} 
\end{center}
\caption{Deformation of the NGFP$_i$ with $i=3,4,5,6,7$ found in the linear split with $g^I=\lambda^I=1$ under the $p_0$-projection. The blue dots denote the positions of the NGFP$_i$. The red lines represent three singularities in the propagator, $\lambda_*=\frac{1}{2}$, $\lambda_*=\frac{1}{2 \zeta}$, $\lambda_*=\frac{2}{3+\zeta}$. One finds that none of the fixed points survives in the limit $\zeta \rightarrow 1$. Similarly, the fixed points NGFP$_3$ and NGFP$_4$ reported in the composite field computation approach infinity as $\zeta \rightarrow 0$. The right diagram zooms into the bottom-left corner of the full analysis shown at the left.      
    }\label{AnihilationOFNGFP}
 \end{figure}

After obtaining the results for the linear split, we continuously deform these fixed points to the covariant result. We do this interpolation by setting $J_1=J_2=J_5=J_{10}=\zeta$ and varying $\zeta$ between 0 and 1. Our numerical analysis yields that only NGFP$_1$ and NGFP$_2$ found in linear split can be continuously deformed into the fixed points found with the composite field. We present such a continuous deformation for NGFP$_1$ and NGFP$_2$ for the sets $g^I=\lambda^I=1$ and $g^I=\lambda^I=10$ in Fig.\ \ref{DeformationOFNGFP}.  
In contrast, the other fixed points found in Table \ref{TableFPADM} cannot be related to the ones obtained with the composite field. They either annihilate with each other or with fixed points coming in from  infinity, or hit the singularity arising from the propagator. We illustrate these mechanisms in Fig.\  \ref{AnihilationOFNGFP} for the parameters $g^I=\lambda^I=1$ and the $p^0$-projection. 
The figure also shows that the fixed points NGFP$_3$ and NGFP$_4$ of Table \ref{TableFPPara} cannot be continuously deformed into NGFPs of the linear split.  

The continuous deformation of NGFP$_1$ and NGFP$_2$ provides the possibility to build an explicit map between the results obtained in the linear split and the composite field computations. This map allows us to trace the same fixed point across different choices of fluctuation fields, thus establishing an explicit and quantitative relation between the results from the same theory with different dynamical variables. We also notice that the field transformation itself may generate fixed points within a given truncation, like NGFP$_3$ reported in Table \ref{TableFPADM}, which are even stable under changes in projection method and come with relatively reasonable critical exponents.

\section{Summary and Conclusions}\label{Conclusion}
The Arnowitt-Deser-Misner (ADM) decomposition equips the spacetime with a foliation structure and introduces a preferred time direction. This feature makes it an ideal tool for studying the role of time in quantum gravity. While a lot of progress and interesting results have been produced based on the ADM decomposition, applying this decomposition in quantum field theory may lead to results that break the Lorentz covariance. An explicit example are the Lorentz-invariance-violating RG flows in \cite{Saueressig:2023tfy, Korver:2024sam, Saueressig:2025ypi}. 

In this work, we systematically investigate the origin of this Lorentz-symmetry violation by relating the ADM vertices and the covariant vertices with the chain rule. Since the relation between fluctuations in the time component in the covariant and ADM fields is nonlinear, the ADM vertex of a specific order is given by mixture of covariant vertices of different orders. This mixture occurs only when considering vertices associated with the time-direction and leads to a non-covariant transformation law. In contrast, the ADM vertices with spatial indices inherit a Lorentz-covariant structure from the covariant vertices. This result explicitly clarifies that the Lorentz-symmetry violation in the ADM vertices originates from the asymmetry between the spatial and temporal components of the metric under the ADM decomposition. On more general grounds, this exemplifies that nonlinear field transformations rearrange the vertex structure of a theory in such a way that vertices of a fixed order in one formulation are mapped to sets of vertices of varying order in the other. This redistribution of vertices becomes concerning if symmetries are no longer manifest. Considering the role played by the spacetime symmetry, our investigation then suggests that the dynamical fields of the theory should be chosen carefully, as the Lorentz symmetry may be violated in subtle ways when approximations about the vertex structure are made.   

Inspired by the discussion on non-covariant vertices, we develop two methods to retain Lorentz covariance order by order in a vertex expansion. The first approach formulates the dynamics in terms of composite fields made from the ADM fields. The second path uses the background field method with a nonlinear split between the background and fluctuation fields in the ADM formalism itself. Both constructions have sufficient freedom to remove the non-covariant contributions from the resulting vertices. Moreover, the approaches are shown to be equivalent in the sense that the resulting new vertex structure is identical under the identification \eqref{fieldmap}. This result entails a profound consequence for the gravitational asymptotic safety program: all results obtained from a vertex expansion based on the covariant approach can be reinterpreted as being obtained from the ADM formalism using a specific, nonlinear split between background and fluctuation fields. This constitutes an important structural insight, especially in the context of asymptotic safety at Lorentzian signature spacetimes. The added value of this perspective is the relation \eqref{WickRotationOfNewFields} which allows to facilitate the Wick rotation from the Euclidean spacetime to the Lorentzian one by an analytic continuation of the lapse function in a background independent way.

We then provide explicit examples for composite fields made from the ADM fields which retain Lorentz covariance in the vertex structure. The condition of Lorentz covariance does not fix the composite field uniquely. Therefore we work out two explicit examples. The simplest example coincides with the spacetime metric interpreted as a composite field. Our second example is inspired by the conformal parametrization of the metric \cite{Martini:2021slj, Ohta:2015fcu}, illustrating that the relation between the spatial metric can also be nonlinear while still maintaining Lorentz covariant vertices. We then tested the composite field tailored to fluctuations of the covariant spacetime metric in the framework of the RG computations \cite{Saueressig:2023tfy, Korver:2024sam, Saueressig:2025ypi} which studied the RG flow of the graviton two-point function based on a vertex expansion of the Wetterich equation. This setup is sufficient to check that the RG flow is manifestly Lorentz invariant while keeping the computation relatively simple. The actual computation requires information on the couplings appearing in the three- and four-point vertices. To close the system, we treat these couplings as free coefficients and obtain the RG flow depending on these parameters. The resulting flow for the two-point function is shown to be Lorentz invariant. This demonstrates explicitly that the nonlinear composite field made from the ADM fields proposed in this work leads to RG flows preserving Lorentz symmetry. 

After obtaining the RG flow, we then analyze the UV and IR completion of the theory and investigate the global picture of RG trajectories. First, we identify four families of interacting fixed points, labeled by NGFP$_1$ to NGFP$_4$, as functions of the external parameters. These four families and their properties turn out to be largely insensitive to the variation of external parameters. In particular, there is no fixed point annihilation that could lead to a weak gravity bound \cite{Christiansen:2017gtg,Eichhorn:2019yzm,Eichhorn:2021qet, Eichhorn:2011pc,Eichhorn:2016esv,Eichhorn:2017eht,Knorr:2022ilz,Eichhorn:2022gku,deBrito:2023myf} in our approximation. The four families are separated into two pairs $\{ \text{NGFP}_1,\text{NGFP}_2\}$ and $\{\text{NGFP}_3, \text{NGFP}_4\}$ by singular hypersurfaces of the flow equation. The family NGFP$_1$ comes with one UV relevant direction and could serve as the UV completion. The family NGFP$_2$ is equipped with one negative critical exponent and can be connected to the family NGFP$_1$ by an RG trajectory. Thus, NGFP$_2$ can be regarded as a candidate for the IR completion. The pair $\{\text{NGFP}_3, \text{NGFP}_4\}$ shares the same structural properties with  NGFP$_4$ and NGFP$_3$ serving as the candidates for UV and IR completions. We notice that only NGFP$_1$ possesses  good stability properties characterized by a small anomalous dimension. This feature is a strong indicator that the family NGFP$_1$ is a genuine fixed point of the theory. Conversely, the other three families of fixed points need to be checked with a refined truncation or an improved projection method before establishing them as physical.   

The explicit expression for the composite field also provides the possibility to connect the results obtained from different sets of dynamical fields. For this purpose, we equip the nonlinear terms in the field transformation with parameters that interpolate between the linear split of the ADM fields and the composite fields. This leads to a parametric flow that allows us to investigate how the fixed-point structure deforms under changes in the choice of dynamical fields. Our results show that the linear split gives rise to more fixed points than the covariant component field. However, some of these fixed points cannot be related to the fixed points identified with the composite fields by a continuous variation of the parameters. These additional fixed points either annihilate with each other or with fixed points coming in from infinity, or terminate in a singularity from the propagator. In contrast, the family NGFP$_1$, identified as a candidate for the UV completion of the theory with the composite fields, can be continuously deformed into an interacting fixed point found with the linear split. The stability of NGFP$_1$ under changes in the choice of dynamical fields constitutes one of the notable results of this work. On more general grounds, this investigation provides a means of quantitatively relating the results obtained in the ADM and covariant formulations of asymptotic safety. On the other hand, we notice that the fixed points found in the ADM case that cannot be related to the fixed points identified with the composite fields may still come with a relatively reasonable critical exponent and be stable under changes in the projection method. This type of fixed points cannot be excluded solely by their critical exponents or their sensitivity to projection methods in the ADM computations. In this case, the stability of fixed points under field transformations may provide an additional criterion for identifying physical fixed points. 

Another interesting feature of our setup is that the dimensionless couplings from higher-order vertices are treated as scale-independent parameters. This allows us to distinguish the couplings in the two-point function from the ones in the higher-order vertices and extract the non-Gaussian fixed points with a relatively simple computation. This approximation misses some information on the IR completion and global structure of the RG trajectories though. The reason is simply that in a more elaborate computation, these couplings will depend on the coarse-graining scale and change along an RG trajectory. This motivates several natural extensions of our current work. First, one could aim for a more complete picture by computing the scale-dependence of the couplings associated with three-point vertices. Second, our work extracts the graviton anomalous dimension from the $p^2$-term in the graviton two-point function, and neglects a potential momentum dependence. Thus, another possible improvement of the current approximation is the inclusion of the full momentum dependence in the graviton propagator. Such an investigation can be implemented by the bi-local projection method \cite{Christiansen:2012rx,Christiansen:2014raa,Denz:2016qks} or the pseudo-spectral method \cite{Bosma:2019aiu,Knorr:2019atm}. These steps are left for future work.   

\acknowledgments

We thank J.\ Ambj{\o}rn, J.\ Fernandez Molinero, B.\ Knorr, R.\ Loll, and M.\ Schiffer for useful discussions. 


\bibliography{bibliography.bib}

@article{Buoninfante:2024yth,
    author = "Buoninfante, Luca and others",
    title = "{Visions in quantum gravity}",
    eprint = "2412.08696",
    archivePrefix = "arXiv",
    primaryClass = "hep-th",
    doi = "10.21468/SciPostPhysCommRep.11",
    month = "12",
    year = "2024"
}

@article{Ambjorn:2012jv,
 archiveprefix        = {arXiv},
 author               = {Ambjorn, J. and Goerlich, A. and Jurkiewicz, J. and Loll, R.},
 doi                  = {10.1016/j.physrep.2012.03.007},
 eprint               = {1203.3591},
 journal              = {Phys. Rept.},
 pages                = {127--210},
 primaryclass         = {hep-th},
 title                = {{Nonperturbative Quantum Gravity}},
 volume               = {519},
 year                 = {2012},
 }

@article{Arnowitt:1962hi,
 archiveprefix        = {arXiv},
 author               = {Arnowitt, Richard L. and Deser, Stanley and Misner, Charles W.},
 doi                  = {10.1007/s10714-008-0661-1},
 eprint               = {gr-qc/0405109},
 journal              = {Gen. Rel. Grav.},
 pages                = {1997--2027},
 title                = {{The Dynamics of general relativity}},
 volume               = {40},
 year                 = {2008},
 }

@article{Baldazzi:2018mtl,
 archiveprefix        = {arXiv},
 author               = {Baldazzi, Alessio and Percacci, Roberto and Skrinjar, Vedran},
 doi                  = {10.1088/1361-6382/ab187d},
 eprint               = {1811.03369},
 journal              = {Class. Quant. Grav.},
 number               = {10},
 pages                = {105008},
 primaryclass         = {gr-qc},
 title                = {{Wicked metrics}},
 volume               = {36},
 year                 = {2019},
 }

@article{Banerjee:2022xvi,
 archiveprefix        = {arXiv},
 author               = {Banerjee, Rudrajit and Niedermaier, Max},
 doi                  = {10.1016/j.nuclphysb.2022.115814},
 eprint               = {2201.02575},
 journal              = {Nucl. Phys. B},
 pages                = {115814},
 primaryclass         = {hep-th},
 title                = {{The spatial Functional Renormalization Group and Hadamard states on cosmological spacetimes}},
 volume               = {980},
 year                 = {2022},
 }

@article{Bardeen:1980kt,
 author               = {Bardeen, James M.},
 doi                  = {10.1103/PhysRevD.22.1882},
 journal              = {Phys. Rev. D},
 pages                = {1882--1905},
 title                = {{Gauge Invariant Cosmological Perturbations}},
 volume               = {22},
 year                 = {1980},
 }

@article{Biemans:2017zca,
 archiveprefix        = {arXiv},
 author               = {Biemans, Jorn and Platania, Alessia and Saueressig, Frank},
 doi                  = {10.1007/JHEP05(2017)093},
 eprint               = {1702.06539},
 journal              = {JHEP},
 pages                = {093},
 primaryclass         = {hep-th},
 title                = {{Renormalization group fixed points of foliated gravity-matter systems}},
 volume               = {05},
 year                 = {2017},
 }

@article{Bosma:2019aiu,
 archiveprefix        = {arXiv},
 author               = {Bosma, Lando and Knorr, Benjamin and Saueressig, Frank},
 doi                  = {10.1103/PhysRevLett.123.101301},
 eprint               = {1904.04845},
 journal              = {Phys. Rev. Lett.},
 number               = {10},
 pages                = {101301},
 primaryclass         = {hep-th},
 title                = {{Resolving Spacetime Singularities within Asymptotic Safety}},
 volume               = {123},
 year                 = {2019},
 }

@article{Christiansen:2012rx,
 archiveprefix        = {arXiv},
 author               = {Christiansen, Nicolai and Litim, Daniel F. and Pawlowski, Jan M. and Rodigast, Andreas},
 doi                  = {10.1016/j.physletb.2013.11.025},
 eprint               = {1209.4038},
 journal              = {Phys. Lett. B},
 pages                = {114--117},
 primaryclass         = {hep-th},
 title                = {{Fixed points and infrared completion of quantum gravity}},
 volume               = {728},
 year                 = {2014},
 }

@article{Christiansen:2014raa,
 archiveprefix        = {arXiv},
 author               = {Christiansen, Nicolai and Knorr, Benjamin and Pawlowski, Jan M. and Rodigast, Andreas},
 doi                  = {10.1103/PhysRevD.93.044036},
 eprint               = {1403.1232},
 journal              = {Phys. Rev. D},
 number               = {4},
 pages                = {044036},
 primaryclass         = {hep-th},
 title                = {{Global Flows in Quantum Gravity}},
 volume               = {93},
 year                 = {2016},
 }

@article{Christiansen:2015rva,
 archiveprefix        = {arXiv},
 author               = {Christiansen, Nicolai and Knorr, Benjamin and Meibohm, Jan and Pawlowski, Jan M. and Reichert, Manuel},
 doi                  = {10.1103/PhysRevD.92.121501},
 eprint               = {1506.07016},
 journal              = {Phys. Rev. D},
 number               = {12},
 pages                = {121501},
 primaryclass         = {hep-th},
 title                = {{Local Quantum Gravity}},
 volume               = {92},
 year                 = {2015},
 }

@article{Codello:2008vh,
 archiveprefix        = {arXiv},
 author               = {Codello, Alessandro and Percacci, Roberto and Rahmede, Christoph},
 doi                  = {10.1016/j.aop.2008.08.008},
 eprint               = {0805.2909},
 journal              = {Annals Phys.},
 pages                = {414--469},
 primaryclass         = {hep-th},
 title                = {{Investigating the Ultraviolet Properties of Gravity with a Wilsonian Renormalization Group Equation}},
 volume               = {324},
 year                 = {2009},
 }

@article{Craps:2014wga,
 archiveprefix        = {arXiv},
 author               = {Craps, Ben and De Jonckheere, Tim and Koshelev, Alexey S.},
 doi                  = {10.1088/1475-7516/2014/11/022},
 eprint               = {1407.4982},
 journal              = {JCAP},
 pages                = {022},
 primaryclass         = {hep-th},
 title                = {{Cosmological perturbations in non-local higher-derivative gravity}},
 volume               = {11},
 year                 = {2014},
 }

@article{Denz:2016qks,
 archiveprefix        = {arXiv},
 author               = {Denz, Tobias and Pawlowski, Jan M. and Reichert, Manuel},
 doi                  = {10.1140/epjc/s10052-018-5806-0},
 eprint               = {1612.07315},
 journal              = {Eur. Phys. J. C},
 number               = {4},
 pages                = {336},
 primaryclass         = {hep-th},
 title                = {{Towards apparent convergence in asymptotically safe quantum gravity}},
 volume               = {78},
 year                 = {2018},
 }

@article{Draper:2020bop,
 archiveprefix        = {arXiv},
 author               = {Draper, Tom and Knorr, Benjamin and Ripken, Chris and Saueressig, Frank},
 doi                  = {10.1103/PhysRevLett.125.181301},
 eprint               = {2007.00733},
 journal              = {Phys. Rev. Lett.},
 number               = {18},
 pages                = {181301},
 primaryclass         = {hep-th},
 title                = {{Finite Quantum Gravity Amplitudes: No Strings Attached}},
 volume               = {125},
 year                 = {2020},
 }

@article{Draper:2020knh,
 archiveprefix        = {arXiv},
 author               = {Draper, Tom and Knorr, Benjamin and Ripken, Chris and Saueressig, Frank},
 doi                  = {10.1007/JHEP11(2020)136},
 eprint               = {2007.04396},
 journal              = {JHEP},
 pages                = {136},
 primaryclass         = {hep-th},
 title                = {{Graviton-Mediated Scattering Amplitudes from the Quantum Effective Action}},
 volume               = {11},
 year                 = {2020},
 }

@article{Dupuis:2020fhh,
 archiveprefix        = {arXiv},
 author               = {Dupuis, N. and Canet, L. and Eichhorn, A. and Metzner, W. and Pawlowski, J. M. and Tissier, M. and Wschebor, N.},
 doi                  = {10.1016/j.physrep.2021.01.001},
 eprint               = {2006.04853},
 journal              = {Phys. Rept.},
 pages                = {1--114},
 primaryclass         = {cond-mat.stat-mech},
 title                = {{The nonperturbative functional renormalization group and its applications}},
 volume               = {910},
 year                 = {2021},
 }

@article{Eichhorn:2017eht,
 archiveprefix        = {arXiv},
 author               = {Eichhorn, Astrid and Held, Aaron},
 doi                  = {10.1103/PhysRevD.96.086025},
 eprint               = {1705.02342},
 journal              = {Phys. Rev. D},
 number               = {8},
 pages                = {086025},
 primaryclass         = {gr-qc},
 title                = {{Viability of quantum-gravity induced ultraviolet completions for matter}},
 volume               = {96},
 year                 = {2017},
 }

@InBook{Eichhorn:2022gku,
  author    = {Eichhorn, Astrid and Schiffer, Marc},
  editor    = {Bambi, Cosimo and Modesto, Leonardo and Shapiro, Ilya},
  pages     = {1--87},
  publisher = {Springer Nature Singapore},
  title     = {Asymptotic Safety of Gravity with Matter},
  year      = {2023},
  address   = {Singapore},
  isbn      = {978-981-19-3079-9},
  booktitle = {Handbook of Quantum Gravity},
  doi       = {10.1007/978-981-19-3079-9_22-1},
  url       = {https://doi.org/10.1007/978-981-19-3079-9_22-1},
}

@article{Fehre:2021eob,
 archiveprefix        = {arXiv},
 author               = {Fehre, Jannik and Litim, Daniel F. and Pawlowski, Jan M. and Reichert, Manuel},
 doi                  = {10.1103/PhysRevLett.130.081501},
 eprint               = {2111.13232},
 journal              = {Phys. Rev. Lett.},
 number               = {8},
 pages                = {081501},
 primaryclass         = {hep-th},
 title                = {{Lorentzian Quantum Gravity and the Graviton Spectral Function}},
 volume               = {130},
 year                 = {2023},
 }

@article{Gies2012,
 archiveprefix        = {arXiv},
 author               = {Gies, Holger},
 doi                  = {10.1007/978-3-642-27320-9_6},
 eprint               = {hep-ph/0611146},
 journal              = {Lect. Notes Phys.},
 pages                = {287--348},
 title                = {{Introduction to the functional RG and applications to gauge theories}},
 volume               = {852},
 year                 = {2012},
 }

@article{Knorr:2018fdu,
 archiveprefix        = {arXiv},
 author               = {Knorr, Benjamin},
 doi                  = {10.1016/j.physletb.2019.01.070},
 eprint               = {1810.07971},
 journal              = {Phys. Lett. B},
 pages                = {142--148},
 primaryclass         = {hep-th},
 title                = {{Lorentz symmetry is relevant}},
 volume               = {792},
 year                 = {2019},
 }

@article{Knorr:2019atm,
 archiveprefix        = {arXiv},
 author               = {Knorr, Benjamin and Ripken, Chris and Saueressig, Frank},
 doi                  = {10.1088/1361-6382/ab4a53},
 eprint               = {1907.02903},
 journal              = {Class. Quant. Grav.},
 number               = {23},
 pages                = {234001},
 primaryclass         = {hep-th},
 title                = {{Form Factors in Asymptotic Safety: conceptual ideas and computational toolbox}},
 volume               = {36},
 year                 = {2019},
 }

@InBook{Knorr:2022dsx,
  author    = {Knorr, Benjamin and Ripken, Chris and Saueressig, Frank},
  editor    = {Bambi, Cosimo and Modesto, Leonardo and Shapiro, Ilya},
  pages     = {1--49},
  publisher = {Springer Nature Singapore},
  title     = {Form Factors in Asymptotically Safe Quantum Gravity},
  year      = {2023},
  address   = {Singapore},
  isbn      = {978-981-19-3079-9},
  booktitle = {Handbook of Quantum Gravity},
  doi       = {10.1007/978-981-19-3079-9_21-1},
  url       = {https://doi.org/10.1007/978-981-19-3079-9_21-1},
}

@article{Litim:2000ci,
 archiveprefix        = {arXiv},
 author               = {Litim, Daniel F.},
 doi                  = {10.1016/S0370-2693(00)00748-6},
 eprint               = {hep-th/0005245},
 journal              = {Phys. Lett. B},
 pages                = {92--99},
 reportnumber         = {HD-THEP-00-28},
 title                = {{Optimization of the exact renormalization group}},
 volume               = {486},
 year                 = {2000},
 }

@article{Litim:2001up,
 archiveprefix        = {arXiv},
 author               = {Litim, Daniel F.},
 doi                  = {10.1103/PhysRevD.64.105007},
 eprint               = {hep-th/0103195},
 journal              = {Phys. Rev. D},
 pages                = {105007},
 reportnumber         = {CERN-TH-2001-084},
 title                = {{Optimized renormalization group flows}},
 volume               = {64},
 year                 = {2001},
 }

@article{Loll:2019rdj,
 archiveprefix        = {arXiv},
 author               = {Loll, R.},
 doi                  = {10.1088/1361-6382/ab57c7},
 eprint               = {1905.08669},
 journal              = {Class. Quant. Grav.},
 number               = {1},
 pages                = {013002},
 primaryclass         = {hep-th},
 title                = {{Quantum Gravity from Causal Dynamical Triangulations: A Review}},
 volume               = {37},
 year                 = {2020},
 }

@article{Manrique:2011jc,
 archiveprefix        = {arXiv},
 author               = {Manrique, Elisa and Rechenberger, Stefan and Saueressig, Frank},
 doi                  = {10.1103/PhysRevLett.106.251302},
 eprint               = {1102.5012},
 journal              = {Phys. Rev. Lett.},
 pages                = {251302},
 primaryclass         = {hep-th},
 reportnumber         = {MZ-TH-11-02},
 title                = {{Asymptotically Safe Lorentzian Gravity}},
 volume               = {106},
 year                 = {2011},
 }

@InBook{Martini:2022sll,
  author    = {Martini, Riccardo and Vacca, Gian Paolo and Zanusso, Omar},
  editor    = {Bambi, Cosimo and Modesto, Leonardo and Shapiro, Ilya},
  pages     = {1--46},
  publisher = {Springer Nature Singapore},
  title     = {Perturbative Approaches to Nonperturbative Quantum Gravity},
  year      = {2023},
  address   = {Singapore},
  isbn      = {978-981-19-3079-9},
  booktitle = {Handbook of Quantum Gravity},
  doi       = {10.1007/978-981-19-3079-9_25-1},
  url       = {https://doi.org/10.1007/978-981-19-3079-9_25-1},
}

@article{Meibohm:2015twa,
 archiveprefix        = {arXiv},
 author               = {Meibohm, Jan and Pawlowski, Jan M. and Reichert, Manuel},
 doi                  = {10.1103/PhysRevD.93.084035},
 eprint               = {1510.07018},
 journal              = {Phys. Rev. D},
 number               = {8},
 pages                = {084035},
 primaryclass         = {hep-th},
 title                = {{Asymptotic safety of gravity-matter systems}},
 volume               = {93},
 year                 = {2016},
 }

@Article{Morris1994,
  author        = {Morris, Tim R.},
  journal       = {Int. J. Mod. Phys. A},
  title         = {{The Exact renormalization group and approximate solutions}},
  year          = {1994},
  pages         = {2411--2450},
  volume        = {09},
  archiveprefix = {arXiv},
  doi           = {10.1142/S0217751X94000972},
  eprint        = {hep-ph/9308265},
  reportnumber  = {CERN-TH-6977-93, SHEP-92-93-27},
}

@InBook{Morris:2022btf,
  author    = {Morris, Tim R. and Stulga, Dalius},
  editor    = {Bambi, Cosimo and Modesto, Leonardo and Shapiro, Ilya},
  pages     = {1--33},
  publisher = {Springer Nature Singapore},
  title     = {The Functional f(R) Approximation},
  year      = {2023},
  address   = {Singapore},
  isbn      = {978-981-19-3079-9},
  booktitle = {Handbook of Quantum Gravity},
  doi       = {10.1007/978-981-19-3079-9_19-1},
  url       = {https://doi.org/10.1007/978-981-19-3079-9_19-1},
}

@article{Nutma:2013zea,
 archiveprefix        = {arXiv},
 author               = {Nutma, Teake},
 doi                  = {10.1016/j.cpc.2014.02.006},
 eprint               = {1308.3493},
 journal              = {Comput. Phys. Commun.},
 pages                = {1719--1738},
 primaryclass         = {cs.SC},
 reportnumber         = {AEI-2013-236},
 title                = {{xTras : A field-theory inspired xAct package for mathematica}},
 volume               = {185},
 year                 = {2014},
 }

@article{Pawlowski:2005xe,
 archiveprefix        = {arXiv},
 author               = {Pawlowski, Jan M.},
 doi                  = {10.1016/j.aop.2007.01.007},
 eprint               = {hep-th/0512261},
 journal              = {Annals Phys.},
 pages                = {2831--2915},
 reportnumber         = {HD-THEP-05-28},
 title                = {{Aspects of the functional renormalisation group}},
 volume               = {322},
 year                 = {2007},
 }

@article{Pawlowski:2020qer,
 archiveprefix        = {arXiv},
 author               = {Pawlowski, Jan M. and Reichert, Manuel},
 doi                  = {10.3389/fphy.2020.551848},
 eprint               = {2007.10353},
 journal              = {Front. in Phys.},
 pages                = {551848},
 primaryclass         = {hep-th},
 title                = {{Quantum Gravity: A Fluctuating Point of View}},
 volume               = {8},
 year                 = {2021},
 }

@InBook{Pawlowski:2023gym,
  author    = {Pawlowski, Jan M. and Reichert, Manuel},
  editor    = {Bambi, Cosimo and Modesto, Leonardo and Shapiro, Ilya},
  pages     = {1--70},
  publisher = {Springer Nature Singapore},
  title     = {Quantum Gravity from Dynamical Metric Fluctuations},
  year      = {2023},
  address   = {Singapore},
  isbn      = {978-981-19-3079-9},
  booktitle = {Handbook of Quantum Gravity},
  doi       = {10.1007/978-981-19-3079-9_17-1},
  url       = {https://doi.org/10.1007/978-981-19-3079-9_17-1},
}

@book{Percacci:2017fkn,
 author               = {Percacci, Robert},
 doi                  = {10.1142/10369},
 isbn                 = {978-981-320-717-2, 978-981-320-719-6},
 publisher            = {World Scientific},
 series               = {100 Years of General Relativity},
 title                = {{An Introduction to Covariant Quantum Gravity and Asymptotic Safety}},
 volume               = {3},
 year                 = {2017},
 }

@InBook{Platania:2023srt,
  author    = {Platania, Alessia},
  editor    = {Bambi, Cosimo and Modesto, Leonardo and Shapiro, Ilya},
  pages     = {1--65},
  publisher = {Springer Nature Singapore},
  title     = {Black Holes in Asymptotically Safe Gravity},
  year      = {2023},
  address   = {Singapore},
  isbn      = {978-981-19-3079-9},
  booktitle = {Handbook of Quantum Gravity},
  doi       = {10.1007/978-981-19-3079-9_24-1},
  url       = {https://doi.org/10.1007/978-981-19-3079-9_24-1},
}

@article{Rechenberger:2012dt,
 archiveprefix        = {arXiv},
 author               = {Rechenberger, Stefan and Saueressig, Frank},
 doi                  = {10.1007/JHEP03(2013)010},
 eprint               = {1212.5114},
 journal              = {JHEP},
 pages                = {010},
 primaryclass         = {hep-th},
 reportnumber         = {MZ-TH-12-56},
 title                = {{A functional renormalization group equation for foliated spacetimes}},
 volume               = {03},
 year                 = {2013},
 }

@article{Reichert:2020mja,
 author               = {Reichert, Manuel},
 doi                  = {10.22323/1.384.0005},
 journal              = {PoS},
 pages                = {005},
 title                = {{Lecture notes: Functional Renormalisation Group and Asymptotically Safe Quantum Gravity}},
 volume               = {384},
 year                 = {2020},
 }

@article{Reuter:1996cp,
 archiveprefix        = {arXiv},
 author               = {Reuter, M.},
 doi                  = {10.1103/PhysRevD.57.971},
 eprint               = {hep-th/9605030},
 journal              = {Phys. Rev. D},
 pages                = {971--985},
 reportnumber         = {DESY-96-080},
 title                = {{Nonperturbative evolution equation for quantum gravity}},
 volume               = {57},
 year                 = {1998},
 }

@book{Reuter:2019byg,
 author               = {Reuter, Martin and Saueressig, Frank},
 isbn                 = {978-1-107-10732-8, 978-1-108-67074-6},
 month                = {1},
 publisher            = {Cambridge University Press},
 title                = {{Quantum Gravity and the Functional Renormalization Group}: {The Road towards Asymptotic Safety}},
 year                 = {2019},
 }

@InBook{Saueressig:2023irs,
  author    = {Saueressig, Frank},
  editor    = {Bambi, Cosimo and Modesto, Leonardo and Shapiro, Ilya},
  pages     = {1--44},
  publisher = {Springer Nature Singapore},
  title     = {The Functional Renormalization Group in Quantum Gravity},
  year      = {2023},
  address   = {Singapore},
  isbn      = {978-981-19-3079-9},
  booktitle = {Handbook of Quantum Gravity},
  doi       = {10.1007/978-981-19-3079-9_16-1},
  url       = {https://doi.org/10.1007/978-981-19-3079-9_16-1},
}

@article{Saueressig:2023tfy,
    author = "Saueressig, Frank and Wang, Jian",
    title = "{Foliated asymptotically safe gravity in the fluctuation approach}",
    eprint = "2306.10408",
    archivePrefix = "arXiv",
    primaryClass = "hep-th",
    doi = "10.1007/JHEP09(2023)064",
    journal = "JHEP",
    volume = "09",
    pages = "064",
    year = "2023"
}

@article{Wetterich:1992yh,
 archiveprefix        = {arXiv},
 author               = {Wetterich, Christof},
 doi                  = {10.1016/0370-2693(93)90726-X},
 eprint               = {1710.05815},
 journal              = {Phys. Lett. B},
 pages                = {90--94},
 primaryclass         = {hep-th},
 reportnumber         = {HD-THEP-92-61},
 title                = {{Exact evolution equation for the effective potential}},
 volume               = {301},
 year                 = {1993},
 }

@InBook{Wetterich:2022ncl,
  author    = {Wetterich, C.},
  editor    = {Bambi, Cosimo and Modesto, Leonardo and Shapiro, Ilya},
  pages     = {1--68},
  publisher = {Springer Nature Singapore},
  title     = {Quantum Gravity and Scale Symmetry in Cosmology},
  year      = {2023},
  address   = {Singapore},
  isbn      = {978-981-19-3079-9},
  booktitle = {Handbook of Quantum Gravity},
  doi       = {10.1007/978-981-19-3079-9_26-1},
  url       = {https://doi.org/10.1007/978-981-19-3079-9_26-1},
}

@article{xactref,
 author               = {Martin-Garcia, J. M. and et.\ al.\", title =},
 journal              = {http://xact.es/},
 year                 = {2002-2013},
 }

@article{York1973,
 author               = {York, Jr., James W.},
 doi                  = {10.1063/1.1666338},
 journal              = {J. Math. Phys.},
 pages                = {456--464},
 title                = {{Conformally invariant orthogonal decomposition of symmetric tensors on Riemannian manifolds and the initial value problem of general relativity}},
 volume               = {14},
 year                 = {1973},
 }

@Article{DAngelo:2023wje,
  author        = {D'Angelo, Edoardo},
  journal       = {Phys. Rev. D},
  title         = {{Asymptotic safety in Lorentzian quantum gravity}},
  year          = {2024},
  number        = {6},
  pages         = {066012},
  volume        = {109},
  archiveprefix = {arXiv},
  doi           = {10.1103/PhysRevD.109.066012},
  eprint        = {2310.20603},
  primaryclass  = {hep-th},
}

@Article{Nagy:2012ef,
  author        = {Nagy, Sandor},
  journal       = {Annals Phys.},
  title         = {{Lectures on renormalization and asymptotic safety}},
  year          = {2014},
  pages         = {310--346},
  volume        = {350},
  archiveprefix = {arXiv},
  doi           = {10.1016/j.aop.2014.07.027},
  eprint        = {1211.4151},
  primaryclass  = {hep-th},
}

@Article{Eichhorn:2021qet,
  author        = {Eichhorn, Astrid and Kwapisz, Jan Henryk and Schiffer, Marc},
  journal       = {Phys. Rev. D},
  title         = {{Weak-gravity bound in asymptotically safe gravity-gauge systems}},
  year          = {2022},
  number        = {10},
  pages         = {106022},
  volume        = {105},
  archiveprefix = {arXiv},
  doi           = {10.1103/PhysRevD.105.106022},
  eprint        = {2112.09772},
  primaryclass  = {gr-qc},
}

@Article{Knorr:2024yiu,
  author        = {Knorr, Benjamin and Platania, Alessia},
  journal       = {JHEP},
  title         = {{Unearthing the intersections: positivity bounds, weak gravity conjecture, and asymptotic safety landscapes from photon-graviton flows}},
  year          = {2025},
  pages         = {003},
  volume        = {03},
  archiveprefix = {arXiv},
  doi           = {10.1007/JHEP03(2025)003},
  eprint        = {2405.08860},
  primaryclass  = {hep-th},
  reportnumber  = {NORDITA 2024-014},
}

@Article{Basile:2021krr,
  author        = {Basile, Ivano and Platania, Alessia},
  journal       = {Universe},
  title         = {{Asymptotic Safety: Swampland or Wonderland?}},
  year          = {2021},
  number        = {10},
  pages         = {389},
  volume        = {7},
  archiveprefix = {arXiv},
  doi           = {10.3390/universe7100389},
  eprint        = {2107.06897},
  primaryclass  = {hep-th},
}

@Article{Knorr:2022ilz,
  author        = {Knorr, Benjamin},
  title         = {{Safe essential scalar-tensor theories}},
  year          = {2022},
  month         = {4},
  archiveprefix = {arXiv},
  eprint        = {2204.08564},
  primaryclass  = {hep-th},
  reportnumber  = {NORDITA 2023-064},
}

@Article{Ambjorn:2024qoe,
  author        = {Ambj\o{}rn, Jan and Gizbert-Studnicki, Jakub and G\H{o}rlich, Andrzej and N\'emeth, D\'aniel},
  journal       = {Phys. Rev. D},
  title         = {{Is lattice quantum gravity asymptotically safe? Making contact between causal dynamical triangulations and the functional renormalization group}},
  year          = {2024},
  number        = {12},
  pages         = {126006},
  volume        = {110},
  archiveprefix = {arXiv},
  doi           = {10.1103/PhysRevD.110.126006},
  eprint        = {2408.07808},
  primaryclass  = {hep-lat},
}

@Article{Ambjorn:2024bud,
  author        = {Ambjorn, Jan and Gizbert-Studnicki, Jakub and Goerlich, Andrzej and Nemeth, Daniel},
  title         = {{IR and UV limits of CDT and their relations to FRG}},
  year          = {2024},
  month         = {11},
  archiveprefix = {arXiv},
  eprint        = {2411.02330},
  primaryclass  = {hep-lat},
}

@Article{Korver:2024sam,
  author        = {Korver, Guus and Saueressig, Frank and Wang, Jian},
  journal       = {Phys. Lett. B},
  title         = {{Global flows of foliated gravity-matter systems}},
  year          = {2024},
  pages         = {138789},
  volume        = {855},
  archiveprefix = {arXiv},
  doi           = {10.1016/j.physletb.2024.138789},
  eprint        = {2402.01260},
  primaryclass  = {hep-th},
}

@Article{Wetterich:2024uub,
  author        = {Wetterich, C.},
  journal       = {Nucl. Phys. B},
  title         = {{Field transformations in functional integral, effective action and functional flow equations}},
  year          = {2024},
  pages         = {116707},
  volume        = {1008},
  archiveprefix = {arXiv},
  doi           = {10.1016/j.nuclphysb.2024.116707},
  eprint        = {2402.04679},
  primaryclass  = {hep-th},
}

@Article{Thiemann:2024vjx,
  author        = {Thiemann, Thomas},
  journal       = {JHEP},
  title         = {{Asymptotically safe \textemdash{} canonical quantum gravity junction}},
  year          = {2024},
  pages         = {013},
  volume        = {10},
  archiveprefix = {arXiv},
  doi           = {10.1007/JHEP10(2024)013},
  eprint        = {2404.18220},
  primaryclass  = {hep-th},
}

@Article{Ferrero:2024rvi,
  author        = {Ferrero, Renata and Thiemann, Thomas},
  journal       = {Universe},
  title         = {{Relational Lorentzian Asymptotically Safe Quantum Gravity: Showcase Model}},
  year          = {2024},
  number        = {11},
  pages         = {410},
  volume        = {10},
  archiveprefix = {arXiv},
  doi           = {10.3390/universe10110410},
  eprint        = {2404.18224},
  primaryclass  = {hep-th},
}

@InBook{Bonanno:2024xne,
  author    = {Bonanno, Alfio},
  editor    = {Bambi, Cosimo and Modesto, Leonardo and Shapiro, Ilya},
  pages     = {1--27},
  publisher = {Springer Nature Singapore},
  title     = {Asymptotic Safety and Cosmology},
  year      = {2023},
  address   = {Singapore},
  isbn      = {978-981-19-3079-9},
  booktitle = {Handbook of Quantum Gravity},
  doi       = {10.1007/978-981-19-3079-9_23-1},
  url       = {https://doi.org/10.1007/978-981-19-3079-9_23-1},
}

@Article{Banerjee:2024tap,
  author        = {Banerjee, Rudrajit and Niedermaier, Max},
  journal       = {Class. Quant. Grav.},
  title         = {{Wick rotation in the lapse, admissible complex metrics, and foliation changing diffeomorphisms}},
  year          = {2025},
  number        = {9},
  pages         = {095003},
  volume        = {42},
  archiveprefix = {arXiv},
  doi           = {10.1088/1361-6382/adc9ef},
  eprint        = {2406.06047},
  primaryclass  = {math-ph},
}

@Article{Saueressig:2025ypi,
  author        = {Saueressig, Frank and Wang, Jian},
  journal       = {Phys. Rev. D},
  title         = {{Foliated asymptotically safe gravity: Lorentzian signature fluctuations from the Wick rotation}},
  year          = {2025},
  number        = {10},
  pages         = {106007},
  volume        = {111},
  archiveprefix = {arXiv},
  doi           = {10.1103/PhysRevD.111.106007},
  eprint        = {2501.03752},
  primaryclass  = {hep-th},
}

@Article{Ferrero:2025idz,
  author        = {Ferrero, Renata and Thiemann, Thomas},
  title         = {{Asymptotically safe canonical quantum gravity: Gaussian dust matter}},
  year          = {2025},
  month         = {3},
  archiveprefix = {arXiv},
  eprint        = {2503.22474},
  primaryclass  = {hep-th},
}

@Book{Kiefer:2025udf,
  author    = {Kiefer, Claus},
  publisher = {Oxford University Press},
  title     = {{Quantum Gravity}},
  year      = {2025},
  isbn      = {978-0-19-884213-2},
  month     = {5},
  series    = {International Series of Monographs on Physics},
}

@InProceedings{Donoghue:1995cz,
  author        = {Donoghue, John F.},
  booktitle     = {{Advanced School on Effective Theories}},
  title         = {{Introduction to the effective field theory description of gravity}},
  year          = {1995},
  month         = {6},
  archiveprefix = {arXiv},
  eprint        = {gr-qc/9512024},
  reportnumber  = {UMHEP-424},
}

@Article{Hayward:1995bi,
  author        = {Hayward, Sean A.},
  journal       = {Phys. Rev. D},
  title         = {{Complex lapse, complex action and path integrals}},
  year          = {1996},
  pages         = {5664--5669},
  volume        = {53},
  archiveprefix = {arXiv},
  doi           = {10.1103/PhysRevD.53.5664},
  eprint        = {gr-qc/9511007},
}

@Article{Banerjee:2025jhm,
  author        = {Banerjee, Rudrajit and Niedermaier, Max},
  journal       = {J. Funct. Anal.},
  title         = {{Analytic semigroups approaching a Schr{\"o}dinger group on real foliated metric manifolds}},
  year          = {2025},
  pages         = {110898},
  volume        = {289},
  archiveprefix = {arXiv},
  doi           = {10.1016/j.jfa.2025.110898},
  eprint        = {2504.10718},
  primaryclass  = {math-ph},
}

@Article{Eichhorn:2026euv,
  author        = {Eichhorn, Astrid and Gessner, Moritz and Ray, Shouryya},
  title         = {{The fermion sector of the SMEFT from asymptotically safe gravity}},
  year          = {2026},
  month         = {7},
  archiveprefix = {arXiv},
  eprint        = {2607.18398},
  primaryclass  = {hep-th},
}

@Article{Eichhorn:2026uqj,
  author        = {Eichhorn, Astrid},
  title         = {{Asymptotically safe quantum gravity and its phenomenology -- a review}},
  year          = {2026},
  month         = {6},
  archiveprefix = {arXiv},
  eprint        = {2606.21522},
  primaryclass  = {hep-th},
}

@Article{Assant:2026dca,
  author        = {Assant, Gabriel and Litim, Daniel F. and Reichert, Manuel},
  title         = {{Spectral Functions of Lorentzian Quantum Gravity}},
  year          = {2026},
  month         = {6},
  archiveprefix = {arXiv},
  eprint        = {2606.19321},
  primaryclass  = {hep-th},
}

@Article{Chiesa:2026tlz,
  author        = {Chiesa, Angelo P. and Pawlowski, Jan M. and Reichert, Manuel},
  title         = {{Towards Two-to-Two Scattering of Scalars in Asymptotically Safe Quantum Gravity}},
  year          = {2026},
  month         = {3},
  archiveprefix = {arXiv},
  eprint        = {2603.10168},
  primaryclass  = {hep-th},
}

@Article{Knorr:2026vax,
  author        = {Knorr, Benjamin},
  title         = {{Asymptotically (un)safe scattering amplitudes from scratch: a deep dive into the IR jungle}},
  year          = {2026},
  month         = {2},
  archiveprefix = {arXiv},
  eprint        = {2602.21285},
  primaryclass  = {hep-th},
}

@Article{Maitiniyazi:2025pou,
  author        = {Maitiniyazi, Yadikaer and Wetterich, Christof and Yamada, Masatoshi},
  journal       = {Phys. Rev. D},
  title         = {{Scaling solutions for gauge invariant flow equations in dilaton quantum gravity}},
  year          = {2026},
  number        = {10},
  pages         = {106023},
  volume        = {113},
  archiveprefix = {arXiv},
  doi           = {10.1103/942j-d8ys},
  eprint        = {2512.14009},
  primaryclass  = {hep-th},
}

@Article{Assant:2025gto,
  author        = {Assant, Gabriel and Eichhorn, Astrid and Knorr, Benjamin},
  journal       = {JHEP},
  title         = {{Towards theory constraints on ultralight dark matter from quantum gravity}},
  year          = {2026},
  pages         = {276},
  volume        = {06},
  archiveprefix = {arXiv},
  doi           = {10.1007/JHEP06(2026)276},
  eprint        = {2510.23808},
  primaryclass  = {hep-ph},
}

@Article{Panassiti:2025diw,
  author        = {Panassiti, Antonio},
  journal       = {Phys. Rev. D},
  title         = {{Regular black hole cores via gravitational evanescence of collapsing matter}},
  year          = {2026},
  number        = {6},
  pages         = {064057},
  volume        = {113},
  archiveprefix = {arXiv},
  doi           = {10.1103/fbz2-8n2h},
  eprint        = {2509.17234},
  primaryclass  = {gr-qc},
}

@Article{Freidel:2025khy,
  author        = {Freidel, Laurent and Padua-Arg{\"u}elles, Jos{\'e} and Schander, Susanne and Schiffer, Marc},
  journal       = {Phys. Rev. Lett.},
  title         = {{Nonperturbative \(S\)-Matrix Renormalization}},
  year          = {2026},
  number        = {25},
  pages         = {251602},
  volume        = {136},
  archiveprefix = {arXiv},
  doi           = {10.1103/jxcl-q2vt},
  eprint        = {2509.00156},
  primaryclass  = {hep-th},
}

@Article{Riabokon:2025ozw,
  author        = {Riabokon, Maksym and Schiffer, Marc and Wagner, Fabian},
  journal       = {Phys. Rev. D},
  title         = {{Regulator and gauge dependence of the Abelian gauge coupling in asymptotically safe quantum gravity}},
  year          = {2025},
  number        = {10},
  pages         = {106003},
  volume        = {112},
  archiveprefix = {arXiv},
  doi           = {10.1103/gxm2-trn6},
  eprint        = {2508.03563},
  primaryclass  = {hep-th},
}

@Article{Pawlowski:2025etp,
  author        = {Pawlowski, Jan M. and Reichert, Manuel and Wessely, Jonas},
  title         = {{Self-consistent graviton spectral function in Lorentzian quantum gravity}},
  year          = {2025},
  month         = {7},
  archiveprefix = {arXiv},
  eprint        = {2507.22169},
  primaryclass  = {hep-th},
}

@Article{Eichhorn:2025sux,
  author        = {Eichhorn, Astrid and Gyftopoulos, Zois and Held, Aaron},
  title         = {{Quark and lepton mixing in the asymptotically safe Standard Model}},
  year          = {2025},
  month         = {7},
  archiveprefix = {arXiv},
  eprint        = {2507.18304},
  primaryclass  = {hep-ph},
}

@Article{Kher:2025rve,
  author        = {Kher, Varun and King, Brandon and Litim, Daniel F. and Reichert, Manuel},
  title         = {{Matter Spectral Functions from Quantum Gravity}},
  year          = {2025},
  month         = {7},
  archiveprefix = {arXiv},
  eprint        = {2507.17862},
  primaryclass  = {hep-th},
}

@Article{Ferrero:2025efd,
  author        = {Ferrero, Renata},
  journal       = {Int. J. Mod. Phys. A},
  title         = {{Asymptotic safety and canonical quantum gravity}},
  year          = {2026},
  number        = {03},
  pages         = {2530023},
  volume        = {41},
  archiveprefix = {arXiv},
  doi           = {10.1142/S0217751X25300236},
  eprint        = {2507.14296},
  primaryclass  = {hep-th},
}

@Article{Eichhorn:2025ilu,
  author        = {Eichhorn, Astrid and Schiffer, Marc},
  journal       = {Phys. Rev. Lett.},
  title         = {{Indications against Dynamical CPT Symmetry Restoration in Quantum Gravity}},
  year          = {2026},
  number        = {9},
  pages         = {091501},
  volume        = {136},
  archiveprefix = {arXiv},
  doi           = {10.1103/frd8-pg3d},
  eprint        = {2506.12001},
  primaryclass  = {gr-qc},
}

@Article{DAngelo:2025yoy,
  author        = {D'Angelo, Edoardo and Ferrero, Renata and Fr{\"o}b, Markus B.},
  journal       = {Class. Quant. Grav.},
  title         = {{De Sitter quantum gravity within the covariant Lorentzian approach to asymptotic safety}},
  year          = {2025},
  number        = {12},
  pages         = {125008},
  volume        = {42},
  archiveprefix = {arXiv},
  doi           = {10.1088/1361-6382/ade193},
  eprint        = {2502.05135},
  primaryclass  = {hep-th},
}

@Article{Eichhorn:2025ezh,
  author        = {Eichhorn, Astrid and Gurau, Razvan and Gyftopoulos, Zois},
  journal       = {Phys. Rev. D},
  title         = {{Asymptotic safety meets tensor field theory: Toward a new class of gravity-matter systems}},
  year          = {2025},
  number        = {8},
  pages         = {085030},
  volume        = {111},
  archiveprefix = {arXiv},
  doi           = {10.1103/PhysRevD.111.085030},
  eprint        = {2501.10307},
  primaryclass  = {hep-th},
}

@Article{Pastor-Gutierrez:2024sbt,
  author        = {Pastor-Guti{\'e}rrez, {\'A}lvaro and Pawlowski, Jan M. and Reichert, Manuel and Ruisi, Giacomo},
  journal       = {Phys. Rev. D},
  title         = {{e+e-{\textrightarrow}{\ensuremath{\mu}}+{\ensuremath{\mu}}- in the asymptotically safe standard model}},
  year          = {2025},
  number        = {10},
  pages         = {106005},
  volume        = {111},
  archiveprefix = {arXiv},
  doi           = {10.1103/PhysRevD.111.106005},
  eprint        = {2412.13800},
  primaryclass  = {hep-ph},
  reportnumber  = {DESY-24-208},
}

@Article{deBrito:2025nog,
  author        = {de Brito, Gustavo P. and Reichert, Manuel and Schiffer, Marc},
  title         = {{Yukawa interactions in Quantum Gravity}},
  year          = {2025},
  month         = {10},
  archiveprefix = {arXiv},
  eprint        = {2510.09572},
  primaryclass  = {hep-th},
}

@Article{Eichhorn:2024wba,
  author        = {Eichhorn, Astrid and Schiffer, Marc and Pedersen, Andreas Odgaard},
  journal       = {Eur. Phys. J. C},
  title         = {{Application of positivity bounds in asymptotically safe gravity}},
  year          = {2025},
  number        = {7},
  pages         = {733},
  volume        = {85},
  archiveprefix = {arXiv},
  doi           = {10.1140/epjc/s10052-025-14449-7},
  eprint        = {2405.08862},
  primaryclass  = {hep-th},
}

@Article{Basile:2025zjc,
  author        = {Basile, Ivano and Knorr, Benjamin and Platania, Alessia and Schiffer, Marc},
  journal       = {SciPost Phys.},
  title         = {{Asymptotic safety, quantum gravity, and the swampland: A conceptual assessment}},
  year          = {2026},
  number        = {2},
  pages         = {027},
  volume        = {20},
  archiveprefix = {arXiv},
  doi           = {10.21468/SciPostPhys.20.2.027},
  eprint        = {2502.12290},
  primaryclass  = {hep-th},
  reportnumber  = {MPP-2025-37},
}

@Article{Brenner:2024bps,
  author        = {Brenner, Lydia and Chikkaballi, Abhishek and Eichhorn, Astrid and Ray, Shouryya},
  title         = {{Crossing the desert: Towards predictions for SMEFT coefficients from quantum gravity}},
  year          = {2024},
  month         = {7},
  archiveprefix = {arXiv},
  eprint        = {2407.12086},
  primaryclass  = {hep-ph},
}

@Article{deBrito:2023ydd,
  author        = {de Brito, Gustavo P. and Eichhorn, Astrid and Frandsen, Mads T. and Rosenlyst, Martin and Thing, Mattias E. and Vieira, Arthur F.},
  journal       = {Phys. Rev. D},
  title         = {{Ruling out models of vector dark matter in asymptotically safe quantum gravity}},
  year          = {2024},
  number        = {5},
  pages         = {055022},
  volume        = {109},
  archiveprefix = {arXiv},
  doi           = {10.1103/PhysRevD.109.055022},
  eprint        = {2312.02086},
  primaryclass  = {hep-ph},
}

@Article{deBrito:2023kow,
  author        = {de Brito, Gustavo P. and Eichhorn, Astrid and Ray, Shouryya},
  journal       = {Phys. Rev. D},
  title         = {{Why the quark mass is not the Planck mass}},
  year          = {2025},
  number        = {4},
  pages         = {046013},
  volume        = {112},
  archiveprefix = {arXiv},
  doi           = {10.1103/4jzf-byxc},
  eprint        = {2311.16066},
  primaryclass  = {hep-th},
}

@Article{Pawlowski:2023dda,
  author        = {Pawlowski, Jan M. and Tr{\"a}nkle, Jan},
  journal       = {Phys. Rev. D},
  title         = {{Effective action and black hole solutions in asymptotically safe quantum gravity}},
  year          = {2024},
  number        = {8},
  pages         = {086011},
  volume        = {110},
  archiveprefix = {arXiv},
  doi           = {10.1103/PhysRevD.110.086011},
  eprint        = {2309.17043},
  primaryclass  = {hep-th},
}

@Article{Eichhorn:2023gat,
  author        = {Eichhorn, Astrid and Lino dos Santos, Rafael R. and Miqueleto, Jo{\~a}o Lucas},
  journal       = {Phys. Rev. D},
  title         = {{From quantum gravity to gravitational waves through cosmic strings}},
  year          = {2024},
  number        = {2},
  pages         = {026013},
  volume        = {109},
  archiveprefix = {arXiv},
  doi           = {10.1103/PhysRevD.109.026013},
  eprint        = {2306.17718},
  primaryclass  = {gr-qc},
  reportnumber  = {MS-TP-23-27},
}

@Article{deBrito:2023zxl,
  author        = {de Brito, Gustavo P. and Pereira, Antonio D. and Vieira, Arthur F.},
  journal       = {Phys. Rev. D},
  title         = {{Fate of chiral symmetry in Riemann-Cartan geometry}},
  year          = {2023},
  number        = {4},
  pages         = {045012},
  volume        = {108},
  archiveprefix = {arXiv},
  doi           = {10.1103/PhysRevD.108.045012},
  eprint        = {2306.16490},
  primaryclass  = {hep-th},
}

@Article{Knorr:2023usb,
  author        = {Knorr, Benjamin},
  journal       = {Phys. Rev. D},
  title         = {{Momentum-dependent field redefinitions in asymptotic safety}},
  year          = {2024},
  number        = {2},
  pages         = {026001},
  volume        = {110},
  archiveprefix = {arXiv},
  doi           = {10.1103/PhysRevD.110.026001},
  eprint        = {2311.12097},
  primaryclass  = {hep-th},
  reportnumber  = {NORDITA 2023-065},
}

@Article{deBrito:2023myf,
  author        = {de Brito, Gustavo P. and Knorr, Benjamin and Schiffer, Marc},
  journal       = {Phys. Rev. D},
  title         = {{On the weak-gravity bound for a shift-symmetric scalar field}},
  year          = {2023},
  number        = {2},
  pages         = {026004},
  volume        = {108},
  archiveprefix = {arXiv},
  doi           = {10.1103/PhysRevD.108.026004},
  eprint        = {2302.10989},
  primaryclass  = {hep-th},
  reportnumber  = {NORDITA 2023-005},
}

@Article{Knorr:2022lzn,
  author        = {Knorr, Benjamin and Pirlo, Samuel and Ripken, Chris and Saueressig, Frank},
  title         = {{Cartographing gravity-mediated scattering amplitudes: scalars and photons}},
  year          = {2022},
  month         = {5},
  archiveprefix = {arXiv},
  eprint        = {2205.01738},
  primaryclass  = {hep-th},
}

@Article{Knorr:2020bjm,
  author        = {Knorr, Benjamin and Ripken, Chris},
  journal       = {Phys. Rev. D},
  title         = {{Scattering amplitudes in affine gravity}},
  year          = {2021},
  number        = {10},
  pages         = {105019},
  volume        = {103},
  archiveprefix = {arXiv},
  doi           = {10.1103/PhysRevD.103.105019},
  eprint        = {2012.05144},
  primaryclass  = {hep-th},
}

@Article{Heisenberg:2026rdk,
  author        = {Heisenberg, Lavinia and Platania, Alessia and Rufrano Aliberti, Sara},
  journal       = {Phys. Lett. B},
  title         = {{Asymptotic safety in generalized Proca theories}},
  year          = {2026},
  pages         = {140546},
  volume        = {878},
  archiveprefix = {arXiv},
  doi           = {10.1016/j.physletb.2026.140546},
  eprint        = {2601.20944},
  primaryclass  = {hep-th},
}

@Article{DelPorro:2025wts,
  author        = {Del Porro, Francesco and Pfeiffer, Jonas and Platania, Alessia and Silveravalle, Samuele},
  journal       = {JHEP},
  title         = {{Charting GLOBs in asymptotically safe gravity}},
  year          = {2026},
  pages         = {034},
  volume        = {02},
  archiveprefix = {arXiv},
  doi           = {10.1007/JHEP02(2026)034},
  eprint        = {2509.14309},
  primaryclass  = {gr-qc},
}

@Article{DelPorro:2025fiu,
  author        = {Del Porro, Francesco and Ferrarin, Francesco and Platania, Alessia},
  title         = {{Impact of quantum gravity on the UV sensitivity of extremal black holes}},
  year          = {2025},
  month         = {9},
  archiveprefix = {arXiv},
  doi           = {10.1002/prop.70101},
  eprint        = {2509.07058},
  primaryclass  = {hep-th},
}

@Article{Borissova:2022mgd,
  author        = {Borissova, Johanna N. and Platania, Alessia},
  journal       = {JHEP},
  title         = {{Formation and evaporation of quantum black holes from the decoupling mechanism in quantum gravity}},
  year          = {2023},
  pages         = {046},
  volume        = {03},
  archiveprefix = {arXiv},
  doi           = {10.1007/JHEP03(2023)046},
  eprint        = {2210.01138},
  primaryclass  = {gr-qc},
  reportnumber  = {NORDITA 2022-069},
}

@Article{Ohta:2015fcu,
  author        = {Ohta, Nobuyoshi and Percacci, Roberto and Vacca, Gian Paolo},
  journal       = {Eur. Phys. J. C},
  title         = {{Renormalization Group Equation and scaling solutions for f(R) gravity in exponential parametrization}},
  year          = {2016},
  number        = {2},
  pages         = {46},
  volume        = {76},
  archiveprefix = {arXiv},
  doi           = {10.1140/epjc/s10052-016-3895-1},
  eprint        = {1511.09393},
  primaryclass  = {hep-th},
}

@Article{Eichhorn:2026inw,
  author        = {Eichhorn, Astrid and Fernandes, Pedro G. S. and Willaschek, Fabian},
  title         = {{Emergence of Horndeski gravity from asymptotic safety?}},
  year          = {2026},
  month         = {9},
  archiveprefix = {arXiv},
  eprint        = {2609.29369},
  primaryclass  = {gr-qc},
}

@Article{Ihssen:2026ucr,
  author        = {Ihssen, Friederike and Knorr, Benjamin and Mezger, Silas and Pawlowski, Jan M. and Sprenger, Paul P.},
  title         = {{Diffeomorphism-invariant Approach to Asymptotically Safe Quantum Gravity}},
  year          = {2026},
  month         = {9},
  archiveprefix = {arXiv},
  eprint        = {2609.07829},
  primaryclass  = {hep-th},
}

@Article{deBerredo-Peixoto:2000vzo,
  author        = {de Berredo-Peixoto, Guilherme and Penna-Firme, Andre and Shapiro, Ilya L.},
  journal       = {Mod. Phys. Lett. A},
  title         = {{One loop divergences of quantum gravity using conformal parametrization}},
  year          = {2000},
  pages         = {2335--2343},
  volume        = {15},
  archiveprefix = {arXiv},
  doi           = {10.1142/S0217732300002929},
  eprint        = {gr-qc/0103043},
  reportnumber  = {CBPF-NF-086-00},
}

@Article{Salvio:2017qkx,
  author        = {Salvio, Alberto and Strumia, Alessandro},
  journal       = {Eur. Phys. J. C},
  title         = {{Agravity up to infinite energy}},
  year          = {2018},
  number        = {2},
  pages         = {124},
  volume        = {78},
  archiveprefix = {arXiv},
  doi           = {10.1140/epjc/s10052-018-5588-4},
  eprint        = {1705.03896},
  primaryclass  = {hep-th},
  reportnumber  = {CERN-TH-2017-105},
}

@Article{Kawai:1992np,
  author        = {Kawai, Hikaru and Kitazawa, Yoshihisa and Ninomiya, Masao},
  journal       = {Nucl. Phys. B},
  title         = {{Scaling exponents in quantum gravity near two-dimensions}},
  year          = {1993},
  pages         = {280--300},
  volume        = {393},
  archiveprefix = {arXiv},
  doi           = {10.1016/0550-3213(93)90246-L},
  eprint        = {hep-th/9206081},
  reportnumber  = {YITP-U-92-05, UT-614, TIT-HEP-191},
}

@Article{Kawai:1993mb,
  author        = {Kawai, Hikaru and Kitazawa, Yoshihisa and Ninomiya, Masao},
  journal       = {Nucl. Phys. B},
  title         = {{Ultraviolet stable fixed point and scaling relations in (2+epsilon)-dimensional quantum gravity}},
  year          = {1993},
  pages         = {684--716},
  volume        = {404},
  archiveprefix = {arXiv},
  doi           = {10.1016/0550-3213(93)90594-F},
  eprint        = {hep-th/9303123},
  reportnumber  = {UT-636, TIT-HEP-217, YITP-U-93-07},
}

@Article{Martini:2021slj,
  author        = {Martini, Riccardo and Ugolotti, Alessandro and Del Porro, Francesco and Zanusso, Omar},
  journal       = {Eur. Phys. J. C},
  title         = {{Gravity in ${{d=2+\epsilon }}$ dimensions and realizations of the diffeomorphisms group}},
  year          = {2021},
  number        = {10},
  pages         = {916},
  volume        = {81},
  archiveprefix = {arXiv},
  doi           = {10.1140/epjc/s10052-021-09719-z},
  eprint        = {2103.12421},
  primaryclass  = {hep-th},
}

@Article{deLeonArdon:2017qzg,
  author        = {de Le{\'o}n Ard{\'o}n, R. and Ohta, N. and Percacci, R.},
  journal       = {Phys. Rev. D},
  title         = {{Path integral of unimodular gravity}},
  year          = {2018},
  number        = {2},
  pages         = {026007},
  volume        = {97},
  archiveprefix = {arXiv},
  doi           = {10.1103/PhysRevD.97.026007},
  eprint        = {1710.02457},
  primaryclass  = {gr-qc},
  reportnumber  = {KU-TP-070},
}

@article{Christiansen:2017gtg,
    author = "Christiansen, Nicolai and Eichhorn, Astrid",
    title = "{An asymptotically safe solution to the U(1) triviality problem}",
    eprint = "1702.07724",
    archivePrefix = "arXiv",
    primaryClass = "hep-th",
    doi = "10.1016/j.physletb.2017.04.047",
    journal = "Phys. Lett. B",
    volume = "770",
    pages = "154--160",
    year = "2017"
}

@article{Eichhorn:2019yzm,
    author = "Eichhorn, Astrid and Schiffer, Marc",
    title = "{$d=4$ as the critical dimensionality of asymptotically safe interactions}",
    eprint = "1902.06479",
    archivePrefix = "arXiv",
    primaryClass = "hep-th",
    doi = "10.1016/j.physletb.2019.05.005",
    journal = "Phys. Lett. B",
    volume = "793",
    pages = "383--389",
    year = "2019"
}

@article{Eichhorn:2011pc,
    author = "Eichhorn, Astrid and Gies, Holger",
    title = "{Light fermions in quantum gravity}",
    eprint = "1104.5366",
    archivePrefix = "arXiv",
    primaryClass = "hep-th",
    doi = "10.1088/1367-2630/13/12/125012",
    journal = "New J. Phys.",
    volume = "13",
    pages = "125012",
    year = "2011"
}

@article{Eichhorn:2016esv,
    author = "Eichhorn, Astrid and Held, Aaron and Pawlowski, Jan M.",
    title = "{Quantum-gravity effects on a Higgs-Yukawa model}",
    eprint = "1604.02041",
    archivePrefix = "arXiv",
    primaryClass = "hep-th",
    reportNumber = "Imperial-TP-2016-AE-01",
    doi = "10.1103/PhysRevD.94.104027",
    journal = "Phys. Rev. D",
    volume = "94",
    number = "10",
    pages = "104027",
    year = "2016"
}

@Article{Eckert:2026wqc,
  author        = {Eckert, Tim and Knorr, Benjamin},
  title         = {{Scalar-scalar-graviton vertex from Asymptotic Safety}},
  year          = {2026},
  month         = {10},
  archiveprefix = {arXiv},
  eprint        = {2610.29717},
  primaryclass  = {hep-th},
}

@Article{Antunes:2026xni,
  author        = {Antunes, Samuel M. P. and Pereira, Antonio D.},
  title         = {{Beyond gauge-parameter dependence: Further evidence for asymptotic safety in Scalar-Tensor theories}},
  year          = {2026},
  month         = {10},
  archiveprefix = {arXiv},
  eprint        = {2610.10791},
  primaryclass  = {hep-th},
}

@Article{Borissova:2025frj,
  author        = {Borissova, Johanna and Dittrich, Bianca and Eichhorn, Astrid and Schiffer, Marc},
  journal       = {JHEP},
  title         = {{Renormalization group flows in area-metric gravity}},
  year          = {2026},
  pages         = {130},
  volume        = {09},
  archiveprefix = {arXiv},
  doi           = {10.1007/JHEP09(2026)130},
  eprint        = {2507.02034},
  primaryclass  = {gr-qc},
}

@Article{Bonanno:2026ljx,
  author        = {Bonanno, Alfio M. and Buccio, Diego and Glaviano, Emiliano M. and Saueressig, Frank},
  journal       = {Phys. Lett. B},
  title         = {{Scaling solutions of matter form factors in asymptotically safe quantum gravity}},
  year          = {2026},
  pages         = {140814},
  volume        = {880},
  archiveprefix = {arXiv},
  doi           = {10.1016/j.physletb.2026.140814},
  eprint        = {2605.11805},
  primaryclass  = {hep-th},
}

@Article{Wetterich:2026lce,
  author        = {Wetterich, Christof},
  journal       = {Phys. Rev. D},
  title         = {{Fermi scale from quantum gravity scaling solution}},
  year          = {2026},
  number        = {8},
  pages         = {086002},
  volume        = {114},
  archiveprefix = {arXiv},
  doi           = {10.1103/3d3b-txny},
  eprint        = {2601.16731},
  primaryclass  = {hep-th},
}

@Article{Schiffer:2025cqc,
  author        = {Schiffer, Marc},
  journal       = {J. Phys. Conf. Ser.},
  title         = {{Asymptotically safe quantum gravity: functional and lattice perspectives}},
  year          = {2026},
  number        = {1},
  pages         = {012132},
  volume        = {3177},
  archiveprefix = {arXiv},
  doi           = {10.1088/1742-6596/3177/1/012132},
  eprint        = {2509.26352},
  primaryclass  = {gr-qc},
}

@Misc{WangNonlinearFieldCode,
  author       = {Wang, J. and Saueressig, F.},
  howpublished = {GitHub repository},
  note         = {\url{https://github.com/jian0880/nonlinearfieldtransformationandresults/blob/main/CodesToShare.7z}},
  title        = {{\url{https://github.com/jian0880/nonlinearfieldtransformationandresults/blob/main/CodesToShare.7z}}},
}
\end{document}